\documentclass[aps,prl,reprint,amsmath,amssymb,superscriptaddress,nofootinbib,floatfix]{revtex4-2}
\pdfoutput=1

\usepackage{textcomp}
\usepackage[utf8]{inputenc}
\usepackage{graphicx}
\usepackage{latexsym,bbm,euscript}
\usepackage{amssymb,amsmath,mathtools}
\usepackage{times}
\usepackage[dvipsnames]{xcolor}
\usepackage{mathrsfs}
\usepackage{array}
\usepackage{booktabs}
\usepackage{scalerel}
\usepackage{tikz}
\usetikzlibrary{svg.path}

\definecolor{orcidlogocol}{HTML}{A6CE39}
\tikzset{
	orcidlogo/.pic={
		\fill[orcidlogocol] svg{M256,128c0,70.7-57.3,128-128,128C57.3,256,0,198.7,0,128C0,57.3,57.3,0,128,0C198.7,0,256,57.3,256,128z};
		\fill[white] svg{M86.3,186.2H70.9V79.1h15.4v48.4V186.2z}
		svg{M108.9,79.1h41.6c39.6,0,57,28.3,57,53.6c0,27.5-21.5,53.6-56.8,53.6h-41.8V79.1z M124.3,172.4h24.5c34.9,0,42.9-26.5,42.9-39.7c0-21.5-13.7-39.7-43.7-39.7h-23.7V172.4z}
		svg{M88.7,56.8c0,5.5-4.5,10.1-10.1,10.1c-5.6,0-10.1-4.6-10.1-10.1c0-5.6,4.5-10.1,10.1-10.1C84.2,46.7,88.7,51.3,88.7,56.8z};
	}
}
\newcommand\orcidlink[1]{\href{https://orcid.org/#1}{\mbox{\scalerel*{
	\begin{tikzpicture}[yscale=-1,transform shape]
		\pic{orcidlogo};
	\end{tikzpicture}
}{X}}}}

\usepackage{url,hyperref}
\hypersetup{colorlinks,linkcolor={blue!55!black},citecolor={red!50!black},urlcolor={blue!45!black},breaklinks=true}

\makeatletter
\g@addto@macro\bfseries{\boldmath}
\def\ps@manuscriptplain{%
	\def\@oddhead{}\def\@evenhead{}%
	\def\@oddfoot{\hfil\thepage\hfil}%
	\let\@evenfoot\@oddfoot
}
\makeatother

\begin{document}

\title{Radial null defocusing and local black hole-to-white hole transitions from positive energy radiation}

\author{Hongguang Liu\orcidlink{0000-0002-1059-045X}}
\email{liuhongguang@westlake.edu.cn}

\author{Ioannis Soranidis\orcidlink{0000-0002-8652-9874}}
\email{ioannis.soranidis@westlake.edu.cn}

\affiliation{Institute for Theoretical Sciences, and Departments of Physics and Astronomy, Westlake University, Hangzhou 310030, China}
\affiliation{Institute of Natural Sciences, Westlake Institute for Advanced Study, Hangzhou 310024, China}

\begin{abstract}
\vspace*{0.2cm}
In a class of spherical effective gravity theories, radial null focusing is governed by the response of the geometric Misner--Sharp mass $m_{\mathrm{MS}}$ to the enclosed canonical mass $M$ at fixed areal radius $R$, $G_{\mathrm{eff}}=G\partial_M(2m_{\mathrm{MS}})|_R$. We prove that smooth reversal of a trapped ingoing ray by positive energy radiation is possible if and only if a regular positive mass branch contains a point with $m_{\mathrm{MS}}>0$ and $G_{\mathrm{eff}}<0$, where marginal spheres are necessarily inner. Evolving two positive energy null dust streams, an inner trapped pocket disappears and a bounded antitrapped region forms, yet light from reversal becomes trapped again while the outer horizon persists.
\end{abstract}

\maketitle
\pagestyle{manuscriptplain}

% ============================================================
% I. INTRODUCTION
% ============================================================

\textit{Introduction ---} Gravitational focusing of light lies at the foundation of Penrose's singularity theorem \cite{Penrose:65}. Inside a trapped region, both future directed radial null congruences converge toward smaller spheres, and reversing an ingoing null ray into an antitrapped region requires violating the null convergence condition (NCC) \cite{BLV:25,BLV:26}. In general relativity, the Einstein equations tie null convergence directly to the null energy condition (NEC), forbidding smooth reversal by positive energy radiation. Regular black hole metrics \cite{B:68,FMM:89,H:06}, proposed black hole-to-white hole geometries \cite{AOS:18,HRS:23,HHR:26,BHS:26,ALS:26}, effective dust collapse \cite{HKSW:22,FHW:24,BCHM:25b}, regular Vaidya solutions \cite{BCR:26}, and local bounds on trapping persistence \cite{Lobo:26} have clarified many facets of these transitions. A central dynamical question remains open: can freely propagating \emph{positive energy} radiation eliminate an initially trapped region and generate a bounded antitrapped region through constraint-consistent gravitational evolution without prescribing the geometry? If so, what governs the fate of the outer horizon?

In this Letter, we answer both questions within the one-function class of spherically symmetric effective gravity theories characterized by $F(R,M)=1-R^2\tilde f(H_0)$, where $H_0=M/R^3$ and $2m_{\mathrm{MS}}=R^3\tilde f(H_0)$ is the geometric Misner--Sharp mass. This class arises in polymerized gravity from requiring a common vacuum geometry with independent test-dust dynamics \cite{GLRSW:25,GL:25}, and shares the spherical dynamics of nonpolynomial quasitopological gravity on locally invertible branches \cite{BCHM:25b,BCHM:26-4D,BCR:26-4D,GL:25}. By coupling two independent streams of canonical null dust, we show that a single physical response, encoded in the effective radial null focusing coupling $G_{\mathrm{eff}}(H_0)\equiv G\tilde f'(H_0)=G\partial_M(2m_{\mathrm{MS}})|_R$, simultaneously governs (i) whether positive energy radiation focuses or defocuses light, (ii) the necessary and sufficient criterion for smooth reversal ($\tilde f>0$, $G_{\mathrm{eff}}<0$), which rules out monotonic models with de Sitter cores such as Hayward's, and (iii) the trapping type of marginal spheres together with the local area law of future outer horizons.

We realize this transition dynamically in a regular reconstruction admitting an anti-de Sitter (AdS) core \cite{ALNV:25,LS:26} and confirm its robustness at larger amplitudes, with unequal fluxes, and in a quadratic reconstruction without a regular center. Evolving constrained positive energy initial data without prescribing horizon motion yields an invariant reversal of an ingoing ray from a disappearing inner trapped pocket into a bounded antitrapped region. Remarkably, the same focusing law explains how subsequent ingoing radiation re-focuses outgoing light emitted at reversal back into a trapped region, while exterior mass conservation keeps the original outer horizon intact, separating a local black hole-to-white hole transition from escape to the original asymptotic exterior.

% ============================================================
% II. MODEL AND DYNAMICS
% ============================================================

\textit{Model and canonical dynamics ---} We couple two independently propagating streams of canonical null dust \cite{BK:97,BH:03} to one-function spherically symmetric polymerized gravity \cite{GLRSW:25,GL:25,GLSW:25}. Using a Gaussian reference dust field of vanishing energy density as a clock \cite{KT:91}, the metric in areal coordinates takes the form
\begin{align}
	ds^2=-dt^2+\Xi^{-2}(dR+Udt)^2+R^2d\Omega^2,
	\label{eq:metric}
\end{align}
where $\Xi>0$ and $-U$ is the areal velocity of normal observers. The future-directed outgoing and ingoing radial null vectors $k_\pm^\mu=(1,-U\pm\Xi,0,0)$ satisfy $k_+\cdot k_-=-2$ and $dR/dt=-U\pm\Xi$, with null expansions $\theta_\pm=2(-U\pm\Xi)/R$. Spheres are trapped when $U>\Xi$ ($\theta_\pm<0$) and antitrapped when $U<-\Xi$ ($\theta_\pm>0$).

The two null dust streams ($s\in\{\mathrm{in},\mathrm{out}\}$) propagate freely along the ingoing and outgoing null characteristics with stress tensor $T_{\mu\nu}^{(\mathrm{nd})}=\rho_{\mathrm{in}}k^-_\mu k^-_\nu+\rho_{\mathrm{out}}k^+_\mu k^+_\nu$, where $\rho_{\mathrm{in}},\rho_{\mathrm{out}}\ge 0$ are the energy densities measured by normal observers. Because the canonical equations transport each stream's current multiplicatively along its own null characteristics (End Matter), nonnegative energy is preserved throughout smooth evolution, while each stream interacts gravitationally with the \emph{counterpropagating} radial null congruence.

The gravitational sector is specified by $\tilde f(H_0)$ through $1+U^2-\Xi^2=R^2\tilde f(H_0)$, with $H_0=M/R^3$. In vacuum, $M$ reduces to the constant Schwarzschild parameter $2m$ (in length units), while in the presence of radiation it obeys the coupled mass balance and radial constraint equations given in the End Matter. Importantly, before fixing the Gaussian clock, the coupled gravity--radiation constraints satisfy the unmodified hypersurface deformation algebra for arbitrary lapses, even where $\tilde f'(H_0)\le 0$ (End Matter and Supplemental Material \cite{SM}).

% ============================================================
% III. EFFECTIVE COUPLING, BRANCH CRITERION, AND HORIZON TYPE
% ============================================================

\textit{Effective focusing coupling and branch criterion ---} For affinely parametrized radial null tangents $\ell_\pm^\mu=I_\pm k_\pm^\mu$ ($I_\pm=dt/d\lambda_\pm>0$), combining the radial Raychaudhuri equation \cite{Raychaudhuri:55} with the gravitational evolution and radial constraint equations yields the exact focusing law (End Matter and \cite{SM})
\begin{align}
	R_{\mu\nu}\ell_\pm^\mu\ell_\pm^\nu
	=8\pi G_{\mathrm{eff}}(H_0)\,T_{\mu\nu}^{(\mathrm{nd})}\ell_\pm^\mu\ell_\pm^\nu,
	\label{eq:focusing}
\end{align}
where $G_{\mathrm{eff}}(H_0)\equiv G\tilde f'(H_0)$ acts as the \emph{effective radial null focusing coupling}, reducing to $G$ in general relativity ($\tilde f'=1$). In terms of the geometric Misner--Sharp mass $2m_{\mathrm{MS}}=R^3\tilde f(H_0)$ \cite{MS:64},
$G_{\mathrm{eff}}(H_0)/G=\tilde f'(H_0)=\partial_M(2m_{\mathrm{MS}})|_R=-RF_M$. Thus, the response of active geometric mass to enclosed canonical mass at fixed areal radius, rather than the value of $\tilde f$, governs how counterpropagating radiation focuses light.

Wherever $\tilde f'<0$, adding canonical mass at fixed radius reduces geometric compactness. If $\tilde f>0$ in this regime, the Misner--Sharp mass remains positive, while counterpropagating radiation with positive energy induces a violation of the NCC despite satisfying the NEC. A similar decoupling of the two conditions occurs in certain branches of higher dimensional Einstein--Gauss--Bonnet gravity \cite{NM:08}. By contrast, on increasing branches ($G_{\mathrm{eff}}>0$), the focusing relation in Eq.~\eqref{eq:focusing} underlies a singularity theorem of Penrose type in quasitopological gravity \cite{DiFilippo:26}. Our analysis identifies the regime in which this positivity assumption fails and demonstrates that its failure permits smooth dynamical reversal.

Local defocusing alone does not guarantee reversal: its integrated impulse must overcome the initial inward speed $W_0=U(t_0,R_0)+\Xi(t_0,R_0)>0$. Normalizing $I_-(t_0)=1$ and integrating Eq.~\eqref{eq:focusing} along an ingoing null geodesic gives
\begin{align}
	\frac{dR}{d\lambda_-}&=-W_0+\mathcal J(t),
	\nonumber\\
	\mathcal J(t)&=-16\pi\!\int_{t_0}^{t}\!I_-R\,G_{\mathrm{eff}}(H_0)\rho_{\mathrm{out}}\,dt'.
	\label{eq:flux}
\end{align}
Reversal occurs when $\mathcal J(t)$ crosses $W_0$ from below at a turning event $t_{\mathcal J}$. Once $W=U+\Xi<0$, one necessarily has $B=U-\Xi=W-2\Xi<0$, so both expansions become strictly positive; this sign change along a given null geodesic is invariant and independent of slicing. In single-stream spacetimes such as regular Vaidya geometries \cite{BCR:26}, the affine radial velocity along that null family is conserved, preventing the interior disappearance of a $\theta_+=0$ marginal pair followed by the formation of a $\theta_-=0$ pair without caustics. Both counterpropagating streams are therefore required.

Equation~\eqref{eq:flux} yields a sharp classification of the entire one-function family. On any smooth dynamically admissible branch in the positive mass sector $H_0>0$, smooth constrained Cauchy data on a finite radial interval with both streams carrying strictly positive energy exist for which an ingoing null ray passes from a trapped sphere into a bounded antitrapped region \emph{if and only if} the branch contains a point $H_*$ satisfying
\begin{align}
	\tilde f(H_*)>0,
	\qquad
	\tilde f'(H_*)<0 \quad [G_{\mathrm{eff}}(H_*)<0].
	\label{eq:branch_criterion}
\end{align}
Necessity follows directly from Eq.~\eqref{eq:flux}: entering antitrapping along a contracting ingoing ray requires marginality ($\tilde f=1/R^2>0$) and a nearby point with $d^2R/d\lambda_-^2>0$, hence $\tilde f'<0$ for $\rho_{\mathrm{out}}>0$. Conversely, whenever Eq.~\eqref{eq:branch_criterion} holds, near marginal contracting data around $R_*=\tilde f(H_*)^{-1/2}$ with balanced positive fluxes acquire a positive leading order radial acceleration driven by $-F_R(R_*,R_*^3H_*)>0$, causing the trapped pocket to disappear and a bounded antitrapped region to form within the domain of dependence (End Matter and \cite{SM}). Any regular branch connected to general relativity ($\tilde f(0)=0$, $\tilde f'(0)=1$) automatically satisfies Eq.~\eqref{eq:branch_criterion} if it has a decreasing segment, as in AdS-core or bounce models.

This criterion immediately rules out smooth positive energy reversal in any monotonically increasing de Sitter-core reconstruction, such as the Hayward model $\tilde f(H_0)=H_0/(1+\ell^2H_0)$ \cite{H:06,LS:26}, where $\ell$ is the regularization length scale and $\tilde f'=(1+\ell^2H_0)^{-2}>0$ everywhere (even allowing negative energy, a prescribed spatially flat interpolation fails both the radial constraint and current transport; see End Matter and \cite{SM}).

\begin{figure*}[t]
	\centering
	\includegraphics[width=\textwidth]{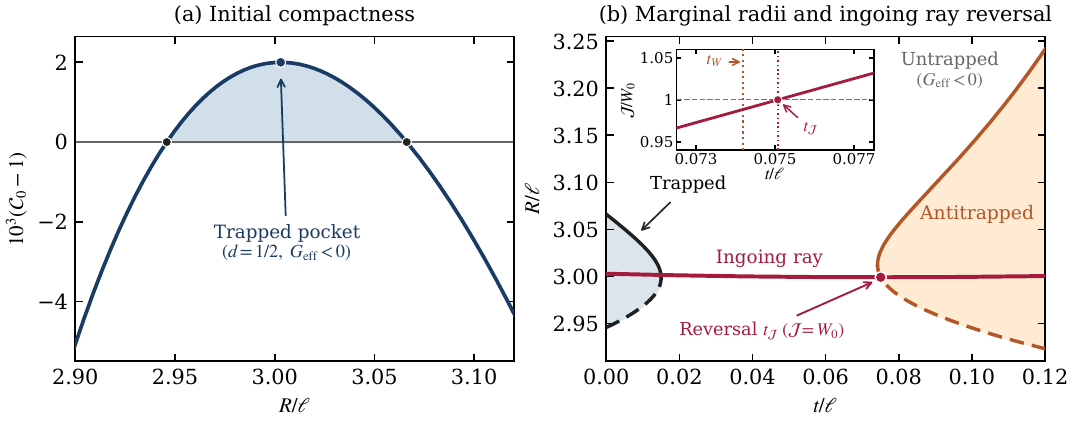}
\caption{
\textbf{Dynamical local black hole-to-white hole transition.}
Positive energy radiation in the AdS-core model at $\delta=0.04$.
(a) Initial excess compactness $10^3(\mathcal C_0-1)$ near $R_p$, peaking at $d=1/2$ where $G_{\mathrm{eff}}<0$; the trapped pocket corresponds to $\mathcal C_0>1$.
(b) Marginal spheres and the ingoing ray launched at $R_p$ (crimson). Solid and dashed curves mark the larger and smaller radii of each inner marginal pair. The inner trapped pocket (black) disappears at $t_B=0.01502\ell$, and a bounded antitrapped region (orange) forms at $t_W=0.07418\ell$. The ray reverses at $t_{\mathcal J}=0.07507\ell$ and $R=2.9993\ell$ (crimson dot), entering the antitrapped region while both streams keep strictly positive energy. The inset resolves the interval between $t_W$ and $t_{\mathcal J}$ ($\mathcal J/W_0=1$).
}
	\label{fig:transition}
\end{figure*}

Remarkably, $G_{\mathrm{eff}}(H_0)$ also constrains the trapping type of marginal spheres, classified by the sign of the transverse null derivative of the vanishing expansion: positive for inner and negative for outer \cite{Hayward:94,Booth:06}. On any sphere where $\theta_+=0$ ($\theta_-=0$) with the other expansion nonzero, the field equations and radial constraint for null dust ($T_{\mu\nu}^{(\mathrm{nd})}k_+^\mu k_-^\nu=0$) yield (End Matter and \cite{SM})
\begin{align}
	k_\mp(\theta_\pm)\big|_{\theta_\pm=0}
	=-\frac{2F_R}{R}
	=\frac{4}{R^2}-6H_0\tilde f'(H_0).
	\label{eq:marginal_type}
\end{align}
Here $F_R\equiv\partial_R F|_M$. For $H_0>0$ and $G_{\mathrm{eff}}\le 0$, the transverse derivative $k_\mp(\theta_\pm)|_{\theta_\pm=0}$ is strictly positive, confining defocusing marginal tubes to be inner (and spacelike when $G_{\mathrm{eff}}<0$ under positive flux). While marginal-pair folds depend on the slicing, the ingoing ray reversal at $t_{\mathcal J}$ is invariant. Conversely, a smooth future outer black hole horizon requires $3H_0\tilde f'>2\tilde f$ and hence $G_{\mathrm{eff}}>0$ (although inner horizons can still occur for $0<3H_0\tilde f'<2\tilde f$). On a future outer horizon, positive ingoing radiation gives $k_+^\mu\nabla_\mu\theta_+=-32\pi G_{\mathrm{eff}}\rho_{\mathrm{in}}\le 0$, ensuring nondecreasing horizon area (End Matter). Unlike Lobo's persistence bound \cite{Lobo:26} for rays emitted from a future outer horizon, our ray begins inside a pocket bounded by future inner marginal spheres and experiences radial null defocusing ($R_{\mu\nu}\ell_-^\mu\ell_-^\nu<0$).

% ============================================================
% IV. DYNAMICAL LOCAL TRANSITION
% ============================================================

\textit{Dynamical local transition ---} To realize Eq.~\eqref{eq:branch_criterion} dynamically, we consider the regular AdS-core reconstruction \cite{ALNV:25,LS:26}. Defining $d=\ell^2H_0$,
\begin{align}
	\ell^2\tilde f(H_0)=\frac{d(1-d)}{(1+d)^2},
	\qquad
	\tilde f'(H_0)=\frac{1-3d}{(1+d)^3},
	\label{eq:ads_core}
\end{align}
which satisfies $\tilde f>0$ and $G_{\mathrm{eff}}<0$ throughout $1/3<d<1$. Unlike the inverse reconstruction function in quasitopological gravity, which becomes multivalued at $d=1/3$, the canonical Hamiltonian remains smooth across this turning point whenever $U\ne 0$. By contrast, single-valued quasitopological gravities restrict regular positive mass vacuum solutions to de Sitter cores \cite{BHMM:26} and cannot smoothly cross $G_{\mathrm{eff}}=0$; treating $\tilde f(H_0)$ as primary thus permits both a regular AdS core and a smooth sign change of $G_{\mathrm{eff}}$ while matching quasitopological dynamics on each locally invertible branch. Regularity of the Hamiltonian domain is verified throughout all monitored evolutions (End Matter and \cite{SM}).

We construct a contracting spherical shell containing a uniform layer of equal, constant positive energy densities ($\rho_{\mathrm{in},0}=\rho_{\mathrm{out},0}>0$), whose opposing momentum fluxes cancel. Choosing the radial mass offset so that the initial compactness $\mathcal C_0=R^2\tilde f(M_0/R^3)$ peaks within the uniform layer at $R_p\simeq 3\ell$ ($d_0=1/2$, where $G_{\mathrm{eff}}<0$), a small parameter $\delta$ controls the excess compactness $\mathcal C_0(R_p)-1=5\delta^2/4$ while keeping the angular curvature $\mathcal C_0(R_p)/R_p^2=1/(9\ell^2)$ fixed (End Matter). Small $\delta$ therefore probes near marginal trapping at high curvature rather than a weak field limit.

Simultaneous evolution of both radiation streams and the geometry, consistent with the constraints, at $\delta=0.04$ ($\mathcal C_0(R_p)-1=0.002$) yields the transition in Fig.~\ref{fig:transition}. The future inner marginal pair bounding the initial trapped pocket disappears at $t_B\simeq 0.015\ell$, followed by an untrapped interval before a bounded antitrapped region enclosed by past inner marginal spheres forms at $t_W\simeq 0.074\ell$. Crucially, the ingoing null ray launched at $R_p$ crosses the reversal threshold $\mathcal J/W_0=1$ at the invariant turning event $t_{\mathcal J}\simeq 0.075\ell$ ($R\simeq 3.00\ell$), entering the antitrapped region and reaching $\mathcal J/W_0\simeq 1.58$ by $t=0.12\ell$ \cite{SM}. Both streams retain strictly positive energy, the constraints converge at second order, and, in contrast to effective dust collapse with shocks \cite{HKSW:22,FHW:24}, no shell crossings or caustics form during this early Gaussian evolution.

The transition is not restricted to small $\delta$, balanced fluxes, or geometries with a regular AdS core. It persists for amplitudes ranging from $\delta=0.001$ to $\delta=0.10$ and for unequal stream densities ($q\equiv\rho_{\mathrm{out},0}/\rho_{\mathrm{in},0}=0.70,1.30$). At $\delta=0.10$, nonlinear effects lead to the formation of the antitrapped region $5.4\%$ earlier than predicted by the linear approximation at finite $\delta$. The transition also occurs in the quadratic reconstruction $\ell^2\tilde f(H_0)=d(1-d)$, which satisfies Eq.~\eqref{eq:branch_criterion} for $1/2<d<1$, despite the absence of a regular center in its vacuum geometry for $M>0$ (End Matter Table~\ref{tab:convergence} and \cite{SM}).

% ============================================================
% V. CAUSAL REACH AND PERSISTENT OUTER HORIZON
% ============================================================

\textit{Causal reach and persistent outer horizon ---} Does light from the newly formed antitrapped region escape to distant observers? The focusing law and exterior trapping structure yield three complementary results. First, by Eq.~\eqref{eq:marginal_type}, any smooth future outer horizon lies in $G_{\mathrm{eff}}>0$, so positive energy influx cannot shrink its area.

Second, on any smooth asymptotically flat areal slice ($H_0\to 0$ as $R\to\infty$) containing a marginal sphere at $R_*$ on a decreasing positive branch ($\tilde f(H_*)=1/R_*^2$, $\tilde f'(H_*)<0$), continuity requires a larger radius $R'>R_*$ with slightly smaller $H_0(R')$, hence $\tilde f(H_0(R'))>\tilde f(H_*)$ and $\mathcal C(R')>1$. Contracting exterior data must therefore host trapped spheres further out, forming a separate outer trapped region if an untrapped band intervenes. For the AdS-core model \eqref{eq:ads_core}, any such positive energy slice with a strictly trapped sphere satisfies the mass bound $M_\infty\ge M(R_b)>M_c\simeq 4.91\ell$, with its outermost marginal boundary $R_b>R_e\simeq 3.51\ell$ lying on the low-density branch ($d_b<d_e\simeq 0.114$) as a future outer horizon prevented by the area law from reaching degeneracy at $R_e$ (End Matter and \cite{SM}).

\begin{figure}[tbp]
	\centering
	\includegraphics[width=\columnwidth]{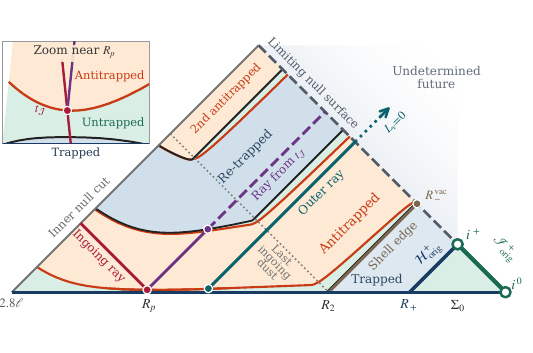}
\caption{
\textbf{Causal reach of the local transition.}
Conformal diagram of the compact shell ($\delta=0.04$), showing numerically evolved marginal curves $R_u=0$ (red-orange) and $R_v=0$ (black) from the inner null cut of initial radius $\alpha=2.8\ell$ to the shell edge at $R_2=3.6\ell$. The inset zooms vertically near $R_p$. The ingoing ray (red) reverses at $t_{\mathcal J}$; the outgoing ray from reversal (purple) becomes trapped again (dashed where $dR/d\lambda_+<0$). A second antitrapped region forms further inward. The outer ray (teal) stays antitrapped and expanding up to the limiting null surface $\eta=\eta_*$ (dashed gray), representing the future limit of the exterior vacuum development. The shell edge (brown) approaches the inner vacuum horizon $R_-^{\mathrm{vac}}\simeq 3.59\ell$, while the original outer horizon $\mathcal H^+_{\mathrm{orig}}$ ($R_+\simeq 31.1\ell$) persists. Exterior vacuum is schematic; the dotted teal continuation beyond $\eta_*$ illustrates $L_v=0$ \cite{SM}.
}
	\label{fig:causal}
\end{figure}

Third, we match the $\delta=0.04$ shell smoothly inward to an initially flat vacuum cavity ($M_0=0$, $F=1$) and outward to an asymptotically flat vacuum beyond $R_2=3.6\ell$. Because $\ell^2\tilde f\le 1/8$, all regular spheres with $R<\sqrt{8}\ell\simeq 2.83\ell$ are untrapped. By characteristic causality, the transition near $R\simeq 3\ell$ and all tracked outgoing rays are causally independent of subsequent interactions with the center. Initially, four marginal spheres appear: two enclosing the inner pocket near $3\ell$, one near $3.59\ell$ in the outer density layer, and the outer vacuum horizon at $R_+\simeq 31.1\ell$ ($M_\infty\simeq 31.2\ell$) \cite{SM}. Since the shell stays inside $R_+$, $\mathcal H^+_{\mathrm{orig}}$ is causally unaffected, preventing escape to $\mathscr I^+_{\mathrm{orig}}$ within the determined development [Fig.~\ref{fig:causal}].

Because the Gaussian normal congruence forms a coordinate caustic in the outer outgoing-only region, we follow outgoing rays via regular double-null evolution, $ds^2=-A\,du\,dv+R^2d\Omega^2$, with ingoing luminosity $L_v=4\pi GR^2T_{vv}^{(\mathrm{nd})}$. Setting $(u,v)=(-R,R)$ on the initial slice $\Sigma_0$ (so $v=R_2$ marks the last ingoing dust characteristic) and using an edge affine ingoing coordinate $\eta$ beyond $v=R_2$, the future limit of the exterior vacuum development lies at finite $\eta=\eta_*$ \cite{SM}. This caustic reflects a breakdown of the Gaussian slicing while the arbitrary lapse spherical evolution stays inside its smooth Hamiltonian domain (End Matter and \cite{SM}), though global continuation of a four-dimensional mimetic reference field remains open.

The same focusing law now acts symmetrically in reverse. Inside the antitrapped region ($R_u>0$), positive ingoing radiation gives $M_v=-4L_vR_u/A<0$: decreasing $M$ and increasing $R$ drive $H_0=M/R^3$ down into the attractive regime $G_{\mathrm{eff}}>0$, reached by all tracked outgoing rays while still antitrapped. Whether a ray becomes trapped again or stays expanding then depends on the remaining integrated ingoing flux (once $L_v=0$, its affine radial velocity is conserved).

Three distinct outgoing fates emerge [Fig.~\ref{fig:causal} and \cite{SM}]. First, the outgoing ray emitted directly at reversal $t_{\mathcal J}$ (and a ray from its timelike future) crosses $R_u=0$, traverses an untrapped band, and becomes \emph{trapped again} across $R_v=0$ near $R\simeq 4.38\ell$ (on the low-density outer-horizon branch $d<d_e$), reaching $\eta=\eta_*$ contracting. Crucially, re-trapping of the ray originating at $t_{\mathcal J}$ occurs at $v\simeq 3.29\ell<R_1=3.5\ell$. Its entire initial domain of dependence therefore lies strictly within the uniform radiation layer, ensuring causal independence from the outer density layer, the matching to the exterior vacuum, and the outer Gaussian caustic. Further inward, along a distinct family of outgoing characteristics that re-enter contraction (e.g., $\alpha=2.84\ell$), continued ingoing flux gives $M_v>0$ and drives $H_0$ back into $G_{\mathrm{eff}}<0$, generating a second antitrapped region before $v=R_2$ \cite{SM}. Second, intermediate rays from the future of the initial trapped pocket cross $R_u=0$ yet reach $\eta=\eta_*$ \emph{untrapped and expanding} \cite{SM}. Third, an outer ray spacelike separated from the reversal encounters less ingoing radiation, remaining \emph{antitrapped and expanding} across the last ingoing dust characteristic up to $\eta=\eta_*$ (an illustrative $L_v=0$ continuation leaves antitrapping across a past outer marginal sphere distinct from $\mathcal H^+_{\mathrm{orig}}$ \cite{SM}). Escape to any other asymptotic region depends on data beyond $\eta_*$.

% ============================================================
% VI. CONCLUSIONS
% ============================================================

\textit{Conclusions ---} The mass response coupling $G_{\mathrm{eff}}=G\tilde f'(H_0)=G\partial_M(2m_{\mathrm{MS}})|_R$ unifies interior null defocusing, late time re-trapping, and exterior horizon mechanics across one-function polymerized gravity and, on locally invertible branches, nonpolynomial quasitopological gravity. Where $\tilde f>0$ and $G_{\mathrm{eff}}<0$, positive energy radiation violates the NCC without violating the NEC, enabling an invariant local black hole-to-white hole transition across spacelike inner marginal tubes without prescribing the geometry. Yet in the compact shell, the same law re-traps outgoing light emitted at reversal once ingoing radiation restores $G_{\mathrm{eff}}>0$, while preserving the area and causal isolation of the original outer horizon within the determined development.

Three main frontiers remain open: (i) embedding this radiative reversal in smooth collapse from an initially untrapped state, including the dynamical generation of outgoing radiation; (ii) late time inner horizon tidal stability (since bounded $m_{\mathrm{MS}}$ does not preclude exponential blueshift amplification \cite{PI:90,LS:26-mass-inflation,SM}), together with nonspherical stability where $G_{\mathrm{eff}}<0$ and covariant extension across $\tilde f'=0$ \cite{GL:25}; and (iii) whether self-consistent evaporation can drive $M_\infty$ toward $M_c$, closing the outer horizon and exposing interior transitions to the original asymptotic exterior.

\textit{Acknowledgments ---} We would like to thank Viqar Husain for useful discussions and helpful comments. This work is supported by the National Natural Science Foundation of China (Grant No. 12505081) and the start-up funding from Westlake University. I.S. is supported by the Institute for Theoretical Sciences at Westlake University.

\textit{Data availability ---} The Python scripts and numerical data supporting the findings of this Letter will be made publicly available upon publication and are available from the authors upon reasonable request.

% ============================================================
% END MATTER
% ============================================================

\clearpage
\onecolumngrid

\begin{center}
	\pdfbookmark[1]{End Matter}{endmatter}
	\Large\bfseries End Matter
\end{center}

\twocolumngrid

\textit{Canonical dynamics and constraint algebra ---} Each null dust stream $s\in\{\mathrm{in},\mathrm{out}\}$ ($\sigma_{\mathrm{in}}=+1$, $\sigma_{\mathrm{out}}=-1$) is described by a canonical pair $(\psi_s,\Pi_s)$ obeying
\begin{align}
	\partial_t\psi_s&=(U+\sigma_s\Xi)\partial_R\psi_s,
	\nonumber\\
	\partial_t\Pi_s&=\partial_R\!\left[(U+\sigma_s\Xi)\Pi_s\right],
	\label{eq:null_transport}
\end{align}
with radial currents $j_s=\Pi_s\partial_R\psi_s/R$ and normal observer densities $\rho_s=\sigma_s\Xi^2 j_s/(4\pi R)$, so nonnegative energy requires $j_{\mathrm{in}}\ge 0$ and $j_{\mathrm{out}}\le 0$. Equation~\eqref{eq:null_transport} yields multiplicative current transport,
\begin{align}
	&\big[\partial_t-(U+\sigma_s\Xi)\partial_R\big]j_s
	\nonumber\\
	&\quad=\left[2\partial_R(U+\sigma_s\Xi)+\frac{U+\sigma_s\Xi}{R}\right]j_s,
	\label{eq:em_current_transport}
\end{align}
preserving the sign of $j_s$ along smooth null characteristics.

Let $D_t=\partial_t-U\partial_R$ denote the derivative along the future unit normal. For vanishing reference density, the gravitational evolution and mass equations are
\begin{align}
	D_t U&=V+G_{\mathrm{eff}}(H_0)\Xi^2(j_{\mathrm{in}}-j_{\mathrm{out}}),
	\nonumber\\
	D_t \Xi&=-G_{\mathrm{eff}}(H_0)\Xi^2(j_{\mathrm{in}}+j_{\mathrm{out}}),
	\label{eq:em_evolution}
\end{align}
with $V=R[-\tilde f(H_0)+\frac32 H_0\tilde f'(H_0)]$, and
\begin{align}
	D_t M&=2GR\Xi^2\big[(U+\Xi)j_{\mathrm{in}}-(U-\Xi)j_{\mathrm{out}}\big],
	\nonumber\\
	\partial_R M&=2GR\Xi\big[(U+\Xi)j_{\mathrm{in}}+(U-\Xi)j_{\mathrm{out}}\big].
	\label{eq:em_constraint}
\end{align}
Defining $\mathcal E$ as the residual of the radial constraint, on the reconstruction surface $\mathcal E_{\mathrm{rec}}\equiv 1+U^2-\Xi^2-R^2\tilde f(H_0)=0$ (preserved by $D_t\mathcal E_{\mathrm{rec}}=0$), Eqs.~\eqref{eq:em_current_transport}--\eqref{eq:em_constraint} give
\begin{align}
	D_t\mathcal E&=h\mathcal E, \qquad
	h=\partial_R U-G_{\mathrm{eff}}(H_0)\Xi(j_{\mathrm{in}}+j_{\mathrm{out}}),
	\label{eq:em_constraint_propagation}
\end{align}
so initially constrained data remain constrained under smooth evolution.

Before fixing the Gaussian clock, starting from the spherical gravitational variables $(E^x,E^\varphi,K_x,K_\varphi)$, we introduce the canonical pairs $(R,P)$ and $(\Lambda,p)$ with $R=\sqrt{E^x}$, $\Lambda=E^\varphi/R$, $\Xi=R'/\Lambda$, $p=-RK_\varphi/G$, and $P=-(2RK_x+\Lambda K_\varphi)/G$ \cite{SM}. In terms of $b=-Gp/R^2$, $\mathcal R_1=(\Xi^2-1)/R^2$, and the canonical mass $\mathfrak m(R,p,\Xi)=R^3H_0(b,\mathcal R_1)/(2G)$, the gravitational constraints take the form $C_g=-(\Lambda\mathfrak m_R+PU+c\Xi')$ ($U=\mathfrak m_p$, $c=\mathfrak m_\Xi/\Xi$) and $D_g=PR'-\Lambda p'$ \cite{GL:25}. On dynamically reconstructed branches (and regular turning points by continuity, including $\tilde f'\le 0$), the reconstruction identities yield
\begin{align}
    \beta_{\mathrm{grav}}=Uc_p-cU_p
    =\tfrac12\bigl(H_{0,b}H_{0,b\mathcal R_1}-H_{0,\mathcal R_1}H_{0,bb}\bigr)=1,
    \label{eq:em_beta}
\end{align}
ensuring $\{C_g[N],C_g[L]\}=D_g[\Lambda^{-2}(NL'-LN')]$ for compactly supported lapses $N,L$. For each null dust stream, $C_s=\sigma_s P_{\psi_s}\psi_s'/\Lambda$ and $D_s=P_{\psi_s}\psi_s'$ ($P_{\psi_s}=R'\Pi_s$) satisfy $\{C_s[N],C_s[L]\}=D_s[\Lambda^{-2}(NL'-LN')]$. The two streams commute, and antisymmetrized mixed gravity--matter brackets vanish because $C_s$ depends algebraically on the spatial metric while $C_g$ contains no radial derivatives of gravitational momenta \cite{SM}. Hence,
\begin{align}
	\{C_{g+\mathrm{nd}}[N],C_{g+\mathrm{nd}}[L]\}=D_{g+\mathrm{nd}}\!\bigl[\Lambda^{-2}(NL'-LN')\bigr],
	\label{eq:em_algebra}
\end{align}
preserving the classical structure function $q^{xx}=\Lambda^{-2}$ even where $G_{\mathrm{eff}}\le 0$: $\beta_{\mathrm{grav}}=1$ governs reference-energy independence \cite{GL:25}, while $G_{\mathrm{eff}}/G=-R\partial_M F|_R$ governs mass response and may flip sign without altering the algebra.

\textit{Null focusing and local existence ---} Differentiating $1+U^2-\Xi^2=R^2\tilde f(H_0)$ radially gives $2R(U\partial_R U-\Xi\partial_R\Xi+V)=\tilde f'(H_0)\partial_R M$. Combining this identity with Eqs.~\eqref{eq:em_evolution} and~\eqref{eq:em_constraint} on $\mathcal E=0$ yields, for $B=U-\Xi$ and $W=U+\Xi$,
\begin{align}
	(k_-^\mu\nabla_\mu+h)W&=-4G_{\mathrm{eff}}\Xi^2 j_{\mathrm{out}},
	\nonumber\\
	(k_+^\mu\nabla_\mu+h)B&=4G_{\mathrm{eff}}\Xi^2 j_{\mathrm{in}}.
	\label{eq:em_null_evolution}
\end{align}
For $\ell_-^\mu=I_-k_-^\mu$, $dR/d\lambda_-=-I_-W$ and $k_-^\mu\nabla_\mu\ln I_-=h$, so
\begin{align}
	\frac{d^2R}{d\lambda_-^2}=-I_-^2(k_-^\mu\nabla_\mu+h)W=-16\pi R\,G_{\mathrm{eff}}I_-^2\rho_{\mathrm{out}}.
	\label{eq:em_null_acceleration}
\end{align}
Using $R_{\mu\nu}\ell_-^\mu\ell_-^\nu=-2R^{-1}d^2R/d\lambda_-^2$ and $T_{\mu\nu}^{(\mathrm{nd})}\ell_-^\mu\ell_-^\nu=4I_-^2\rho_{\mathrm{out}}$ yields Eq.~\eqref{eq:focusing}; integrating from $t_0$ with $I_-(t_0)=1$ gives Eq.~\eqref{eq:flux}.

To prove sufficiency in Eq.~\eqref{eq:branch_criterion}, assume $\tilde f(H_*)>0$ and $\tilde f'(H_*)<0$ at $H_*>0$, and use conformal double-null coordinates $ds^2=-e^Sdu\,dv+R^2d\Omega^2$ ($u=t-x$, $v=t+x$, where $t$ is conformal rather than Gaussian reference time). Setting $R_*=\tilde f(H_*)^{-1/2}$ and $\chi(x)=1+(x/x_0)^2$ on $|x|<2x_0$, we prescribe small-$\delta$ Cauchy data
\begin{align}
    R_0(x)&=R_*+\delta\!\left(x+\frac{x^3}{3x_0^2}\right),
    \nonumber\\
    R_{t,0}&=-2\delta,\qquad S_0=S_{t,0}=0,
    \nonumber\\
    H_0(x)&=\tilde f^{-1}_{\mathrm{loc}}\!
    \left(\frac{1+\delta^2[4-\chi(x)^2]}{R_0(x)^2}\right),
    \label{eq:em_existence_data}
\end{align}
with $M_0=R_0^3H_0$. Initially $2R_u=-\delta(2+\chi)$ and $2R_v=\delta(\chi-2)$, trapping precisely $|x|<x_0$. Choosing luminosities $L_u(-x)=L_v(x)=R_0[2R_{xx,0}-F_R(R_0,M_0)]/(-4\tilde f'(H_0))$ enforces both null constraints identically, and $g\equiv -F_R(R_*,R_*^3H_*)=R_*[2\tilde f(H_*)-3H_*\tilde f'(H_*)]>0$ ensures strictly positive luminosities for small $\delta$. Eliminating $H_0$ via $\tilde f^{-1}_{\mathrm{loc}}$ yields a smooth semilinear wave system whose solution obeys $2R_u/\delta=s-2-\chi(x)+O(\delta)$ and $2R_v/\delta=s-2+\chi(x)+O(\delta)$ with $s=gt/\delta$. Thus trapping disappears at $t_B=\delta/g+O(\delta^2)$, bounded antitrapping forms at $t_W=3\delta/g+O(\delta^2)$, and the ingoing ray $v=0$ enters it within the domain of dependence \cite{SM}.

\begin{table}[tbp]
	\centering
	{\footnotesize
		\setlength{\tabcolsep}{2.5pt}
		\begin{ruledtabular}
			\begin{tabular}{lccccc}
				Model & $N$ & $t_B/\ell$ & $t_W/\ell$ & $t_{\mathcal J}/\ell$ & $\epsilon_{\mathrm{rel}}$ \\
				\colrule
				AdS core & 401  & 0.03775406 & 0.17630410 & 0.18861268 & $1.27\times 10^{-5}$ \\
				& 801  & 0.03775401 & 0.17630435 & 0.18861231 & $3.18\times 10^{-6}$ \\
				& 1601 & 0.03775400 & 0.17630441 & 0.18861221 & $7.96\times 10^{-7}$ \\
				\colrule
				Quadratic & 401  & 0.01470897 & 0.06839480 & 0.07102630 & $3.37\times 10^{-6}$ \\
				& 801  & 0.01470901 & 0.06839485 & 0.07102627 & $8.43\times 10^{-7}$ \\
				& 1601 & 0.01470901 & 0.06839484 & 0.07102625 & $2.11\times 10^{-7}$ \\
			\end{tabular}
		\end{ruledtabular}
	}
	\caption{\textbf{Numerical convergence at three resolutions.}
Results for the AdS-core and quadratic reconstructions at $\delta=0.10$ ($\mathcal C_p-1=0.0125$), with radial grid size $N$, Gaussian event times $t_B$, $t_W$, $t_{\mathcal J}$, and relative constraint residual $\epsilon_{\mathrm{rel}}\equiv\max|\mathcal E/\partial_R M|$ over $\partial_R M\ne0$.}
	\label{tab:convergence}
\end{table}

\textit{Horizon mechanics and Hayward obstruction ---} On $\theta_+=0$ ($B=0$, $U=\Xi>0$) and $\theta_-=0$ ($W=0$, $U=-\Xi<0$), Eqs.~\eqref{eq:em_evolution}--\eqref{eq:em_constraint} and the radial reconstruction derivative cancel all explicit matter terms, yielding $k_-^\mu\nabla_\mu B|_{B=0}=k_+^\mu\nabla_\mu W|_{W=0}=2V$ and hence $k_\mp(\theta_\pm)|_{\theta_\pm=0}=-4V/R=4/R^2-6H_0\tilde f'(H_0)$ [Eq.~\eqref{eq:marginal_type}]. For a future outer marginal tube ($\theta_+=0$, $k_-\theta_+<0$), the outward tangent $X^\mu=k_+^\mu-\alpha k_-^\mu$ with $X(\theta_+)=0$ gives
\begin{align}
    X(R)=2\Xi\frac{-32\pi G_{\mathrm{eff}}\rho_{\mathrm{in}}}{k_-^\mu\nabla_\mu\theta_+}\geq 0
    \label{eq:em_area_law}
\end{align}
for $G_{\mathrm{eff}}>0$ and $\rho_{\mathrm{in}}\ge 0$, ensuring nondecreasing area.

In the AdS-core model \eqref{eq:ads_core}, $\mathcal C=(M/\ell)^{2/3}h(d)$ with $h(d)=d^{1/3}(1-d)/(1+d)^2$ maximized at $d_e=(9-\sqrt{73})/4=0.1140$, giving $M_c=\ell h(d_e)^{-3/2}=4.9097\ell$ and $R_e=3.5052\ell$. On smooth asymptotically flat areal slices ($\Xi>0$, $M\ge 0$, $\rho_s\ge 0$), Eq.~\eqref{eq:em_constraint} implies $\partial_R M\ge -K(R)(M-M_c)_+$ with integrable $K=16\pi GR^2(\rho_{\mathrm{in}}+\rho_{\mathrm{out}})/[3M_c\Xi(|U|+\Xi)]$. Integrating outward from any strictly trapped sphere ($M>M_c$) yields $M_\infty\ge M(R_b)>M_c$ at $R_b=\sup\{R:\mathcal C>1\}$, forcing $d_b<d_e$, $R_b>R_e$, and $F_R>0$ (future outer for contracting data) \cite{SM}.

For the Hayward model $\tilde f=H_0/(1+\ell^2H_0)$, a prescribed spatially flat interpolation $\Xi=1$, $U=\beta(t)U_{\mathrm{abs}}$ [$U_{\mathrm{abs}}=R\sqrt{\tilde f(2m_0/R^3)}$, $\beta: +1\to -1$] requires negative energies $j_{\mathrm{in}}=-j_{\mathrm{out}}=\dot\beta U_{\mathrm{abs}}/(2G)<0$ at $\beta=0$ ($\dot\beta<0$), violates the radial constraint ($\mathcal E=-2R\dot\beta U_{\mathrm{abs}}>0$), and contradicts $\partial_R(Rj_{\mathrm{in}})=0$ demanded by current transport for $\Xi=1$ \cite{SM}.

\textit{Initial data and numerical convergence ---} We evolve $(U,\Xi,M,a_{\mathrm{in}},a_{\mathrm{out}})$ with $\partial_R\psi_s=a_s$, $\Pi_s=\sigma_s a_s$, and $\partial_t a_s=\partial_R[(U+\sigma_s\Xi)a_s]$, preserving $\rho_s=\Xi^2a_s^2/(4\pi R^2)\ge 0$. We evaluate $\tilde f(M/R^3)$ directly using second-order spatial differences (centered in the interior and one-sided at the endpoints) and fourth-order Runge--Kutta integration ($\Delta t\le\Delta R/4$), keeping the monitored domain causally separated from numerical boundaries \cite{SM}.

In the AdS-core shell, setting $\rho_{\mathrm{in},0}=\rho_{\mathrm{out},0}=3/(16\pi G\ell^2)$ gives $M_0=(R^3-a^3)/\ell^2$; choosing $a=R_p/2^{1/3}$ with $R_p=3\ell\sqrt{1+5\delta^2/4}$ places the compactness peak $\mathcal C_p=1+5\delta^2/4$ at $d_0=1/2$, while $U_0=3\delta R/(2R_p)$ yields $(U_0,\Xi_0)=(3\delta/2,\delta)$ and $B_0:W_0=1:5$ at $R_p$. Balanced fluxes give equal initial rates $D_tB=D_tW=-4R_p/(9\ell^2)$, so $t_W\simeq 5t_B$ to leading order (a ratio depending on the initial contraction ratio and slicing). The Hamiltonian is smooth for $-1/8<r_1<1$ [$r_1=\ell^2(\Xi^2-1)/R^2$], where $1+8r_1=[(1-3d)/(1+d)]^2+8(\ell U/R)^2>0$ for $U\ne 0$ even at $d=1/3$. For the quadratic model $\ell^2\tilde f=d(1-d)$, $a=R_p/4^{1/3}$ and $R_p=(4\ell/\sqrt{3})\sqrt{1+5\delta^2/4}$ place the peak at $d_p=3/4$ with $H_{0,b}^2=4[\mathcal R_1+\tilde f]$ and $\min(1+4r_1)=0.0482>0$ \cite{SM}. Table~\ref{tab:convergence} confirms second-order convergence of $\epsilon_{\mathrm{rel}}$ ($\mathcal E_{\mathrm{rec}}$ monitored independently), with $N=1601$ normalized affine flux errors of $1.03\times 10^{-6}$ (AdS core) and $6.92\times 10^{-7}$ (quadratic).

% ============================================================
% SUPPLEMENTAL MATERIAL
% ============================================================

\onecolumngrid
\clearpage
\pdfbookmark[0]{Supplemental Material}{supplement}

\begingroup
\centering
{\large\bfseries Supplemental Material for ``Radial null defocusing and local black hole-to-white hole transitions from positive energy radiation''\par}
\vspace{11.5pt}
Hongguang Liu\orcidlink{0000-0002-1059-045X}\textsuperscript{1,2,\,\href{mailto:liuhongguang@westlake.edu.cn}{$\ast$}}
and Ioannis Soranidis\orcidlink{0000-0002-8652-9874}\textsuperscript{1,2,\,\href{mailto:ioannis.soranidis@westlake.edu.cn}{$\dagger$}}\par
\vspace{3.5pt}
{\small\itshape
\textsuperscript{1}Institute for Theoretical Sciences, and Departments of Physics and Astronomy, Westlake University, Hangzhou 310030, China\par
\textsuperscript{2}Institute of Natural Sciences, Westlake Institute for Advanced Study, Hangzhou 310024, China\par}
\endgroup

\begingroup
\small
\setlength{\leftskip}{\dimexpr(\textwidth-400pt)/2\relax}
\setlength{\rightskip}{\leftskip}
\setlength{\parindent}{1em}
\vspace{14pt}

	\vspace*{0.2cm}
	
	This Supplemental Material provides the canonical Hamiltonian derivation, arbitrary lapse constraint algebra, constraint propagation, null focusing identities, proof of the necessary-and-sufficient branch criterion, Hayward obstruction, initial data construction, small-$\delta$ expansion, multi-model numerical convergence tests, slice mass-threshold proof, causal analysis, and inner-horizon curvature amplification supporting the Letter.
	
\par
\endgroup
\vspace{18pt}
\twocolumngrid

% Restart supplemental counters and give their PDF links distinct destinations.
\setcounter{section}{0}
\setcounter{subsection}{0}
\setcounter{equation}{0}
\setcounter{figure}{0}
\setcounter{table}{0}
\renewcommand{\theHequation}{S\arabic{equation}}
\renewcommand{\theHfigure}{S\arabic{figure}}
\renewcommand{\theHtable}{S\arabic{table}}
\pagestyle{manuscriptplain}
\setcounter{secnumdepth}{2}
\renewcommand{\theequation}{S\arabic{equation}}
\renewcommand{\thefigure}{S\arabic{figure}}
\renewcommand{\thetable}{S\arabic{table}}

% ============================================================
% I. INTRODUCTION
% ============================================================

\begin{widetext}
	\begingroup
	\centering
	\textbf{Guide to the Letter and Supplemental Material}\par\smallskip
	
	\begin{tabular}{ll}
	\hline\hline
	Letter / End Matter & Supplemental Material\\ \hline
	\multicolumn{2}{l}{\emph{Main Letter}}\\
	Eq.~(1) & Eqs.~\eqref{eq:SM-areal-metric}, \eqref{eq:SM-radial-null-vectors}\\
	Eq.~(2) & Eq.~\eqref{eq:SM-focus-exact-law}\\
	Eq.~(3) & Eqs.~\eqref{eq:SM-focus-integrated-velocity}--\eqref{eq:SM-focus-threshold}\\
	Eq.~(4) & Sec.~\ref{sec:SM-branch-criterion}, Eq.~\eqref{eq:SM-branch-criterion}\\
	Eq.~(5) & Eqs.~\eqref{eq:SM-causal-outer-derivative}, \eqref{eq:SM-causal-past-derivative}\\
	Eq.~(6) & Eq.~\eqref{eq:SM-AdS-reconstruction}\\ \hline
	\multicolumn{2}{l}{\emph{End Matter}}\\
	Eq.~(7) & Eqs.~\eqref{eq:SM-areal-transport}, \eqref{eq:SM-energy-current}\\
	Eq.~(8) & Eq.~\eqref{eq:SM-current-evolution}\\
	Eq.~(9) & Eqs.~\eqref{eq:SM-U-evolution}, \eqref{eq:SM-Xi-evolution}, \eqref{eq:SM-V-definition}\\
	Eq.~(10) & Eqs.~\eqref{eq:SM-mass-balance}, \eqref{eq:SM-radial-mass-constraint}\\
	Eq.~(11) & Eqs.~\eqref{eq:SM-focus-residual}, \eqref{eq:SM-focus-h}, \eqref{eq:SM-focus-constraint-propagation}\\
	Eq.~(12) & Sec.~\ref{sec:SM-arbitrary-lapse}, Eqs.~\eqref{eq:SM-lapse-mass}--\eqref{eq:SM-lapse-unity}\\
	Eq.~(13) & Sec.~\ref{sec:SM-arbitrary-lapse}, Eq.~\eqref{eq:SM-arbitrary-lapse-algebra}\\
	Eq.~(14) & Eq.~\eqref{eq:SM-focus-radial-identity}; Eqs.~\eqref{eq:SM-focus-W-offconstraint}, \eqref{eq:SM-focus-B-offconstraint} ($\mathcal E=0$)\\
	Eq.~(15) & Eqs.~\eqref{eq:SM-focus-affine-equation}, \eqref{eq:SM-focus-ingoing-velocity}, \eqref{eq:SM-focus-ingoing-proper}\\
	Eq.~(16) & Sec.~\ref{sec:SM-branch-criterion}, Eq.~\eqref{eq:SM-existence-cauchy-data}\\
	Eq.~(17) & Eqs.~\eqref{eq:SM-causal-alpha}, \eqref{eq:SM-causal-area-radius}, \eqref{eq:SM-causal-area-law}\\ \hline
	\multicolumn{2}{l}{\emph{Figures and Table}}\\
	Fig.~1 & Secs.~\ref{sec:SM-shell}, \ref{sec:SM-numerical-validation}\\
	Fig.~2 & Sec.~\ref{sec:SM-causal-structure}, Figs.~\ref{fig:SM-causal-signal} and \ref{fig:SM-causal-diagnostics}, Table~\ref{tab:SM-interior-probes}\\
	Table~I & Sec.~\ref{sec:SM-larger-quadratic}, Table~\ref{tab:SM-larger-quadratic}\\
	\hline\hline
\end{tabular}

\par\smallskip
\begin{minipage}{0.94\textwidth}\small
	The equation, figure, and table numbers in the first
	column refer to the Letter and its End Matter.
	Supplemental equations, figures, and tables carry
	the prefix S.
\end{minipage}
\par\endgroup
\end{widetext}

\section{Canonical formulation of radial null dust}\label{sec:SM-null-dust}

Following Refs.~\cite{BK:97,BH:03}, we describe the two independent streams of radial null dust by scalar potentials $\psi_s$ and auxiliary fields $\Lambda_s$, where $s\in\{\mathrm{in},\mathrm{out}\}$. The matter action is
\begin{align}
	S_{\mathrm{nd}}=-\frac12\sum_s\int d^4x\sqrt{-g} \Lambda_s g^{\mu\nu}
	\partial_\mu\psi_s\partial_\nu\psi_s .
	\label{eq:SM-null-action}
\end{align}
Variation with respect to $\Lambda_s$ and $\psi_s$ gives, respectively,
\begin{align}
	g^{\mu\nu}\partial_\mu\psi_s\partial_\nu\psi_s=0, \quad \nabla_\mu(\Lambda_s\nabla^\mu\psi_s)=0.
	\label{eq:SM-null-condition}
\end{align}
The gradients of the potentials are null and generate affinely parametrized geodesic congruences, since
\begin{align}
	\nabla^\nu\psi_s\nabla_\nu\nabla_\mu\psi_s
	=\frac12\nabla_\mu
	\left(\nabla^\nu\psi_s\nabla_\nu\psi_s\right)=0.
\end{align}
Variation with respect to the metric yields, on the null constraint surface,
\begin{align}
	T_{\mu\nu}^{(\mathrm{nd})}
	=\sum_s\Lambda_s\partial_\mu\psi_s\partial_\nu\psi_s.
	\label{eq:SM-null-stress}
\end{align}
The two matter equations in Eq.~\eqref{eq:SM-null-condition} imply separate conservation of the stress tensor of each stream.

We perform the canonical reduction in a spherically symmetric Arnowitt--Deser--Misner (ADM) chart $(t,x)$, with line element
\begin{align}
	ds^2=-N^2dt^2+q_{xx}(dx+N^xdt)^2+R^2(t,x)d\Omega^2, \label{eq:SM-ADM-metric}
\end{align}
where $N$ and $N^x$ are the lapse and radial shift, respectively, and a prime denotes differentiation with respect to $x$. Introducing the angularly integrated volume factor $\mathcal V=4\pi R^2\sqrt{q_{xx}}$ and the future unit normal $n=N^{-1}(\partial_t-N^x\partial_x)$, the reduced matter action becomes
\begin{align}
	S_{\mathrm{nd}}
	=\frac12\sum_s\int dt\,dx\,N\mathcal V\Lambda_s
	\left[(n\psi_s)^2-q^{xx}(\psi_s')^2\right].
	\label{eq:SM-reduced-action}
\end{align}
The canonical momenta are
\begin{align}
	P_{\psi_s}=\frac{\mathcal V\Lambda_s}{N}(\partial_t\psi_s-N^x\psi_s'),\quad 
	P_{\Lambda_s}\approx0, \label{eq:SM-canonical-momenta}
\end{align}
and the Legendre transform gives the canonical Hamiltonian
\begin{align}
	H_{\mathrm{nd}}^{(c)}
	={}&\sum_s\int dx\,\bigg\{
	N\left[\frac{P_{\psi_s}^2}{2\mathcal V\Lambda_s}
	+\frac{\mathcal V\Lambda_s}{2}q^{xx}(\psi_s')^2\right]
	\nonumber\\
	&\hspace{19mm}+N^xP_{\psi_s}\psi_s'\bigg\}.
	\label{eq:SM-canonical-Hamiltonian}
\end{align}
The vanishing momentum $P_{\Lambda_s}$ defines the primary constraint
$\phi_s\equiv P_{\Lambda_s}\approx0$. Preservation of $\phi_s$ under Hamiltonian evolution generates the secondary constraint
\begin{align}
	\chi_s
	\equiv
	\frac{P_{\psi_s}^2}{2\mathcal V\Lambda_s^2}
	-\frac{\mathcal V}{2}q^{xx}(\psi_s')^2
	\approx0.
	\label{eq:SM-secondary-constraint}
\end{align}

For $P_{\psi_s}\psi_s'\neq0$, the secondary constraint
can be solved for the auxiliary field as
\begin{align}
	\Lambda_s
	=\epsilon_s
	\frac{|P_{\psi_s}|}
	{\mathcal V\sqrt{q^{xx}}|\psi_s'|},
	\qquad \epsilon_s=\pm1,
\end{align}
where $\epsilon_s$ determines the sign of the energy
density of each stream. Introducing
\begin{align}
	\eta_s=\operatorname{sgn}(P_{\psi_s}\psi_s'),
	\qquad
	\sigma_s=\epsilon_s\eta_s,
\end{align}
we can equivalently write
\begin{align}
	\Lambda_s
	=\frac{\sigma_s P_{\psi_s}}
	{\mathcal V\sqrt{q^{xx}}\psi_s'}.
	\label{eq:SM-Lambda-reduced}
\end{align}

Substituting Eq.~\eqref{eq:SM-Lambda-reduced} into the definition of $P_{\psi_s}$ yields
\begin{align}
	\frac{\partial_t\psi_s-N^x\psi_s'}{N}
	=\sigma_s\sqrt{q^{xx}}\,\psi_s'.
\end{align}
The sign $\sigma_s$ therefore distinguishes the two radial null directions, independently of the energy sign $\epsilon_s$.

The primary and secondary constraints form a second class pair, since
\begin{align}
	\{\chi_s(x),P_{\Lambda_{s'}}(y)\}
	=-\frac{P_{\psi_s}^2}{\mathcal V\Lambda_s^3}
	\delta_{ss'}\delta(x-y)
	\label{eq:SM-second-class}
\end{align}
is nonvanishing for $s=s'$ wherever $\rho_s\neq0$. Eliminating $(\Lambda_s,P_{\Lambda_s})$ leaves the canonical matter pairs $(\psi_s,P_{\psi_s})$, with the Dirac bracket
\begin{align}
	\{\psi_s(x),P_{\psi_{s'}}(y)\}_D
	=\delta_{ss'}\delta(x-y).
	\label{eq:SM-Dirac-bracket}
\end{align}
Substitution of Eq.~\eqref{eq:SM-Lambda-reduced} into Eq.~\eqref{eq:SM-canonical-Hamiltonian} gives
\begin{align}
	H_{\mathrm{nd}}
	=\int dx\left(NC^{\mathrm{nd}}
	+N^xC_x^{\mathrm{nd}}\right),
	\label{eq:SM-reduced-Hamiltonian}
\end{align}
where
\begin{align}
	C^{\mathrm{nd}}=\sum_s\sigma_s\sqrt{q^{xx}}P_{\psi_s}\psi_s',\quad
	C_x^{\mathrm{nd}}=\sum_sP_{\psi_s}\psi_s'.
	\label{eq:SM-matter-constraints}
\end{align}
The reduced Hamiltonian admits a smooth vacuum limit even though the auxiliary-field elimination is performed on occupied branches.

Hamilton's equations take the form
\begin{align}
	\partial_t\psi_s=c_s\psi_s',\quad 
	\partial_tP_{\psi_s}&=\partial_x(c_sP_{\psi_s}),
	\label{eq:SM-shell-transport}
\end{align}
with $c_s=N^x+\sigma_sN\sqrt{q^{xx}}$. Along the radial null characteristics $dx/dt=-c_s$, the scalar potential $\psi_s$ remains constant, whereas the momentum density $P_{\psi_s}$ evolves according to the compression or expansion of neighboring characteristics.

We now introduce the areal radius formulation used in the Letter. In the Gaussian time gauge, $N=1$, and on a region with $R'>0$ we write
\begin{align}
	\Xi=\frac{R'}{\sqrt{q_{xx}}}>0,
	\quad
	U=N^xR'-\partial_tR.
	\label{eq:SM-U-definition}
\end{align}
The gravitational construction of this gauge is given in Sec.~\ref{sec:SM-LTB}. Using $R'(dx+N^xdt)=dR+Udt$, the metric becomes
\begin{align}
	ds^2=-dt^2+\Xi^{-2}(dR+Udt)^2+R^2d\Omega^2.
	\label{eq:SM-areal-metric}
\end{align}
The future unit normal and outward radial unit vector are
\begin{align}
	n=D_t=\partial_t-U\partial_R,
	\qquad
	e=\Xi\partial_R.
	\label{eq:SM-normal-derivative}
\end{align}
Accordingly, the future directed radial null vectors and their expansions are
\begin{align}
	k_\pm^\mu&=n^\mu\pm e^\mu
	=(1,-U\pm\Xi,0,0),
	\nonumber\\
	\theta_\pm
	&=\frac{2}{R}k_\pm^\mu\nabla_\mu R
	=\frac{2}{R}(-U\pm\Xi).
	\label{eq:SM-radial-null-vectors}
\end{align}
These vectors satisfy $n\cdot k_\pm=-1$ and
$k_+\cdot k_-=-2$. The ingoing and outgoing
directions are identified relative to $n$, including
in regions where both areal velocities have
the same sign. Introducing
\begin{align}
	B=U-\Xi,\qquad W=U+\Xi,
	\label{eq:SM-focus-BW}
\end{align}
the null expansions become
\begin{align}
	\theta_+=-\frac{2B}{R},\qquad
	\theta_-=-\frac{2W}{R}.
	\label{eq:SM-focus-BW-expansions}
\end{align}
Since $W-B=2\Xi>0$, spheres are trapped when
$B>0$, antitrapped when $W<0$, and untrapped
when $B<0<W$.

Since $\psi_s$ is a scalar and $P_{\psi_s}$ is a radial density, the matter symplectic potential at fixed radial coordinate map transforms as
\begin{align}
	\int dx\,P_{\psi_s}\delta\psi_s
	=\int dR\,\Pi_s\delta\psi_s.
	\label{eq:SM-symplectic-transform}
\end{align}
Consequently,
\begin{align}
	P_{\psi_s}=R'\Pi_s,
	\qquad
	\psi_s'=R'\partial_R\psi_s.
	\label{eq:SM-momentum-transform}
\end{align}
Accounting for the time dependence of the coordinate transformation,
$\partial_t|_x=\partial_t|_R+(\partial_tR)\partial_R$,
Eq.~\eqref{eq:SM-shell-transport} becomes
\begin{align}
	\partial_t\psi_s=v_s\partial_R\psi_s,\quad
	\partial_t\Pi_s=\partial_R(v_s\Pi_s),	\label{eq:SM-areal-transport}
\end{align}
with $v_s=U+\sigma_s\Xi$. Hereafter, time derivatives in the areal chart are taken at fixed $R$.  The corresponding matter Hamiltonian in areal radius
coordinates is
\begin{align}
	H_{\mathrm{nd}}
	=\sum_s\int dR\,v_s\Pi_s\partial_R\psi_s,
	\label{eq:SM-areal-Hamiltonian}
\end{align}
with the gravitational variables held fixed in the matter variations. Since the characteristics satisfy $dR/dt=-v_s$, comparison with the radial null vectors
$k_\pm^\mu$ defined in Eq.~\eqref{eq:SM-radial-null-vectors} shows that $\sigma_{\mathrm{in}}=+1$ and $\sigma_{\mathrm{out}}=-1$ correspond to the ingoing ($k_-^\mu$) and outgoing ($k_+^\mu$) null directions, respectively.

To identify the proper energy densities, we combine Eqs.~\eqref{eq:SM-Lambda-reduced}, \eqref{eq:SM-momentum-transform}, and \eqref{eq:SM-areal-transport}, obtaining
\begin{align}
	\Lambda_s=\frac{\sigma_s\Pi_s}
	{4\pi R^2\partial_R\psi_s}, \quad
	\partial_\mu\psi_s=-\sigma_s\Xi(\partial_R\psi_s)k_{s\mu}.
	\label{eq:SM-areal-matter-identities}
\end{align}
The stress tensor therefore takes the form
\begin{align}
	T_{\mu\nu}^{(\mathrm{nd})}=\sum_s\rho_s k_{s\mu}k_{s\nu},
\end{align}
with 
\begin{align}
	\rho_s=T_{\mu\nu}^{(s)}n^\mu n^\nu=\frac{\sigma_s\Xi^2}{4\pi R}j_s,
	\qquad
	j_s=\frac{\Pi_s\partial_R\psi_s}{R}.
	\label{eq:SM-energy-current}
\end{align}
This fixes the normalization of the currents used throughout the Letter. Nonnegative proper energy densities correspond to $j_{\mathrm{in}}\geq0$ and $j_{\mathrm{out}}\leq0$. Moreover, for any null vector $l^\mu$,
\begin{align}
	T_{\mu\nu}^{(\mathrm{nd})}l^\mu l^\nu
	=\sum_s\rho_s(k_{s\mu}l^\mu)^2\geq0
	\label{eq:SM-null-energy-condition}
\end{align}
whenever both densities are nonnegative. Thus the combined radiation stress tensor satisfies the null energy condition.

Differentiating the first of Eqs.~\eqref{eq:SM-areal-transport} with respect to $R$ shows that $\partial_R\psi_s$ and $\Pi_s$ obey the same conservation law. Using the definition of $j_s$ in Eq.~\eqref{eq:SM-energy-current}, we obtain
\begin{align}
	(\partial_t-v_s\partial_R)j_s
	=\left(2\partial_Rv_s+\frac{v_s}{R}\right)j_s.
	\label{eq:SM-current-evolution}
\end{align}
Since the current transport equation is homogeneous
in $j_s$, the sign of each current is preserved
along regular null characteristics.
Initially nonnegative energy densities therefore
remain nonnegative throughout smooth evolution.

For the numerical constructions below, we employ the parametrization
\begin{align}
	\partial_R\psi_s=a_s,\qquad
	\Pi_s=\epsilon_s\sigma_s a_s,
	\label{eq:SM-amplitude-parametrization}
\end{align}
which is preserved by the canonical evolution, with $\epsilon_s$ and $\sigma_s$ fixed on each stream. The matter equations then reduce to
\begin{align}
	\partial_ta_s=\partial_R(v_sa_s),
	\label{eq:SM-amplitude-evolution}
\end{align}
while Eq.~\eqref{eq:SM-energy-current} gives
\begin{align}
	j_s=\frac{\epsilon_s\sigma_s a_s^2}{R},
	\qquad
	\rho_s=\frac{\epsilon_s\Xi^2a_s^2}{4\pi R^2}.
	\label{eq:SM-amplitude-density}
\end{align}
This parametrization constitutes a consistent
restriction of the canonical initial data for
either energy sign.

\section{Generalized LTB dynamics and Hamiltonian reconstruction}
\label{sec:SM-LTB}

We couple the two canonical streams to the gravitational Hamiltonian of Refs.~\cite{GLSW:25,GL:25,GLRSW:25}. This section derives the evolution equations in the areal chart and constructs the smooth Hamiltonian used for the AdS core example.

\subsection{Reference clock and generalized LTB reduction}

The total action consists of the gravitational sector, the two null dust streams, and a Gaussian reference fluid,
\begin{align}
	S_{\mathrm{tot}}=S_{\mathrm{grav}}+S_{\mathrm d}+S_{\mathrm{nd}}.
\end{align}
The reference fluid is described by the temporal and spatial reference fields $T$ and $S$, respectively, and the auxiliary fields $\varrho_{\mathrm d}$ and $W_{\mathrm d}$, with action
\begin{align}
	S_{\mathrm d}
	=-\int d^4x\,\sqrt{-g}\bigg[
	&\frac{\varrho_{\mathrm d}}{2}
	\left(g^{\mu\nu}\partial_\mu T\partial_\nu T+1\right)
	\nonumber\\
	&+W_{\mathrm d}g^{\mu\nu}
	\partial_\mu T\partial_\nu S
	\bigg].
	\label{eq:SM-reference-action}
\end{align}
Variation with respect to the auxiliary fields yields
\begin{align}
	g^{\mu\nu}\partial_\mu T\partial_\nu T=-1,\quad 
	g^{\mu\nu}\partial_\mu T\partial_\nu S=0.
	\label{eq:SM-reference-conditions}
\end{align}
We impose the time gauge $T=t$, which, together with the first of Eqs.~\eqref{eq:SM-reference-conditions}, fixes the lapse to $N=1$. We further restrict the spatial reference field to the sector $S'=0$, leaving the radial shift arbitrary. The second of Eqs.~\eqref{eq:SM-reference-conditions} then implies $n^\mu\partial_\mu S=0$.

In this sector, the momentum conjugate to the temporal reference field is
\begin{align}
	P_T=\mathcal V\left(
	\varrho_{\mathrm d}n^\mu\partial_\mu T
	+W_{\mathrm d}n^\mu\partial_\mu S
	\right)
	=\mathcal V\varrho_{\mathrm d}.
	\label{eq:SM-clock-momentum}
\end{align}
The reference fluid contributes $C^{\mathrm d}=P_T$ and $C_x^{\mathrm d}=0$ to the constraints. We derive Hamilton's equations before restricting solutions to $P_T=\mathcal V\varrho_{\mathrm d}=0$. The clock then supplies the time coordinate while its stress tensor vanishes. Vacuum additionally requires both null dust streams to vanish. The Gaussian reference fluid construction follows Ref.~\cite{KT:91}.

Having fixed the reference time gauge, we adopt the Hamiltonian formulation of spherically symmetric gravity underlying the one function construction of
Refs.~\cite{GLSW:25,GL:25}. The gravitational phase space is described by the densitized triad components $(E^x,E^\varphi)$ and their conjugate variables $(K_x,K_\varphi)$, with nonvanishing Poisson brackets 
\begin{align}
	\{K_x(x),E^x(y)\}&=G\delta(x-y),
	\nonumber\\
	\{K_\varphi(x),E^\varphi(y)\}&=G\delta(x-y).
	\label{eq:SM-gravitational-brackets}
\end{align}
The spatial metric is expressed in terms of the triad variables as
\begin{align}
	d\Sigma^2
	=\frac{(E^\varphi)^2}{E^x}dx^2
	+E^x d\Omega^2.
	\label{eq:SM-spatial-metric}
\end{align}
Comparison with Eq.~\eqref{eq:SM-ADM-metric} identifies the areal radius and radial metric component as
\begin{align}
	R=\sqrt{E^x},
	\qquad
	q_{xx}=\frac{(E^\varphi)^2}{E^x}.
\end{align}
On the sector $E^\varphi>0$ and $R'>0$, the definition of $\Xi$ introduced in
Sec.~\ref{sec:SM-null-dust} therefore gives
\begin{align}
	\Xi=\frac{R'}{\sqrt{q_{xx}}}
	=\frac{(E^x)'}{2E^\varphi}.
	\label{eq:SM-generalized-LTB}
\end{align}
Equivalently, the generalized LTB relation reads
\begin{align}
	(E^x)'=2\Xi E^\varphi.
\end{align}
In the presence of null radiation, $\Xi$ is treated as a dynamical variable whose evolution is determined by the coupled Hamilton equations derived below.

In the one function polymerized theory, modifications are implemented in the gravitational Hamiltonian constraint, while the radial diffeomorphism constraint retains its classical form. Since the reference fluid does not contribute to the radial diffeomorphism constraint in the chosen sector, the total constraint reads
\begin{align}
	C_x^{\mathrm{tot}}
	=\frac{1}{G}\left(
	E^\varphi K_\varphi'-K_x(E^x)'
	\right)
	+\sum_sP_{\psi_s}\psi_s'
	\approx0,
	\label{eq:SM-total-diffeomorphism}
\end{align}
where the null dust contribution was derived in Sec.~\ref{sec:SM-null-dust}. Using $(E^x)'=2RR'$, we solve Eq.~\eqref{eq:SM-total-diffeomorphism} for $K_x$,
\begin{align}
	K_x
	=\frac{E^\varphi K_\varphi'
		+G\sum_sP_{\psi_s}\psi_s'}
	{2RR'}.
	\label{eq:SM-Kx-solution}
\end{align}
This eliminates $K_x$ through the radial constraint without imposing an additional radial gauge condition.

\subsection{One-function Hamiltonian and vacuum reconstruction}

The starting point of the one function construction of Refs.~\cite{GLRSW:25,GL:25} is the decoupling of the gravitational dynamics in the generalized LTB sector in the absence of radiation. In comoving coordinates ($N^x=0$), the radial coordinate $x$ labels spherical shells following the normal flow. In this sector, $\Xi$ is conserved along each shell, and the evolution of the gravitational variables at a given shell is governed by ordinary differential equations without radial derivatives.

To formulate the corresponding Hamiltonian dynamics, we introduce the variables
\begin{align}
	b=\frac{K_\varphi}{R},
	\qquad
	v=R^3,
\end{align}
and the two intrinsic curvature quantities
\begin{align}
	\mathcal R_1
	&=-{}^{(3)}R^{\theta\varphi}{}_{\theta\varphi}
	=\frac{\Xi^2-1}{R^2},
	\nonumber\\
	\mathcal R_2
	&={}^{(3)}R^{x\theta}{}_{x\theta}
	=-\frac{\Xi'}{E^\varphi}.
	\label{eq:SM-intrinsic-curvatures}
\end{align}
The Hamiltonian governing the dynamics of each shell is parametrized as
\begin{align}
	H(b,v;\Xi)=vH_0(b,\mathcal R_1),
	\label{eq:SM-shell-Hamiltonian}
\end{align}
where the dependence on $\Xi$ enters through $\mathcal R_1=(\Xi^2-1)/v^{2/3}$. At fixed $\Xi$, the corresponding shell equations are
\begin{align}
	D_tv=\frac32\frac{\partial H}{\partial b},
	\qquad
	D_tb=-\frac32\frac{\partial H}{\partial v}.
	\label{eq:SM-shell-Hamilton-equations}
\end{align}
The gravitational modification is thus encoded in a single function $H_0(b,\mathcal R_1)$.

To couple the gravitational sector to the canonical null dust streams, we employ the embedding of the decoupled shell Hamiltonian into the spherically
symmetric canonical field theory developed in Refs.~\cite{GLRSW:25,GL:25}. The resulting gravitational Hamiltonian constraint density is
\begin{align}
	C^{\mathrm{grav}}
	&=-\frac{R^2K_x}{G}H_{0,b}
	\nonumber\\
	&-\frac{RE^\varphi}{2G}
	\left[
	3H_0-bH_{0,b}
	-2(\mathcal R_1+\mathcal R_2)
	H_{0,\mathcal R_1}
	\right],
	\label{eq:SM-gravitational-Hamiltonian}
\end{align}
where subscripts on $H_0$ denote partial derivatives with respect to its arguments. In the presence of null radiation, the evolution of $\Xi$ is no longer
trivial, and the dynamics of neighboring shells are coupled through the propagation of the matter fields.

Equation~\eqref{eq:SM-gravitational-Hamiltonian}, together with the gravitational part of Eq.~\eqref{eq:SM-total-diffeomorphism} and the Poisson brackets \eqref{eq:SM-gravitational-brackets}, specifies the spherical gravitational theory held fixed when $S_{\mathrm{nd}}$ and $S_{\mathrm d}$ are added. The same function $H_0(b,\mathcal R_1)$ is used in vacuum and in matter. We vary the summed constraints before imposing $P_T=0$ and reducing to the physical Hamiltonian \eqref{eq:SM-physical-Hamiltonian}. The independent shell dynamics motivates the gravitational construction in the absence of radiation. With radiation present, the two matter characteristics propagate between shells and source the coupled evolution of $U$, $\Xi$, and $M$.

Before eliminating $K_x$ through the radial diffeomorphism constraint, we use Hamilton's equation for $E^x$ to obtain
\begin{align}
	D_tE^x
	=-G\frac{\delta}{\delta K_x}
	\int dx\,C^{\mathrm{grav}}
	=R^2H_{0,b}.
\end{align}
Since $E^x=R^2$ and $U=-D_tR$, this gives
\begin{align}
	D_tR=\frac{R}{2}H_{0,b},
	\qquad
	U=-\frac{R}{2}H_{0,b}.
	\label{eq:SM-U-reconstruction}
\end{align}
Hence, negative and positive values of $H_{0,b}$ correspond to contracting and expanding normal trajectories, respectively.

We further introduce the shell Hamiltonian mass variable
\begin{align}
	M=R^3H_0.
	\label{eq:SM-mass-definition}
\end{align}
Substituting the solution \eqref{eq:SM-Kx-solution} of the
radial diffeomorphism constraint into
Eq.~\eqref{eq:SM-gravitational-Hamiltonian} and using the identities
\begin{align}
	&K_\varphi'=Rb'+bR',\quad
	R\mathcal R_1'=-2R'(\mathcal R_1+\mathcal R_2),
	\label{eq:SM-radial-identities}
\end{align}
where primes denote derivatives with respect to $x$ at fixed $t$,
together with Eq.~\eqref{eq:SM-U-reconstruction}, we obtain
\begin{align}
	&C^{\mathrm{grav}}
	=-\frac{M'}{2G\Xi}
	+\frac{U}{R'}\sum_s P_{\psi_s}\psi_s'.
	\label{eq:SM-gravitational-constraint-reduced}
\end{align}
Including the reference fluid and null dust contributions, the total Hamiltonian constraint in the reference time gauge takes the form
\begin{align}
	C^{\mathrm{tot}}
	&=P_T+C^{\mathrm{grav}}+C^{\mathrm{nd}}
	\nonumber\\
	&=P_T-\frac{M'}{2G\Xi}
	+\frac{1}{R'}\sum_s
	(U+\sigma_s\Xi)P_{\psi_s}\psi_s'
	\approx0.
	\label{eq:SM-combined-constraint}
\end{align}

In vacuum, $\Xi$ is conserved along the normal flow, and the autonomous shell Hamiltonian equations \eqref{eq:SM-shell-Hamilton-equations} imply
$D_tM=0$. Moreover, in the absence of both the reference fluid energy density and the null dust streams, Eq.~\eqref{eq:SM-combined-constraint} reduces to $M'=0$. Consequently, $M$ is a spacetime
constant on each connected vacuum region, which we parametrize as
\begin{align}
	M=2m,
	\label{eq:SM-vacuum-mass}
\end{align}
where the normalization is chosen to recover the Schwarzschild mass parameter in the classical limit.

The function $H_0$ is reconstructed by requiring
the theory to reproduce a prescribed static vacuum
geometry. We introduce the function
\begin{align}
	F(R,M)=1-R^2\tilde f(M/R^3),
	\label{eq:SM-causal-F}
\end{align}
where $\tilde f$ is the reconstruction function.
In vacuum, $M=2m$ is constant, and the line
element takes the form
\begin{align}
	ds^2=-F(R,2m)dt_{\mathrm s}^2
	+\frac{dR^2}{F(R,2m)}+R^2d\Omega^2,
\end{align}
where $t_{\mathrm s}$ is the static time coordinate.
The vacuum metric function is therefore
\begin{align}
	F(R)=F(R,2m).
	\label{eq:SM-static-vacuum}
\end{align}

The invariant norm of the areal radius gradient, evaluated using Eq.~\eqref{eq:SM-areal-metric}, is
\begin{align}
	g^{\mu\nu}\partial_\mu R\partial_\nu R
	=\Xi^2-U^2.
	\label{eq:SM-areal-gradient}
\end{align}
Equating this expression in vacuum to Eq.~\eqref{eq:SM-static-vacuum} and using Eqs.~\eqref{eq:SM-U-reconstruction} and \eqref{eq:SM-vacuum-mass}, we obtain the Hamiltonian reconstruction equation
\begin{align}
	H_{0,b}^2
	=4\left[\mathcal R_1+\tilde f(H_0)\right].
	\label{eq:SM-Hamiltonian-reconstruction}
\end{align}

For a prescribed reconstruction function $\tilde f$, Eq.~\eqref{eq:SM-Hamiltonian-reconstruction} determines $H_0(b,\mathcal R_1)$ upon specifying the integration data. In particular, general relativity corresponds to $\tilde f(H_0)=H_0$, for which the reconstruction equation admits the solution
\begin{align}
	H_0^{\mathrm{GR}}=b^2-\mathcal R_1.
\end{align}
Substituting this expression into Eq.~\eqref{eq:SM-gravitational-Hamiltonian}
recovers the Hamiltonian constraint of spherically symmetric general relativity.

Differentiating Eq.~\eqref{eq:SM-Hamiltonian-reconstruction} with respect to $b$ and $\mathcal R_1$ yields
\begin{align}
	H_{0,bb}
	=2\tilde f'(H_0),\quad H_{0,b}H_{0,b\mathcal R_1}
	-2\tilde f'(H_0)H_{0,\mathcal R_1}
	=2.
	\label{eq:SM-reconstruction-derivatives}
\end{align}
The first identity is obtained wherever $H_{0,b}\neq0$ and extends by continuity through the simple turning points of a smooth Hamiltonian branch. Here and throughout, $\tilde f'$ denotes differentiation with respect to the argument of $\tilde f$.
Although derived by matching a prescribed vacuum
geometry, Eq.~\eqref{eq:SM-Hamiltonian-reconstruction}
is a functional identity of the reconstructed
Hamiltonian and therefore remains valid in the
presence of matter. In terms of the geometrical
variables, it becomes
\begin{align}
	F(R,M)=\Xi^2-U^2=-BW.
	\label{eq:SM-geometric-reconstruction}
\end{align}
We introduce the geometrical compactness
\begin{align}
	\mathcal C(R,M)
	=1-F(R,M)
	=R^2\tilde f(H_0),
	\label{eq:SM-compactness}
\end{align}
so that
\begin{align}
	\Xi^2=1+U^2-\mathcal C,
	\qquad
	BW=\mathcal C-1.
\end{align}
The geometrical Misner--Sharp mass $m_{\mathrm{MS}}$ is defined by the norm of the areal radius gradient \cite{MS:64}. In length units,
\begin{align}
	2m_{\mathrm{MS}}=R\mathcal C.
	\label{eq:SM-Misner-Sharp-mass}
\end{align}
Thus, $M=2m_{\mathrm{MS}}$ in general relativity,
but this identification does not generally hold
in the modified theory.

Differentiating the geometrical Misner--Sharp mass
with respect to the canonical mass at fixed areal radius
gives
\begin{align}
	\left.\frac{\partial(2m_{\mathrm{MS}})}
	{\partial M}\right|_R
	=\tilde f'(H_0)
	=-RF_M
	=\frac{G_{\mathrm{eff}}(H_0)}{G}.
\end{align}
The effective gravitational coupling governing radial
null focusing therefore measures the response of the
geometrical mass to the enclosed canonical mass.
When $\tilde f'(H_0)<0$, increasing the canonical mass
at fixed areal radius decreases the geometrical mass.

This relation also provides a connection with
nonpolynomial quasitopological gravity.
Introducing
\begin{align}
	Y\equiv\frac{1-(\nabla R)^2}{R^2}
	=\tilde f(H_0),
\end{align}
we define, on any branch where $\tilde f'(H_0)\ne 0$,
the local inverse
\begin{align}
	h_{\mathrm{QT}}(Y)=\tilde f^{-1}(Y),
	\qquad
	h'_{\mathrm{QT}}(Y)=\frac{1}{\tilde f'(H_0)}.
\end{align}
We can then extend the correspondence established
in Ref.~\cite{GL:25} for vacuum and dust configurations
to spherical geometries sourced by radial null dust.

Since the null dust stress tensor has vanishing trace
in the two dimensional orbit space, the evolution
equations derived in Sec.~\ref{sec:SM-double-null}
take the covariant form
\begin{align}
	D_aD_bR
	&=\frac{1}{2}F_Rg_{ab}^{(2)}
	-4\pi GR\tilde f'(H_0)T_{ab}^{(\mathrm{nd})},
	\\
	D_aM
	&=8\pi GR^2T_a^{(\mathrm{nd})\,b}D_bR,
\end{align}
where $D_a$ is the covariant derivative associated
with the orbit space metric $g_{ab}^{(2)}$.
Using $h'_{\mathrm{QT}}F_R/R
=3h_{\mathrm{QT}}-2Yh'_{\mathrm{QT}}$,
we obtain
\begin{align}
	\left(3h_{\mathrm{QT}}-2Yh'_{\mathrm{QT}}\right)
	g_{ab}^{(2)}
	-\frac{2h'_{\mathrm{QT}}}{R}D_aD_bR=8\pi G T_{ab}^{(\mathrm{nd})},
\end{align}
which coincides with the reduced gravitational field
equation of one-function nonpolynomial quasitopological
gravity for matter with vanishing orbit space trace
\cite{BCHM:25b,BCHM:26-4D,BCR:26-4D,GL:25}.
The angular equation follows from stress conservation
and the reduced Bianchi identity on regular patches
where $D_aR\ne 0$.
In particular, contraction with the radial null vectors
gives
\begin{align}
	h'_{\mathrm{QT}}(Y)
	R_{\mu\nu}\ell_\pm^\mu\ell_\pm^\nu
	=8\pi G T_{\mu\nu}^{(\mathrm{nd})}
	\ell_\pm^\mu\ell_\pm^\nu,
\end{align}
with $h'_{\mathrm{QT}}>0$ providing the focusing
condition employed in Ref.~\cite{DiFilippo:26}.

The correspondence is local and need not extend
across extrema of the reconstruction function.
In the AdS core model, the two inverse branches
meet at $d=1/3$, where $\tilde f'(H_0)=0$
and $h'_{\mathrm{QT}}$ diverges.
A single valued characteristic function
$h_{\mathrm{QT}}(Y)$ therefore cannot describe
both branches.
In particular, single-valued quasitopological gravities with a regular Einstein limit restrict regular positive-mass vacuum black holes to de Sitter cores \cite{BHMM:26} and do not admit a smooth sign change of $G_{\mathrm{eff}}=G/h'_{\mathrm{QT}}(Y)$ across zero. Treating $\tilde f(H_0)$ as the primary function in polymerized gravity thus accommodates both a regular AdS core and a smooth crossing of $G_{\mathrm{eff}}=0$, while reproducing quasitopological spherical dynamics on each locally invertible branch.
The canonical formulation, in contrast, requires
no inversion of $\tilde f$ and admits a smooth
Hamiltonian across this extremum for $U\ne 0$
within its regular domain.

Partial derivatives of $F$ with respect to $R$
and $M$ are taken at fixed $M$ and $R$,
respectively. Using Eq.~\eqref{eq:SM-mass-definition},
we obtain
\begin{align}
	F_R&=R(3H_0\tilde f'-2\tilde f),
	\nonumber\\
	F_M&=-\frac{\tilde f'}{R},
	\nonumber\\
	F_{RR}&=-2\tilde f-9H_0^2\tilde f'',
	\nonumber\\
	F_{RM}&=\frac{\tilde f'+3H_0\tilde f''}{R^2},
	\nonumber\\
	F_{MM}&=-\frac{\tilde f''}{R^4},
	\label{eq:SM-F-derivatives}
\end{align}
where $\tilde f$ and its derivatives are evaluated
at $H_0$.

\subsection{Reduced Hamiltonian and coupled evolution}

Having solved the radial diffeomorphism constraint, we fix the remaining radial coordinate freedom by adopting the areal gauge. In this gauge,
\begin{align}
	E^x=R^2,
	\qquad
	E^\varphi=\frac{R}{\Xi},
	\qquad
	K_\varphi=Rb.
\end{align}
Since $E^x$ is fixed, its variation vanishes upon restriction to the reduced phase space. The remaining gravitational Poisson bracket follows from Eq.~\eqref{eq:SM-gravitational-brackets},
\begin{align}
	\{b(R),\Xi(\bar R)\}_{\mathrm{red}}
	=-\frac{G\Xi^2(R)}{R^2}\delta(R-\bar R).
	\label{eq:SM-reduced-gravitational-bracket}
\end{align}
The matter pairs $(\psi_s,\Pi_s)$ retain their canonical Poisson brackets.

Solving Eq.~\eqref{eq:SM-combined-constraint} for $P_T$ yields the physical Hamiltonian generating evolution in the reference time $T=t$.
Using the transformation \eqref{eq:SM-momentum-transform} and the definition of the currents $j_s$ in Eq.~\eqref{eq:SM-energy-current}, we obtain
\begin{align}
	H_{\mathrm{phys}}
	=\int dR\left[
	-\frac{\partial_RM}{2G\Xi}
	+R\sum_s(U+\sigma_s\Xi)j_s
	\right].
	\label{eq:SM-physical-Hamiltonian}
\end{align}
Integrating the first term by parts gives
\begin{align}
	H_{\mathrm{phys}}
	=\int dR\left[
	-\frac{M\partial_R\Xi}{2G\Xi^2}
	+R\sum_s(U+\sigma_s\Xi)j_s
	\right]+B_{\partial\Sigma},
	\label{eq:SM-physical-Hamiltonian-bulk}
\end{align}
where $B_{\partial\Sigma}$ denotes the boundary contribution, which does not affect the local equations of motion for fixed endpoint data. Variation with respect to the matter variables reproduces the canonical transport equations \eqref{eq:SM-areal-transport}.

To derive the gravitational equations, we regard $M$ and $U$ as functions of $(b,\Xi,R)$, while $j_s$ depends only on the canonical matter variables and the radial coordinate. The gravitational functional derivatives of Eq.~\eqref{eq:SM-physical-Hamiltonian-bulk} are therefore
\begin{align}
	&\frac{\delta H_{\mathrm{phys}}}{\delta b}
	=-\frac{M_{,b}\partial_R\Xi}{2G\Xi^2}
	+RU_{,b}\sum_sj_s,
	\nonumber\\
	&\frac{\delta H_{\mathrm{phys}}}{\delta\Xi}
	=\frac{\partial_RM-M_{,\Xi}\partial_R\Xi}
	{2G\Xi^2}
	+R\sum_s(U_{,\Xi}+\sigma_s)j_s.
	\label{eq:SM-Hamiltonian-variations}
\end{align}
The partial derivatives of $M$ and $U$ at fixed $R$ follow from Eqs.~\eqref{eq:SM-mass-definition}, \eqref{eq:SM-U-reconstruction}, and \eqref{eq:SM-reconstruction-derivatives},
\begin{align}
	&M_{,b}=-2R^2U, \quad 
	M_{,\Xi}=2R\Xi H_{0,\mathcal R_1},
	\nonumber\\
	&U_{,b}=-R\tilde f'(H_0), \quad 
	U_{,\Xi}=-\frac{\Xi}{R}H_{0,b\mathcal R_1}.
	\label{eq:SM-mass-velocity-derivatives}
\end{align}
Moreover, the total radial derivative of $M$ satisfies
\begin{align}
	\partial_RM=M_{,b}\partial_Rb
	+M_{,\Xi}\partial_R\Xi+R^2\left(
	3H_0-2\mathcal R_1H_{0,\mathcal R_1}
	\right).
	\label{eq:SM-mass-radial-derivative}
\end{align}
Using the reduced Poisson bracket \eqref{eq:SM-reduced-gravitational-bracket}, Hamilton's equations take the form
\begin{align}
	\partial_tb
	=-\frac{G\Xi^2}{R^2}
	\frac{\delta H_{\mathrm{phys}}}{\delta\Xi},\quad \partial_t\Xi
	=\frac{G\Xi^2}{R^2}
	\frac{\delta H_{\mathrm{phys}}}{\delta b}.
\end{align}
Substitution of
Eqs.~\eqref{eq:SM-Hamiltonian-variations}--
\eqref{eq:SM-mass-radial-derivative} yields
\begin{align}
	&D_tb=-\frac32H_0+\mathcal R_1H_{0,\mathcal R_1}
	+\frac{G\Xi^2}{R^2}\sum_s
	\left(\Xi H_{0,b\mathcal R_1}-\sigma_sR\right)j_s,
	\label{eq:SM-b-evolution}\\
	&D_t\Xi=-G\Xi^2\tilde f'(H_0)\sum_sj_s.
	\label{eq:SM-Xi-evolution}
\end{align}
Thus $\Xi$ is conserved along the normal flow in vacuum and evolves with the net canonical current in matter.

For the subsequent analysis, it is convenient to express the gravitational evolution entirely in terms of $(U,\Xi,M)$. Using $D_tR=-U$, the normal derivative of $\mathcal R_1$ is
\begin{align}
	D_t\mathcal R_1
	=\frac{2\Xi}{R^2}D_t\Xi
	+\frac{2U}{R}\mathcal R_1.
	\label{eq:SM-R1-evolution}
\end{align}
Taking the normal derivative of Eq.~\eqref{eq:SM-U-reconstruction}, we obtain
\begin{align}
	D_tU
	=-\frac{U^2}{R}
	-\frac{R}{2}\left(
	H_{0,bb}D_tb
	+H_{0,b\mathcal R_1}D_t\mathcal R_1
	\right).
	\label{eq:SM-U-chain-rule}
\end{align}
Substituting the evolution equations for $b$, $\Xi$, and $\mathcal R_1$, and using $H_{0,bb}=2\tilde f'(H_0)$, gives
\begin{align}
	&D_tU
	=-\frac{U^2}{R}
	+\frac32RH_0\tilde f'(H_0)
	\nonumber\\
	&-\mathcal R_1\left[
	R\tilde f'(H_0)H_{0,\mathcal R_1}
	+UH_{0,b\mathcal R_1}
	\right]
	+G\Xi^2\tilde f'(H_0)
	\sum_s\sigma_sj_s.
\end{align}
The second identity in Eq.~\eqref{eq:SM-reconstruction-derivatives}, together with Eq.~\eqref{eq:SM-U-reconstruction}, implies
\begin{align}
	R\tilde f'(H_0)H_{0,\mathcal R_1}
	+UH_{0,b\mathcal R_1}=-R.
\end{align}
Using the reconstruction identity \eqref{eq:SM-geometric-reconstruction}, we thus obtain
\begin{align}
	D_tU=V+G\Xi^2\tilde f'(H_0)
	(j_{\mathrm{in}}-j_{\mathrm{out}}),
	\label{eq:SM-U-evolution}
\end{align}
where
\begin{align}
	V=\frac12F_R=R\left[-\tilde f(H_0)
	+\frac32H_0\tilde f'(H_0)\right].
	\label{eq:SM-V-definition}
\end{align}

The evolution of $M$ follows independently from its canonical definition,
\begin{align}
	D_tM
	=-3R^2UH_0+R^3\left(
	H_{0,b}D_tb
	+H_{0,\mathcal R_1}D_t\mathcal R_1
	\right).
	\label{eq:SM-mass-chain-rule}
\end{align}
Substitution of Eqs.~\eqref{eq:SM-b-evolution}, \eqref{eq:SM-Xi-evolution}, and \eqref{eq:SM-R1-evolution} leads to the cancellation of all terms independent of the matter currents, leaving
\begin{align}
	D_tM
	={}&GR\Xi^2\sum_s\big[
	-\sigma_sRH_{0,b}
	\nonumber\\
	&+\Xi\left(
	H_{0,b}H_{0,b\mathcal R_1}
	-2\tilde f'(H_0)H_{0,\mathcal R_1}
	\right)
	\big]j_s.
\end{align}
Employing Eqs.~\eqref{eq:SM-U-reconstruction} and \eqref{eq:SM-reconstruction-derivatives} once more, we obtain
\begin{align}
	D_tM
	=2GR\Xi^2\big[(U+\Xi)j_{\mathrm{in}}-(U-\Xi)j_{\mathrm{out}}
	\big].
	\label{eq:SM-mass-balance}
\end{align}
Having derived the Hamilton equations, we now restrict the solutions to the sector $P_T=0$. In areal radius coordinates, the total Hamiltonian constraint \eqref{eq:SM-combined-constraint} then reduces to
\begin{align}
	\partial_RM
	=2GR\Xi\big[
	(U+\Xi)j_{\mathrm{in}}
	+(U-\Xi)j_{\mathrm{out}}
	\big].
	\label{eq:SM-radial-mass-constraint}
\end{align}
This is the radial mass constraint generalizing
the vacuum condition $\partial_RM=0$.

Equations~\eqref{eq:SM-Xi-evolution}, \eqref{eq:SM-U-evolution}, \eqref{eq:SM-mass-balance}, and \eqref{eq:SM-areal-transport} close the evolution system. The radial mass constraint and reconstruction identity restrict its initial data. Evolving $H_0=M/R^3$ requires neither inversion of $\tilde f$ nor division by $\tilde f'$. Section~\ref{sec:SM-focusing} establishes constraint propagation.

\subsection{Hamiltonian reconstruction for AdS core geometries}
\label{sec:SM-AdS-Hamiltonian}

Having established the coupled evolution equations for a general reconstruction function $\tilde f$, we now specialize to the AdS core model employed in the Letter. Introducing the dimensionless variable $d=\ell^2H_0$, where $\ell$ is the regularization length scale, the reconstruction function and its derivative are
\begin{align}
	\ell^2\tilde f(H_0)=\frac{d(1-d)}{(1+d)^2},\quad 
	\tilde f'(H_0)
	=\frac{1-3d}{(1+d)^3}.
	\label{eq:SM-AdS-reconstruction}
\end{align}
Of particular interest is the interval $1/3<d<1$, in which $\tilde f(H_0)>0$ and $\tilde f'(H_0)<0$.

In vacuum, $M=2m$ is constant and the corresponding metric function is obtained from Eq.~\eqref{eq:SM-static-vacuum}. For positive $M$, the limit $R\to0$ corresponds to $d=\ell^2M/R^3\to\infty$, yielding
\begin{align}
	F(R)
	=1+\frac{R^2}{\ell^2}
	-\frac{3R^5}{\ell^4M}
	+O(R^8).
	\label{eq:SM-AdS-core-expansion}
\end{align}
The leading terms coincide with those of four-dimensional AdS spacetime with curvature radius $\ell$ \cite{LS:26}. In particular, the Ricci and Kretschmann scalars satisfy
\begin{align}
	\lim_{R\to0}\mathscr R
	=-\frac{12}{\ell^2},\qquad 
	\lim_{R\to0}R_{\mu\nu\rho\sigma}R^{\mu\nu\rho\sigma}
	=\frac{24}{\ell^4},
\end{align}
confirming the regular AdS character of the
vacuum core.

We specialize the AdS-core Hamiltonian reconstruction of Ref.~\cite{LS:26} to the variables used in our radiation evolution and record the branch conditions needed below. Since the reconstruction function is nonmonotonic, it is necessary to establish that the corresponding Hamiltonian remains smooth, particularly at $\tilde f'(H_0)=0$ and at the turning points $H_{0,b}=0$ associated with the reversal of the normal motion. To this end, we introduce the dimensionless variables
\begin{align}
	\bar b=\ell b,
	\qquad
	r_1=\ell^2\mathcal R_1.
\end{align}
The Hamiltonian reconstruction equation \eqref{eq:SM-Hamiltonian-reconstruction} then takes the form
\begin{align}
	\left(\frac{\partial d}{\partial\bar b}\right)^2
	=4\left[
	r_1+\frac{d(1-d)}{(1+d)^2}
	\right],
	\label{eq:SM-AdS-dimensionless-reconstruction}
\end{align}
where the derivative is taken at fixed $r_1$.

For $-1/8<r_1<1$, the expression in square brackets admits the factorization
\begin{align}
	r_1+\frac{d(1-d)}{(1+d)^2}
	=(1-r_1)
	\frac{(d_+-d)(d-d_-)}{(1+d)^2},
	\label{eq:SM-AdS-factorization}
\end{align}
with two distinct roots
\begin{align}
	d_\pm(r_1)
	=\frac{1+2r_1\pm\sqrt{1+8r_1}}
	{2(1-r_1)}.
	\label{eq:SM-AdS-Hamiltonian-roots}
\end{align}
Consequently, real Hamiltonian solutions satisfy $d_-\leq d\leq d_+$. In particular, for $-1/8<r_1<0$, the roots obey
\begin{align}
	0<d_-<\frac13<d_+<1,
\end{align}
so that the admissible interval includes both the increasing and decreasing portions of $\tilde f$.

Introducing the midpoint and half width of this interval,
\begin{align}
	d_c=\frac{d_++d_-}{2},
	\qquad
	\Delta_d=\frac{d_+-d_-}{2},
\end{align}
we parametrize the solution as
\begin{align}
	d=d_c-\Delta_d\cos\chi.
	\label{eq:SM-AdS-parametric-d}
\end{align}
Substitution into Eq.~\eqref{eq:SM-AdS-dimensionless-reconstruction} gives
\begin{align}
	\frac{\partial\bar b}{\partial\chi}
	=\frac{1+d}{2\sqrt{1-r_1}},
	\label{eq:SM-AdS-invertibility}
\end{align}
where we have chosen the positive orientation of $\chi$. Integrating at fixed $r_1$, we obtain
\begin{align}
	\bar b
	=\frac{(1+d_c)\chi-\Delta_d\sin\chi}
	{2\sqrt{1-r_1}},
	\label{eq:SM-AdS-parametric-b}
\end{align}
with the integration constant chosen such that $\bar b=0$ at the lower turning point $\chi=0$. This choice includes the classical weak field
origin $(\bar b,r_1,d)=(0,0,0)$.

The parametric representation \eqref{eq:SM-AdS-parametric-d} and
\eqref{eq:SM-AdS-parametric-b} defines a smooth Hamiltonian throughout the domain $-1/8<r_1<1$. Indeed, the lower root satisfies
\begin{align}
	1+d_-=\frac{4}{3+\sqrt{1+8r_1}}>0,
\end{align}
and hence $1+d>0$ throughout the admissible interval. Equation~\eqref{eq:SM-AdS-invertibility} therefore guarantees that
$\partial_\chi\bar b>0$. By the inverse function theorem, $\chi$ is a smooth function of $(\bar b,r_1)$, and the reconstructed Hamiltonian
\begin{align}
	H_0(b,\mathcal R_1)
	=\frac{1}{\ell^2}
	\left(d_c-\Delta_d\cos\chi\right)
\end{align}
is smooth in both canonical arguments.

The relation between the parametric solution and the normal motion follows from Eq.~\eqref{eq:SM-U-reconstruction},
\begin{align}
	U=-\frac{R}{2\ell}
	\frac{\partial d}{\partial\bar b}
	=-\frac{R}{\ell}
	\frac{\sqrt{1-r_1}\,\Delta_d\sin\chi}{1+d}.
	\label{eq:SM-AdS-branch-derivative}
\end{align}
Thus, contracting and expanding normal trajectories correspond to $\sin\chi<0$ and $\sin\chi>0$, respectively. At the turning points $d=d_\pm$,
one has $U=0$, while the Hamiltonian and its derivatives remain regular. A reversal of the normal motion can therefore occur continuously within the same Hamiltonian, without prescribing a change between distinct Hamiltonian branches.

Furthermore, at $d=1/3$, where the reconstruction function attains its maximum, Eq.~\eqref{eq:SM-reconstruction-derivatives} gives $H_{0,bb}=0$. This point is not a singularity of the reconstructed Hamiltonian, since the invertibility condition \eqref{eq:SM-AdS-invertibility} remains satisfied.

Finally, using Eq.~\eqref{eq:SM-U-reconstruction} in Eq.~\eqref{eq:SM-AdS-dimensionless-reconstruction}, we obtain the identity
\begin{align}
	1+8r_1
	=\left(\frac{1-3d}{1+d}\right)^2
	+8\left(\frac{\ell U}{R}\right)^2.
	\label{eq:SM-AdS-branch-condition}
\end{align}
The boundary $r_1=-1/8$, at which the two roots coalesce, can therefore be reached only when $d=1/3$ and $U=0$ simultaneously. The conditions
\begin{align}
	1+8r_1>0,
	\qquad
	1-r_1>0
	\label{eq:SM-AdS-domain-conditions}
\end{align}
provide a direct criterion for verifying that the evolving geometrical variables remain within the smooth Hamiltonian domain constructed above. These conditions are monitored in the numerical evolutions of Sec.~\ref{sec:SM-numerical-validation}.

\subsection{Arbitrary lapse spherical constraint algebra}
\label{sec:SM-arbitrary-lapse}

While preservation of the radial constraint in
Gaussian time establishes consistency of the
reduced evolution, closure of the Hamiltonian
constraint algebra for arbitrary lapse functions
provides a test of spherical covariance prior to
fixing the reference clock. The pure gravitational spherical generators and their classical bracket ($\beta_{\mathrm{grav}}=1$) belong to the common-vacuum reconstruction of Ref.~\cite{GL:25}; below we include a brief self-contained consistency check of this shared gravitational sector in our conventions and then establish closure after coupling the two independent canonical null dust streams.

Using canonical Poisson brackets
$\{q(x),p(y)\}=\delta(x-y)$, we introduce
\begin{align}
	\Lambda&=\frac{E^\varphi}{R},
	\qquad
	X=\frac{R'}{\Lambda}=\Xi,
	\nonumber\\
	p&=-\frac{RK_\varphi}{G},
	\qquad
	P=-\frac{2RK_x+\Lambda K_\varphi}{G}.
\end{align}
The gravitational canonical pairs are $(R,P)$
and $(\Lambda,p)$.
We define the canonical mass function
\begin{align}
	\mathfrak m(R,p,X)
	&=\frac{M}{2G}
	=\frac{R^3}{2G}H_0(b,\mathcal R_1),
	\nonumber\\
	b&=-\frac{Gp}{R^2},
	\qquad
	\mathcal R_1=\frac{X^2-1}{R^2}.
	\label{eq:SM-lapse-mass}
\end{align}
Setting $a=\mathfrak m_p$ and
$c=\mathfrak m_X/X$, with the other arguments
held fixed, the gravitational Hamiltonian
constraint can be written as
\begin{align}
	C_g=-\frac{\mathfrak m'}{X}
	-\frac{a}{R'}D_g
=-\left(\Lambda\mathfrak m_R+Pa+cX'\right),
	\label{eq:SM-lapse-Cg}
\end{align}
where $D_g=PR'-\Lambda p'$ is the gravitational
radial diffeomorphism constraint and $a=U$.

For two lapse functions $N,L$ of compact support,
we define $w=NL'-LN'$.
In the variation of $-C_g[N]$, the coefficient
of $\delta X$ after integrating $\delta X'$
by parts is $NK-N'c$, with $K=c_pD_g/\Lambda$.
The coefficients of $\delta p$ and $\delta P$
are $NE$ and $Na$, respectively, where
\begin{align}
	E=\Lambda\mathfrak m_{Rp}+Pa_p+c_pX'.
\end{align}
Substituting
$\delta X=(\delta R'-X\delta\Lambda)/\Lambda$
gives the bracket integrand
$w[aK+c(a'-XE)]/\Lambda$.
Using $a'-XE=-a_pD_g/\Lambda$, we obtain
\begin{align}
	\{C_g[N],C_g[L]\}
	=D_g\left[
	\frac{w}{\Lambda^2}(ac_p-ca_p)
	\right].
	\label{eq:SM-lapse-Cg-bracket}
\end{align}
The reconstruction identities
\eqref{eq:SM-reconstruction-derivatives}
then imply
\begin{align}
	ac_p-ca_p
	&=\frac12\left(
	H_{0,b}H_{0,b\mathcal R_1}
	-H_{0,\mathcal R_1}H_{0,bb}
	\right)
	\nonumber\\
	&=1.
	\label{eq:SM-lapse-unity}
\end{align}
This identity holds on dynamically reconstructed moving branches and at regular isolated turns reached by continuity, including where $\tilde f'(H_0)\le 0$. Thus, a negative reconstruction derivative modifies
radial null focusing without altering the gravitational hypersurface deformation structure function $q^{xx}=\Lambda^{-2}$ (the deformation parameter $\beta_{\mathrm{grav}}=1$ characterizes the undeformed gravitational algebra, whereas $G_{\mathrm{eff}}/G=-R\partial_M F|_R$ determines the geometrical response to the canonical mass).

On each fixed oriented null-dust sector, $C_s=\sigma_s P_{\psi_s}\psi_s'/\Lambda$ and $D_s=P_{\psi_s}\psi_s'$. Direct variation yields $\{C_s[N],C_s[L]\}=D_s[w/\Lambda^2]$ because $\sigma_s^2=1$. Independent streams commute, and the antisymmetrized mixed brackets between $C_g$ and $C_s$ vanish because $C_s$ depends on the spatial metric algebraically while $C_g$ contains no radial derivatives of the gravitational momenta. Combining both sectors gives
\begin{align}
	\{C_{g+\mathrm{nd}}[N],C_{g+\mathrm{nd}}[L]\}
	=D_{g+\mathrm{nd}}\!\left[\Lambda^{-2}(NL'-LN')\right].
	\label{eq:SM-arbitrary-lapse-algebra}
\end{align}
Since the total diffeomorphism constraint generates radial Lie derivatives, the remaining two brackets follow from the scalar-density transformation laws. The minimally coupled Gaussian reference fluid can be included covariantly prior to imposing $T=t$ and selecting zero-reference-energy solutions. This establishes exact spherical constraint-algebra closure for the coupled gravity--radiation system; extending the local covariant mimetic completion of Ref.~\cite{GL:25} across Legendre-branch changes ($\tilde f'=0$) to a global radiation description and establishing perturbative stability beyond spherical symmetry remain separate questions \cite{GL:25,LS:26}.

\section{Radial constraint and null focusing}
\label{sec:SM-focusing}

We derive constraint propagation, affine null focusing, and the flux threshold for reversing an ingoing ray. We also relate characteristic separation to the transported matter density.

\subsection{Constraint propagation}

For the evolution in $(U,\Xi,M)$, introduce
\begin{align}
	\mathcal P=R(j_{\mathrm{in}}+j_{\mathrm{out}}),
	\quad
	\mathcal S=R(j_{\mathrm{in}}-j_{\mathrm{out}}),
	\label{eq:SM-focus-current-combinations}
\end{align}
and define the residuals
\begin{align}
	&\mathcal E_{\mathrm{rec}}
	=1+U^2-\Xi^2-R^2\tilde f(H_0),
	\label{eq:SM-reconstruction-residual}\\
	&\mathcal E
	=\partial_RM-2G\Xi(U\mathcal P+\Xi\mathcal S).
	\label{eq:SM-focus-residual}
\end{align}
By construction, $\mathcal E_{\mathrm{rec}}$ vanishes identically on the reconstructed gravitational phase space. The residual $\mathcal E$, on the other hand, is related to the reference fluid momentum through the total Hamiltonian constraint \eqref{eq:SM-combined-constraint},
\begin{align}
	P_T=\frac{R'}{2G\Xi}\mathcal E.
\end{align} 
Thus, $\mathcal E=0$ selects the sector of vanishing reference fluid energy density. We now demonstrate that both residuals remain zero under the coupled evolution if they vanish initially.

Using $H_0=M/R^3$ and $D_tR=-U$, the normal derivative of the reconstruction residual reads
\begin{align}
	D_t\mathcal E_{\mathrm{rec}}
	=2U(D_tU-V)-2\Xi D_t\Xi-\frac{\tilde f'(H_0)}{R}D_tM.
	\label{eq:SM-reconstruction-residual-derivative}
\end{align}
Substitution of Eqs.~\eqref{eq:SM-Xi-evolution}, \eqref{eq:SM-U-evolution}, and \eqref{eq:SM-mass-balance} gives
\begin{align}
	D_t\mathcal E_{\mathrm{rec}}=0.
	\label{eq:SM-reconstruction-propagation}
\end{align}
Thus, the reconstruction identity is preserved along the normal flow.

To establish the propagation of the radial mass constraint, we first use the current transport equation \eqref{eq:SM-current-evolution} to obtain
\begin{align}
	D_t\mathcal P
	={}&\Xi\partial_R\mathcal S
	+2(\partial_RU)\mathcal P
	+2(\partial_R\Xi)\mathcal S,
	\nonumber\\
	D_t\mathcal S
	={}&\Xi\partial_R\mathcal P
	+2(\partial_RU)\mathcal S
	+2(\partial_R\Xi)\mathcal P.
	\label{eq:SM-focus-PS-transport}
\end{align}
Since the normal and radial derivatives satisfy
\begin{align}
	[D_t,\partial_R]
	=(\partial_RU)\partial_R,
	\label{eq:SM-focus-commutator}
\end{align}
the normal derivative of $\mathcal E$ is
\begin{align}
	D_t\mathcal E
	=\partial_R(D_tM)
	+(\partial_RU)\partial_RM
	-2G D_t\left[
	\Xi(U\mathcal P+\Xi\mathcal S)
	\right].
\end{align}
Using the gravitational evolution equations and Eq.~\eqref{eq:SM-focus-PS-transport}, the radial derivatives of the matter currents cancel, leaving
\begin{align}
	D_t\mathcal E
	={}&(\partial_RU)\mathcal E
	-2G\Xi\mathcal P
	\left(
	U\partial_RU-\Xi\partial_R\Xi+V
	\right)
	\nonumber\\
	&+\frac{2G^2\Xi^2\tilde f'(H_0)}{R}
	\mathcal P(U\mathcal P+\Xi\mathcal S).
	\label{eq:SM-focus-residual-intermediate}
\end{align}
On the other hand, taking the radial derivative of Eq.~\eqref{eq:SM-reconstruction-residual} gives
\begin{align}
	2R\left(
	U\partial_RU-\Xi\partial_R\Xi+V
	\right)
	=\tilde f'(H_0)\partial_RM
	+R\partial_R\mathcal E_{\mathrm{rec}}.
	\label{eq:SM-focus-generalized-radial-identity}
\end{align}
Substituting this identity into Eq.~\eqref{eq:SM-focus-residual-intermediate},
we obtain
\begin{align}
	D_t\mathcal E=h\mathcal E
	-G\Xi\mathcal P\partial_R\mathcal E_{\mathrm{rec}},
	\label{eq:SM-focus-generalized-propagation}
\end{align}
where
\begin{align}
	h=\partial_RU+D_t\ln\Xi
	=\partial_RU
	-G\Xi\tilde f'(H_0)
	(j_{\mathrm{in}}+j_{\mathrm{out}}).
	\label{eq:SM-focus-h}
\end{align}

For initial and incoming boundary data satisfying $\mathcal E_{\mathrm{rec}}=0$, Eq.~\eqref{eq:SM-reconstruction-propagation} ensures that the reconstruction residual vanishes throughout smooth evolution. Consequently,
\begin{align}
	2R\left(
	U\partial_RU-\Xi\partial_R\Xi+V
	\right)
	=\tilde f'(H_0)\partial_RM,
	\label{eq:SM-focus-radial-identity}
\end{align}
and the radial constraint residual satisfies the homogeneous equation
\begin{align}
	D_t\mathcal E=h\mathcal E.
	\label{eq:SM-focus-constraint-propagation}
\end{align}
Along an integral curve $R_n(t)$ of the timelike unit normal $n^\mu$, satisfying
\begin{align}
	\frac{dR_n}{dt}=-U(t,R_n(t)),
\end{align}
Eq.~\eqref{eq:SM-focus-constraint-propagation} integrates to
\begin{align}
	\mathcal E(t,R_n(t))
	=\mathcal E(t_0,R_n(t_0))\times\exp\left[
	\int_{t_0}^{t}dt'\,h(t',R_n(t'))
	\right].
	\label{eq:SM-focus-constraint-solution}
\end{align}
Hence, both constraints are preserved throughout smooth evolution, provided they are satisfied on the initial slice and at any incoming boundary. Neither propagation equation requires division by $\tilde f'(H_0)$, so their validity extends through the extrema of the reconstruction function.

\subsection{Radial null focusing and affine parametrization}

Using the gravitational evolution equations \eqref{eq:SM-Xi-evolution} and
\eqref{eq:SM-U-evolution}, together with $k_\pm^\mu\partial_\mu=D_t\pm\Xi\partial_R$ and the definition of $h$ in Eq.~\eqref{eq:SM-focus-h}, we obtain
\begin{align}
	(k_-^\mu\nabla_\mu+h)W
	={}&V+U\partial_RU-\Xi\partial_R\Xi
	\nonumber\\
	&+WD_t\ln\Xi
	-2G\Xi^2\tilde f'(H_0)j_{\mathrm{out}},
	\nonumber\\
	(k_+^\mu\nabla_\mu+h)B
	={}&V+U\partial_RU-\Xi\partial_R\Xi
	\nonumber\\
	&+BD_t\ln\Xi
	+2G\Xi^2\tilde f'(H_0)j_{\mathrm{in}}.
\end{align}
Eliminating the radial derivatives through Eq.~\eqref{eq:SM-focus-radial-identity} and expressing $\partial_RM$ in terms of the residual \eqref{eq:SM-focus-residual}, these equations become
\begin{align}
	&(k_-^\mu\nabla_\mu+h)W
	=\frac{\tilde f'(H_0)}{2R}\mathcal E-4G\Xi^2\tilde f'(H_0)j_{\mathrm{out}},
	\label{eq:SM-focus-W-offconstraint}\\
	&(k_+^\mu\nabla_\mu+h)B
	=\frac{\tilde f'(H_0)}{2R}\mathcal E+4G\Xi^2\tilde f'(H_0)j_{\mathrm{in}}.
	\label{eq:SM-focus-B-offconstraint}
\end{align}
On the constraint surface $\mathcal E=0$, the direct matter contribution to the evolution of each null expansion arises exclusively from the oppositely directed stream, although both streams contribute to the coupled gravitational dynamics.

To express these relations in terms of affine parameters, we first establish the nonaffinity of the null vectors $k_\pm^\mu=n^\mu\pm e^\mu$. The orthonormal frame $(n,e)$ admits the following Lie bracket
\begin{align}
	[n,e]=(D_t\ln\Xi+\partial_RU)e
	=he.\label{eq:SM-focus-frame-commutator}
\end{align}
Since the lapse is unity, the normal congruence is
geodesic, $\nabla_n n=0$. Metric compatibility,
spherical symmetry, and the torsion free property
of the Levi-Civita connection then imply
\begin{align}
	\nabla_n e&=0,
	&
	\nabla_e n&=-he,
	&
	\nabla_e e&=-hn.
\end{align}
Consequently,
\begin{align}
	k_\pm^\nu\nabla_\nu k_\pm^\mu
	=-hk_\pm^\mu.
	\label{eq:SM-focus-nonaffinity}
\end{align}

Let $\lambda_\pm$ denote affine parameters along the respective null geodesics, with tangent vectors
\begin{align}
	\ell_\pm^\mu=I_\pm k_\pm^\mu,
	\qquad
	I_\pm=\frac{dt}{d\lambda_\pm}>0.
	\label{eq:SM-focus-affine-tangents}
\end{align}
The affine geodesic equation $\ell_\pm^\nu\nabla_\nu\ell_\pm^\mu=0$,
together with Eq.~\eqref{eq:SM-focus-nonaffinity}, requires
\begin{align}
	k_\pm^\mu\nabla_\mu\ln I_\pm=h.
	\label{eq:SM-focus-affine-equation}
\end{align}
Choosing the normalization $I_\pm(t_0)=1$ gives
\begin{align}
	I_\pm(t)
	=\exp\left[
	\int_{t_0}^{t}h(t',R_\pm(t'))\,dt'
	\right],
	\label{eq:SM-focus-affine-factor}
\end{align}
where $R_\pm(t)$ are the corresponding radial null trajectories.

The affine derivatives of the areal radius are
\begin{align}
	\frac{dR}{d\lambda_-}&=-I_-W,
	&
	\frac{dR}{d\lambda_+}&=-I_+B.
	\label{eq:SM-focus-ingoing-velocity}
\end{align}
Differentiating once more and using Eq.~\eqref{eq:SM-focus-affine-equation}, we find
\begin{align}
	\frac{d^2R}{d\lambda_-^2}
	&=-I_-^2(k_-^\mu\nabla_\mu+h)W,
	\nonumber\\
	\frac{d^2R}{d\lambda_+^2}
	&=-I_+^2(k_+^\mu\nabla_\mu+h)B.
\end{align}
On the constraint surface $\mathcal E=0$, Eqs.~\eqref{eq:SM-focus-W-offconstraint} and \eqref{eq:SM-focus-B-offconstraint}, together with the energy density relation \eqref{eq:SM-energy-current}, yield
\begin{align}
	\frac{d^2R}{d\lambda_-^2}
	&=-16\pi GR\tilde f'(H_0)
	I_-^2\rho_{\mathrm{out}},
	\label{eq:SM-focus-ingoing-proper}\\
	\frac{d^2R}{d\lambda_+^2}
	&=-16\pi GR\tilde f'(H_0)
	I_+^2\rho_{\mathrm{in}}.
	\label{eq:SM-focus-outgoing-proper}
\end{align}

In spherical symmetry, radial null congruences have vanishing shear and twist. Their affine expansions are $\Theta_\pm=2R^{-1}dR/d\lambda_\pm$, and the Raychaudhuri equation \cite{Raychaudhuri:55} reduces to
\begin{align}
	\frac{d^2R}{d\lambda_\pm^2}
	=-\frac{R}{2}
	R_{\mu\nu}\ell_\pm^\mu\ell_\pm^\nu.
	\label{eq:SM-focus-Raychaudhuri}
\end{align}
Using the stress tensor derived in Sec.~\ref{sec:SM-null-dust} and the normalization $k_+^\mu k_{-\mu}=-2$, we obtain
\begin{align}
	T_{\mu\nu}^{(\mathrm{nd})}
	\ell_-^\mu\ell_-^\nu
	&=4I_-^2\rho_{\mathrm{out}},
	\nonumber\\
	T_{\mu\nu}^{(\mathrm{nd})}
	\ell_+^\mu\ell_+^\nu
	&=4I_+^2\rho_{\mathrm{in}}.
	\label{eq:SM-focus-stress-contractions}
\end{align}
Comparison with Eqs.~\eqref{eq:SM-focus-ingoing-proper} and
\eqref{eq:SM-focus-outgoing-proper} then gives the exact radial null focusing relation
\begin{align}
	R_{\mu\nu}\ell_\pm^\mu\ell_\pm^\nu
	=8\pi G\tilde f'(H_0)
	T_{\mu\nu}^{(\mathrm{nd})}
	\ell_\pm^\mu\ell_\pm^\nu.
	\label{eq:SM-focus-exact-law}
\end{align}
For $\tilde f'=1$, Eq.~\eqref{eq:SM-focus-exact-law} recovers the radial Einstein focusing relation, and we identify $G_{\mathrm{eff}}(H_0)\equiv G\tilde f'(H_0)$ as the effective radial null-focusing coupling in the Letter. On a decreasing reconstruction branch ($\tilde f'<0$), positive energy in the opposite stream gives negative radial null convergence, realizing the geometric defocusing required in kinematical analyses of transitions between trapped and antitrapped regions \cite{BLV:25,BLV:26}.

More explicitly, the ingoing longitudinal convergence channel is a positive rescaling of $R_{\mu\nu}\ell_-^\mu\ell_-^\nu$. In the present conventions,
\begin{align}
	R_{\mu\nu}\ell_-^\mu\ell_-^\nu
	=32\pi G_{\mathrm{eff}}(H_0)I_-^2\rho_{\mathrm{out}}<0
	\label{eq:SM-persistence-channel}
\end{align}
where $\tilde f'<0$ and $\rho_{\mathrm{out}}>0$, whose sign is invariant under positive rescaling of the ingoing tangent. In relation to the local trapping-persistence theorem of Ref.~\cite{Lobo:26}---which follows an ingoing generator issuing from a nondegenerate future-outer marginal sphere under longitudinal and transverse sign conditions---our monitored ray starts instead on a trapped sphere between future-inner marginal spheres, so the future-outer initial-surface hypothesis of that theorem is absent on the monitored segment, while Eq.~\eqref{eq:SM-persistence-channel} directly exhibits the longitudinal defocusing channel operating in the interior. The separate original outer vacuum horizon remains intact.

\subsection{Integrated flux criterion}

While Eq.~\eqref{eq:SM-focus-exact-law} determines the local curvature response to null radiation, the reversal of an initially contracting null ray depends on the accumulated effect of this response. Consider an ingoing ray launched at $(t_0,R_0)$ with
\begin{align}
	W_0\equiv W(t_0,R_0)>0,
	\label{eq:SM-focus-W0}
\end{align}
and affine normalization $I_-(t_0)=1$. Integrating Eq.~\eqref{eq:SM-focus-ingoing-proper} along the ray and using $d\lambda_-=dt/I_-$ gives
\begin{align}
	\frac{dR}{d\lambda_-}
	=-W_0+\mathcal J(t),
	\label{eq:SM-focus-integrated-velocity}
\end{align}
where
\begin{align}
	\mathcal J(t)
	=-16\pi G\int_{t_0}^{t}
	dt'\,I_-R\tilde f'(H_0)\rho_{\mathrm{out}}.
	\label{eq:SM-focus-integrated-flux}
\end{align}
All quantities in the integrand are evaluated along the ingoing null trajectory. Equivalently, using Eq.~\eqref{eq:SM-focus-ingoing-velocity}, we obtain
\begin{align}
	I_-W=W_0-\mathcal J.
	\label{eq:SM-focus-flux-budget}
\end{align}
Since $I_->0$, the ingoing expansion vanishes when $\mathcal J=W_0$ and becomes positive when
\begin{align}
	\mathcal J>W_0.
	\label{eq:SM-focus-threshold}
\end{align}
In the latter case, $W<0$ and, since $\Xi>0$, also $B=W-2\Xi<0$. Both null expansions are therefore positive, and the ray lies within an antitrapped region. For a ray initially launched from a trapped sphere, this constitutes a local transition from a trapped to an antitrapped region along the same null geodesic.

For nonnegative outgoing energy, $\tilde f'\geq0$ throughout the ray gives $\mathcal J\leq0$. Reversal therefore requires $\tilde f'<0$ somewhere along the ray and an accumulated contribution exceeding $W_0$. Its magnitude depends on the evolving density, trajectory, and affine factor.

Similarly, integrating Eq.~\eqref{eq:SM-focus-outgoing-proper} along an outgoing ray with $I_+(t_0)=1$ gives
\begin{align}
	I_+B=B_0+16\pi G\int_{t_0}^{t}
	dt'\,I_+R\tilde f'(H_0)\rho_{\mathrm{in}},
	\label{eq:SM-focus-outgoing-budget}
\end{align}
where $B_0$ is evaluated at the initial point of the outgoing ray. For $B_0>0$, the outgoing expansion becomes positive when the integral contribution is smaller than $-B_0$.

These integrated relations characterize the reversal of individual null rays. Establishing the disappearance of a bounded trapped region and the subsequent formation of a bounded antitrapped region additionally requires following the evolution of the marginal spheres, as demonstrated in Sec.~\ref{sec:SM-shell}.

\subsection{Characteristic separation and regularity of the transition}

To distinguish a regular reversal of the null motion from a degeneration of the characteristic flow, we examine the separation of neighboring radial
null characteristics. Let $R_s(t,a)$ denote the characteristic of stream $s$ labelled by its initial radius $a$, satisfying
\begin{align}
	\frac{dR_s}{dt}=-v_s(t,R_s),
	\qquad R_s(t_0,a)=a.
	\label{eq:SM-focus-characteristics}
\end{align}
The separation of neighboring characteristics is characterized by the Jacobian
\begin{align}
	\mathcal A_s(t,a)
	=\frac{\partial R_s(t,a)}{\partial a},
	\qquad \mathcal A_s(t_0,a)=1.
	\label{eq:SM-focus-separation}
\end{align}
Differentiating Eq.~\eqref{eq:SM-focus-characteristics} with respect to $a$ gives
\begin{align}
	\frac{d\mathcal A_s}{dt}
	=-(\partial_Rv_s)\mathcal A_s,
\end{align}
which integrates to
\begin{align}
	\mathcal A_s(t,a)
	=\exp\left[
	-\int_{t_0}^{t}dt'\,
	\partial_Rv_s(t',R_s(t',a))
	\right].
	\label{eq:SM-focus-Jacobian}
\end{align}
Consequently, the characteristic map remains locally invertible at finite reference time as long as the integral of $\partial_Rv_s$ remains finite.

The relation between characteristic separation and matter transport follows from Eq.~\eqref{eq:SM-current-evolution}, which implies
\begin{align}
	(\partial_t-v_s\partial_R)(Rj_s)
	=2(\partial_Rv_s)Rj_s.
\end{align}
Combining this equation with the evolution of $\mathcal A_s$, we obtain the exact invariant
\begin{align}
	R_s(t,a)j_s(t,R_s(t,a))\mathcal A_s^2(t,a)
	=a\,j_s(t_0,a).
	\label{eq:SM-focus-current-invariant}
\end{align}
At finite positive radius, compression of the characteristic flow therefore amplifies the magnitude of a nonvanishing current.

The characteristic Jacobian is also directly related to the affine factor introduced in Eq.~\eqref{eq:SM-focus-affine-tangents}. Along either null family, using $v_s=U+\sigma_s\Xi$, we find
\begin{align}
	\frac{d}{dt}\ln\left(\frac{\Xi}{\mathcal A_s}\right)
	&=(\partial_t-v_s\partial_R)\ln\Xi
	+\partial_Rv_s
	\nonumber\\
	&=D_t\ln\Xi+\partial_RU=h.
	\label{eq:SM-focus-affine-Jacobian-equation}
\end{align}
Comparison with Eq.~\eqref{eq:SM-focus-affine-equation} and use of the initial normalization give
\begin{align}
	I_-=\frac{\Xi}{\Xi_0\mathcal A_{\mathrm{in}}},
	\qquad
	I_+=\frac{\Xi}{\Xi_0\mathcal A_{\mathrm{out}}},
	\label{eq:SM-focus-affine-Jacobian}
\end{align}
where $\Xi_0=\Xi(t_0,a)$ is evaluated at the initial
point of the corresponding null ray.

For the ingoing family, substitution of Eq.~\eqref{eq:SM-focus-affine-Jacobian} into the integrated flux balance \eqref{eq:SM-focus-flux-budget} yields
\begin{align}
	\mathcal A_{\mathrm{in}}(W_0-\mathcal J)
	=\frac{\Xi}{\Xi_0}W.
	\label{eq:SM-focus-deficit-identity}
\end{align}
This identity connects the accumulated defocusing
to the regularity of the ingoing characteristic map.

Suppose that $W$ approaches zero at finite reference time and finite positive radius, while $\Xi$ remains bounded above and away from zero. If the flux deficit remains strictly positive, i.e.,
\begin{align}
	W_0-\mathcal J\geq\varepsilon>0,
	\label{eq:SM-focus-positive-deficit}
\end{align}
then Eq.~\eqref{eq:SM-focus-deficit-identity} requires $\mathcal A_{\mathrm{in}}\to0$. For an initially nonvanishing ingoing current, Eq.~\eqref{eq:SM-focus-current-invariant} implies
\begin{align}
	j_{\mathrm{in}}(t,R_{\mathrm{in}})
	=\frac{a\,j_{\mathrm{in}}(t_0,a)}
	{R_{\mathrm{in}}\mathcal A_{\mathrm{in}}^2}.
\end{align}
Using the relation between the current and energy density in Eq.~\eqref{eq:SM-energy-current}, we obtain
\begin{align}
	\rho_{\mathrm{in}}(t,R_{\mathrm{in}})
	=\rho_{\mathrm{in}}(t_0,a)
	\frac{\Xi^2}{\Xi_0^2}
	\frac{a^2}{R_{\mathrm{in}}^2}
	\frac{1}{\mathcal A_{\mathrm{in}}^2}.
	\label{eq:SM-focus-density-compression}
\end{align}
Under the assumed bounds on $R_{\mathrm{in}}$ and $\Xi$, the degeneration $\mathcal A_{\mathrm{in}}\to0$ therefore entails $|j_{\mathrm{in}}|\to\infty$ and $|\rho_{\mathrm{in}}|\to\infty$.

Thus, a regular approach to $W=0$ requires saturation of the integrated flux threshold $\mathcal J=W_0$. An approach with a strictly positive flux deficit instead requires degeneration of the ingoing characteristic map. This degeneration concerns the radial separation of neighboring null rays, rather
than their transverse area $4\pi R^2$, which remains finite at the positive radius under consideration.

In addition to the null characteristic maps, we consider the map generated by the timelike normal flow. Repeating the above calculation for normal trajectories $R_n(t,a)$ gives the Jacobian
\begin{align}
	\mathcal A_n(t,a)
	=\frac{\partial R_n(t,a)}{\partial a}
	=\exp\left[-\int_{t_0}^{t}dt'\,
	\partial_RU(t',R_n(t',a))\right].
	\label{eq:SM-focus-normal-Jacobian}
\end{align}
The numerical evolution must therefore resolve three distinct characteristic maps. In Sec.~\ref{sec:SM-numerical-validation}, we monitor $\mathcal A_{\mathrm{in}}$, $\mathcal A_{\mathrm{out}}$, and $\mathcal A_n$ separately to assess whether the transition occurs without degeneration of either null characteristic family or the radial shell map within the evolved domain.

\subsection{Double null formulation}
\label{sec:SM-double-null}

We now express the coupled gravitational and matter equations
in double null coordinates $(u,v)$, in which the line element
takes the form
\begin{align}
	ds^2=-A(u,v)\,du\,dv+R^2(u,v)d\Omega^2,
	\qquad A>0.
	\label{eq:SM-causal-double-null}
\end{align}
We choose $u$ and $v$ to increase along future directed
ingoing and outgoing radial null characteristics, respectively.
The corresponding coordinate vectors are
\begin{align}
	\partial_u=c_-k_-,
	\qquad
	\partial_v=c_+k_+,
	\label{eq:SM-causal-null-coordinate-vectors}
\end{align}
where $c_\pm>0$. Using $k_+\cdot k_-=-2$ and
$g_{uv}=-A/2$, we obtain
\begin{align}
	A=4c_-c_+.
	\label{eq:SM-causal-conformal-normalization}
\end{align}
The derivatives of the areal radius are therefore
\begin{align}
	R_u=-c_-W,
	\qquad
	R_v=-c_+B,
	\label{eq:SM-causal-null-radial-derivatives}
\end{align}
where subscripts $u$ and $v$ denote partial derivatives.

We define the null luminosities by
\begin{align}
	L_u=4\pi GR^2T_{uu}^{(\mathrm{nd})},\quad 
	L_v=4\pi GR^2T_{vv}^{(\mathrm{nd})}.
	\label{eq:SM-causal-luminosities}
\end{align}
The stress tensor derived in Sec.~I gives
\begin{align}
	T_{uu}^{(\mathrm{nd})}=4c_-^2\rho_{\mathrm{out}},
	\quad
	T_{vv}^{(\mathrm{nd})}=4c_+^2\rho_{\mathrm{in}}.
	\label{eq:SM-causal-null-stress}
\end{align}
Here $L_u$ and $L_v$ describe the outgoing and
ingoing radiation streams, respectively.
Separate conservation of their stress tensors
implies
\begin{align}
	\partial_vL_u=0,\qquad
	\partial_uL_v=0.
	\label{eq:SM-causal-luminosity-conservation}
\end{align}
Consequently, $L_u=L_u(u)$ and $L_v=L_v(v)$.

In double null coordinates, the geometrical
reconstruction identity
\eqref{eq:SM-geometric-reconstruction} becomes
\begin{align}
	F=-\frac{4R_uR_v}{A}.
	\label{eq:SM-causal-double-null-reconstruction}
\end{align}
Combining the mass balance law \eqref{eq:SM-mass-balance}
with the radial constraint \eqref{eq:SM-radial-mass-constraint},
we obtain
\begin{align}
	k_-^\mu\nabla_\mu M
	&=16\pi GR^2\rho_{\mathrm{out}}B,
	\nonumber\\
	k_+^\mu\nabla_\mu M
	&=16\pi GR^2\rho_{\mathrm{in}}W.
	\label{eq:SM-causal-null-mass-derivatives}
\end{align}
In double null coordinates, these relations become
\begin{align}
	M_u=-\frac{4L_uR_v}{A},\quad
	M_v=-\frac{4L_vR_u}{A}.
	\label{eq:SM-causal-double-null-mass}
\end{align}

Consequently, along an outgoing null ray within an
antitrapped region ($R_u>0$, $R_v>0$) encountering
positive ingoing flux ($L_v>0$), one has $M_v<0$ and
\begin{align}
	\partial_v H_0
	=-\frac{4L_vR_u}{AR^3}
	-\frac{3H_0R_v}{R}<0,
\end{align}
provided that $H_0>0$.
In the AdS core model, this decrease in $H_0$
drives the system toward the focusing regime
$G_{\mathrm{eff}}>0$, which all four rays examined
in Sec.~\ref{sec:SM-causal-structure} enter
while still within the antitrapped region.
Conversely, once the ray enters a trapped region
($R_u<0$, $R_v<0$) under continued positive
ingoing flux ($L_v>0$), both inequalities reverse,
\begin{align}
	M_v>0, \quad
	\partial_v H_0>0,
\end{align}
driving $H_0$ back toward the defocusing regime
$G_{\mathrm{eff}}<0$.
This feedback between the trapping structure and
the effective gravitational coupling may drive
successive transitions between trapped and
antitrapped regions.

The affine tangents to the radial null geodesics are
proportional to $A^{-1}\partial_u$ and
$A^{-1}\partial_v$. The radial focusing equations derived
above therefore take the form
\begin{align}
	\partial_u\left(\frac{R_u}{A}\right)
	=-\frac{\tilde f'(H_0)L_u}{AR},\quad 
	\partial_v\left(\frac{R_v}{A}\right)
	=-\frac{\tilde f'(H_0)L_v}{AR}.
	\label{eq:SM-causal-double-null-focusing}
\end{align}

To derive the mixed evolution equations, we differentiate
the reconstruction identity
\eqref{eq:SM-causal-double-null-reconstruction}
with respect to $v$, obtaining
\begin{align}
	F_RR_v+F_MM_v
	=-\frac{4R_vR_{uv}}{A}
	-4R_u\partial_v\left(\frac{R_v}{A}\right).
	\label{eq:SM-causal-differentiated-null-reconstruction}
\end{align}

Using the derivative identities
\eqref{eq:SM-F-derivatives} together with
Eqs.~\eqref{eq:SM-causal-double-null-mass}
and \eqref{eq:SM-causal-double-null-focusing},
the terms proportional to $L_v$ cancel, yielding
\begin{align}
	R_{uv}=-\frac{A}{4}F_R.
	\label{eq:SM-causal-double-null-R}
\end{align}

Introducing $S=\ln A$, the outgoing focusing equation
becomes
\begin{align}
	R_{vv}-S_vR_v=F_ML_v.
	\label{eq:SM-causal-Rvv}
\end{align}
Differentiating with respect to $u$ and using
Eq.~\eqref{eq:SM-causal-double-null-R}
and $\partial_uL_v=0$, we obtain
\begin{align}
	&-\frac{A}{4}
	\left(F_{RR}R_v+F_{RM}M_v\right)
	-S_{uv}R_v
	\nonumber\\
	&\qquad=L_v
	\left(F_{MR}R_u+F_{MM}M_u\right).
\end{align}
Substitution of the mass equations
\eqref{eq:SM-causal-double-null-mass}
cancels the terms proportional to $F_{RM}$. Using Eq.~\eqref{eq:SM-F-derivatives}, we obtain
\begin{align}
	S_{uv}
	=-\frac{A}{4}F_{RR}
	-\frac{4L_uL_v}{AR^4}\tilde f''(H_0).
	\label{eq:SM-causal-double-null-A}
\end{align}
The mixed equations are derived where the corresponding
null derivatives of $R$ are nonzero and extend by
continuity to marginal spheres approached from such
regions in a smooth solution.
Equations~\eqref{eq:SM-causal-double-null-mass},
\eqref{eq:SM-causal-double-null-R}, and
\eqref{eq:SM-causal-double-null-A}
constitute the characteristic evolution system,
supplemented by the reconstruction and null focusing
equations.

\subsection{Necessary and sufficient branch criterion and local existence}
\label{sec:SM-branch-criterion}

We now prove the necessary and sufficient condition stated in Eq.~(4) of the Letter for the coupled spherical equations on a regular reconstruction branch in the positive mass sector $H_0>0$.

\emph{Theorem.} Smooth constrained Cauchy data on a finite radial interval with both canonical null dust streams strictly positive exist for which a future ingoing radial null ray travels from a trapped sphere to a bounded antitrapped region if and only if the branch contains a point $H_*$ satisfying
\begin{align}
	\tilde f(H_*)>0,
	\qquad
	\tilde f'(H_*)<0.
	\label{eq:SM-branch-criterion}
\end{align}
Moreover, the initial data can describe contraction
throughout the radial interval, such that a bounded
trapped region disappears, an intermediate slice
is entirely untrapped within the observational
interval, and a bounded antitrapped region forms
inside the domain of dependence of the initial data. If the admissible interval in the positive mass
sector is connected to the general relativistic
limit $\tilde f(0)=0$ and $\tilde f'(0)=1$,
the existence of a point with $\tilde f'<0$
implies the existence of a point satisfying
Eq.~\eqref{eq:SM-branch-criterion}.
Indeed, either $\tilde f$ remains positive up to
a point where its derivative is negative, or it
reaches zero after decreasing through positive
values.

\emph{Necessity.}
Consider an ingoing radial null ray that initially satisfies
$R_u/A<0$ and subsequently reaches an antitrapped region
with $R_u/A>0$. At the boundary of the interval where
$R_u/A>0$, one has $R_u=0$, and the reconstruction
identity \eqref{eq:SM-causal-double-null-reconstruction}
implies $F=0$ and hence $\tilde f=1/R^2>0$.
Arbitrarily close to this boundary on its positive side,
the mean value theorem yields a point where
$\partial_u(R_u/A)>0$. Since $L_u>0$ and continuity
preserves $\tilde f>0$, the focusing equation
\eqref{eq:SM-causal-double-null-focusing} requires
$\tilde f'<0$. This argument also covers higher order
zeros or an intervening interval of zeros.

\emph{Sufficiency (explicit constrained Cauchy family).} Assume Eq.~\eqref{eq:SM-branch-criterion} holds at $H_*$ and set $R_*=\tilde f(H_*)^{-1/2}>0$. We introduce conformal coordinates $(t,x)$ through
$u=t-x$ and $v=t+x$. Throughout this subsection,
$t$ denotes conformal time rather than the Gaussian
reference time used elsewhere.
Fixing a length $x_0>0$, we define
$\chi(x)=1+(x/x_0)^2$ on $|x|<2x_0$.
For small dimensionless $\delta>0$, we prescribe
$t=0$ Cauchy data
\begin{align}
	R_0(x)&=R_*+\delta\!\left(x+\frac{x^3}{3x_0^2}\right),
	\qquad
	R_{t,0}=-2\delta,
	\nonumber\\
	S_0&=S_{t,0}=0,
	\qquad
	M_0(x)=R_0(x)^3H_0(x),
	\nonumber\\
	H_0(x)&=\tilde f^{-1}_{\mathrm{loc}}\!\left(\frac{1+\delta^2[4-\chi(x)^2]}{R_0(x)^2}\right),
	\label{eq:SM-existence-cauchy-data}
\end{align}
where the local inverse $\tilde f^{-1}_{\mathrm{loc}}$ exists because $\tilde f'(H_*)\neq 0$. Reconstruction holds identically, $R_{x,0}=\delta\chi>0$, and the initial null derivatives $2R_u=-\delta(2+\chi)$ and $2R_v=\delta(\chi-2)$ trap exactly $|x|<x_0$. We prescribe the luminosities
$L_u(u)=\mathcal L(-u)$ and
$L_v(v)=\mathcal L(v)$ via
\begin{align}
	\mathcal L(x)
	=\frac{R_0(x)\,[2R_{xx,0}(x)-F_R(R_0,M_0)]}{-4\tilde f'(H_0)}.
	\label{eq:SM-existence-luminosity}
\end{align}
At $t=0$, $R_{tx}=0$ and $R_{tt}-R_{xx}=-F_R$, so $R_{uu}=R_{vv}=(2R_{xx}-F_R)/4=-\tilde f'\mathcal L/R$, enforcing both null constraints identically. Defining
\begin{align}
	g\equiv -F_R(R_*,R_*^3H_*)=R_*\bigl[2\tilde f(H_*)-3H_*\tilde f'(H_*)\bigr]>0,
	\label{eq:SM-existence-g}
\end{align}
we have $\mathcal L\to R_*g/(4|\tilde f'(H_*)|)>0$ uniformly on $|x|<2x_0$ as $\delta\to 0$, so both luminosities are strictly positive for all sufficiently small $\delta$.

\emph{Regular wave evolution and marginal flips.}
In the coordinates $(t,x)$, the mixed evolution
equations \eqref{eq:SM-causal-double-null-R}
and \eqref{eq:SM-causal-double-null-A},
together with the local elimination of $H_0$
through the reconstruction identity
\begin{align}
	\tilde f(H_0)
	=\frac{1+e^{-S}(R_t^2-R_x^2)}{R^2},
\end{align}
determine $H_0$ as a smooth local function of
$R$, $S$, $R_t$, and $R_x$, since
$\tilde f'(H_*)\neq0$.
Substitution then gives the closed semilinear
wave system
\begin{align}
	R_{tt}-R_{xx}&=-e^S F_R,
	\nonumber\\
	S_{tt}-S_{xx}&=-e^S F_{RR}-16e^{-S}L_uL_v\,\frac{\tilde f''}{R^4}.
	\label{eq:SM-existence-wave}
\end{align}
Because the data and all spatial derivatives have a smooth limit as $\delta\to 0$ with $R_*>0$ and $A_0=1$, local well posedness and continuous dependence on
the initial data ensure the existence of a smooth
solution on any smaller radial interval over a
uniform time interval. Setting $s=gt/\delta$, Taylor expansion on $|x|\leq 1.55x_0$ at bounded $s$ gives
\begin{align}
	\frac{2R_u}{\delta}&=s-2-\chi(x)+O(\delta),
	\nonumber\\
	\frac{2R_v}{\delta}&=s-2+\chi(x)+O(\delta).
	\label{eq:SM-existence-expansion}
\end{align}
These expansions hold uniformly together with
their first two spatial derivatives and their first
derivative with respect to $s$.

The leading outgoing expansion vanishes when
$s=2-\chi(x)$, whereas the leading ingoing
expansion vanishes when $s=2+\chi(x)$.
Since $\chi$ has a nondegenerate minimum at $x=0$,
the two outgoing marginal spheres merge at $s=1$,
while the two ingoing marginal spheres emerge
at $s=3$.

The implicit function theorem then gives the
corresponding transition times for small positive
$\delta$,
\begin{align}
	t_B&=\frac{\delta}{g}+O(\delta^2),
	\nonumber\\
	t_W&=\frac{3\delta}{g}+O(\delta^2).
	\label{eq:SM-existence-times}
\end{align}
At $s=2$, the signs of the null expansions are
$(-,+)$ when ordered as $(R_u,R_v)$ throughout
the observed radial interval.
At $s=4$, both derivatives are positive near
$x=0$, whereas their signs remain $(-,+)$
near the ends of the interval.
The newly formed antitrapped region is therefore
radially bounded.

The ingoing null ray $v=0$, corresponding to
$x=-t$, begins inside the trapped region and
subsequently enters the antitrapped region within
the domain of dependence of the initial data.

An initially untrapped variant can be constructed
by replacing $R_{t,0}=-2\delta$ with
$R_{t,0}=-a\delta$, where $0<a<1$, and replacing
$4$ by $a^2$ in
Eq.~\eqref{eq:SM-existence-cauchy-data}.
The corresponding antitrapped marginal pair
forms at $gt_W/\delta=a+1+O(\delta)$.

\emph{Constraint propagation and local Hamiltonian
	admissibility.}
To establish that the solution of the mixed equations
also satisfies the null focusing constraints, we
introduce the residuals
\begin{align}
	C_u&=R_{uu}-S_uR_u-F_ML_u,\nonumber\\
	C_v&=R_{vv}-S_vR_v-F_ML_v.
\end{align}
Since $F_M\neq0$ on the local decreasing branch,
differentiation of the reconstruction identity
gives
\begin{align}
	M_u&=-\frac{4R_v}{A}
	\left(L_u+\frac{C_u}{F_M}\right),
	\nonumber\\
	M_v&=-\frac{4R_u}{A}
	\left(L_v+\frac{C_v}{F_M}\right).
\end{align}
Substitution into the mixed evolution equations
yields the homogeneous transport system
\begin{align}
	\partial_v C_u
	&=\frac{F_{RM}}{F_M}R_v C_u
	+\frac{4F_{MM}L_uR_u}{AF_M}C_v,
	\nonumber\\
	\partial_u C_v
	&=\frac{F_{RM}}{F_M}R_u C_v
	+\frac{4F_{MM}L_vR_v}{AF_M}C_u.
	\label{eq:SM-existence-constraints}
\end{align}
The prescribed initial data satisfy $C_u=C_v=0$.
Uniqueness of the solution to the homogeneous
transport system therefore ensures that both
constraints remain satisfied.
The mass balance equations are consequently
recovered throughout the local evolution. Locally across the normal turning point $U=0$,
we construct a smooth Hamiltonian by solving
\begin{align}
	H_{0,bb}^{\mathrm{loc}}
	=2\tilde f'(H_0^{\mathrm{loc}})
\end{align}
at fixed $\mathcal R_1$, subject to
\begin{align}
	H_0^{\mathrm{loc}}(0,\mathcal R_1)
	&=\tilde f^{-1}_{\mathrm{loc}}(-\mathcal R_1),
	\nonumber\\
	H_{0,b}^{\mathrm{loc}}(0,\mathcal R_1)&=0.
\end{align}
Integration gives
\begin{align}
	(H_{0,b}^{\mathrm{loc}})^2
	=4[\mathcal R_1+\tilde f(H_0^{\mathrm{loc}})].
\end{align}
Since $H_{0,bb}^{\mathrm{loc}}\neq0$ locally,
both signs of $U=-RH_{0,b}^{\mathrm{loc}}/2$
are realized on a single smooth Hamiltonian branch.

To relate the double null solution to the canonical
formulation, we introduce Gaussian coordinates
locally using the timelike geodesics orthogonal
to the initial Cauchy surface. Let $n$ and $e$
denote the corresponding future unit normal and
outward radial unit vector. On the initial surface,
\begin{align}
	U=-n^\mu\nabla_\mu R=2\delta,
	\qquad
	\Xi=e^\mu\nabla_\mu R=\delta\chi(x)>0.
\end{align}
The initial conditions $S_0=S_{t,0}=0$
and uniform local regularity imply
$S=O(t^2)$ and $\partial_\mu S=O(t)$
near the initial surface.
In the conformal coordinates, the radial metric is
\begin{align}
	ds_2^2=e^S(-dt^2+dx^2).
\end{align}
Its Christoffel symbols are therefore $O(t)$.
The Gaussian normal geodesics initially have
vanishing spatial velocity in these coordinates.
Integration of the geodesic equation gives
$dx/dt=O(t^2)$.
Consequently, the Gaussian orthonormal frame
differs from the conformal orthonormal frame
by a boost of order $O(t^2)$.

Moreover, since
\begin{align}
	\frac{\partial U}{\partial b}
	=-\frac{R}{2}H_{0,bb}^{\mathrm{loc}}
	=-R\tilde f'(H_0^{\mathrm{loc}})\neq0,
\end{align}
the implicit function theorem determines a smooth
canonical variable $b$ from the geometrical
variables $(R,U,\Xi)$ in a neighborhood of
the turning point.
The Hamiltonian reconstruction equation
\eqref{eq:SM-Hamiltonian-reconstruction}
and the geometrical reconstruction identity
\eqref{eq:SM-geometric-reconstruction},
together with local invertibility of $\tilde f$,
then ensure that
\begin{align}
	H_0^{\mathrm{loc}}(b,\mathcal R_1)
	=\frac{M}{R^3}.
\end{align}

On the transition interval $t=O(\delta)$,
Eq.~\eqref{eq:SM-existence-expansion} gives
$R_t=O(\delta)$ and
$R_x=\delta\chi(x)+O(\delta^2)$.
It follows that
\begin{align}
	\Xi=e^\mu\nabla_\mu R
	=\delta\chi(x)+O(\delta^2)>0
\end{align}
for all sufficiently small positive $\delta$.
The areal radius therefore remains a valid
spatial coordinate throughout the local transition.

Using the double null focusing and mixed
evolution equations, the Hessian of the areal
radius satisfies
\begin{align}
	k_-^\mu k_-^\nu\nabla_\mu\nabla_\nu R
	&=-16\pi GR\tilde f'\rho_{\mathrm{out}},
	\nonumber\\
	k_+^\mu k_+^\nu\nabla_\mu\nabla_\nu R
	&=-16\pi GR\tilde f'\rho_{\mathrm{in}},
	\nonumber\\
	k_-^\mu k_+^\nu\nabla_\mu\nabla_\nu R
	&=-F_R.
\end{align}
Since $n=(k_++k_-)/2$ and
$e=(k_+-k_-)/2$, projection onto the Gaussian
orthonormal frame gives
\begin{align}
	D_tU
	&=\frac12F_R+
	4\pi GR\tilde f'
	(\rho_{\mathrm{in}}+\rho_{\mathrm{out}}),
	\nonumber\\
	D_t\Xi
	&=-4\pi GR\tilde f'
	(\rho_{\mathrm{in}}-\rho_{\mathrm{out}}).
\end{align}
Using Eqs.~\eqref{eq:SM-energy-current}
and \eqref{eq:SM-V-definition}, these coincide with
the canonical evolution equations
\eqref{eq:SM-U-evolution}
and \eqref{eq:SM-Xi-evolution}.
Similarly, the double null mass equations
recover the canonical mass balance law and
radial mass constraint.

The locally reconstructed Hamiltonian therefore
provides a realization of this solution within
the spherical canonical theory. The construction is local in both radius and time. Embedding the reversal in smooth
collapse from an asymptotically flat past,
determining its global lifetime, and establishing
escape to $\mathscr I^+_{\mathrm{orig}}$ require
separate global information.

\section{Obstruction to a prescribed Hayward transition}
\label{sec:SM-Hayward-obstruction}

For the Hayward reconstruction \cite{H:06},
\begin{align}
	\tilde f(H_0)=\frac{H_0}{1+\ell^2H_0},\quad 
	\tilde f'(H_0)=\frac{1}{(1+\ell^2H_0)^2}>0,
	\label{eq:SM-Hayward-reconstruction}
\end{align}
the integrated flux criterion \eqref{eq:SM-focus-threshold} precludes the reversal of an initially contracting ingoing null ray under nonnegative outgoing energy density. We now investigate whether allowing negative energy radiation enables a prescribed interpolation between the contracting and expanding branches of the Hayward geometry. In particular, we examine whether the matter currents required to support such an interpolation satisfy the radial mass constraint and the independent canonical transport equations.

\begin{figure*}[!t]
	\centering
	\includegraphics[width=0.94\textwidth]
	{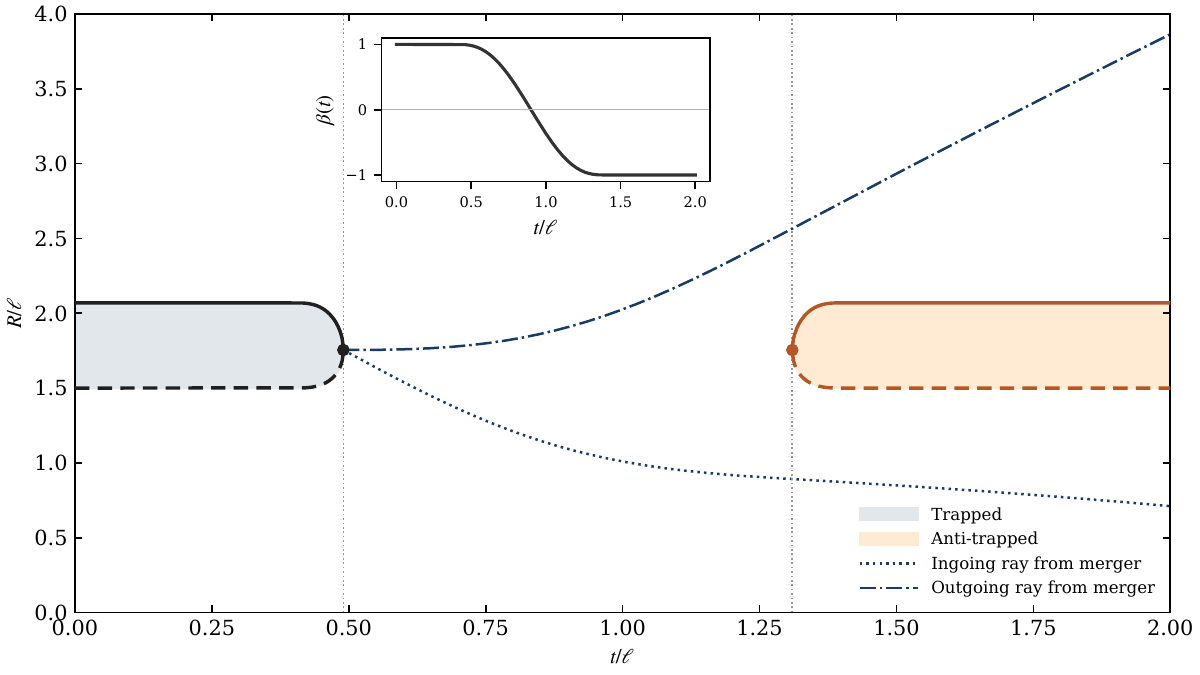}
	\caption{
		\textbf{Trapping structure of the prescribed Hayward history.}
		The geometry and parameters are given in Eqs.~\eqref{eq:SM-Hayward-prescribed-metric} and \eqref{eq:SM-Hayward-numerical-parameters}. The inset shows $\beta(t)$. Black and orange curves give $B=0$ and $W=0$, enclosing the shaded trapped and antitrapped regions. In each pair the larger radius is solid and the smaller radius is dashed. Filled markers locate pair disappearance and formation at $R_{\mathrm{fold}}$, and vertical lines delimit the intervening untrapped interval. Blue dotted and dash-dotted curves follow the ingoing and outgoing null rays launched at the disappearance event using Eq.~\eqref{eq:SM-Hayward-null-trajectories}. Every curve follows the prescribed metric.
	}
	\label{fig:SM-Hayward-trapping}
\end{figure*}

\subsection{Prescribed geometry and trapping structure}

Consider the Hayward vacuum with mass parameter $m_0$ in the spatially flat representation, $\Xi=1$. Using Eqs.~\eqref{eq:SM-geometric-reconstruction} and \eqref{eq:SM-Hayward-reconstruction}, the magnitude of the normal-flow velocity is
\begin{align}
	U_{\mathrm{abs}}(R)=R\sqrt{\tilde f\left(\frac{2m_0}{R^3}\right)}=R\sqrt{\frac{2m_0}{R^3+2m_0\ell^2}}.
	\label{eq:SM-Hayward-static-velocity}
\end{align}
The black hole and white hole configurations correspond to $U=U_{\mathrm{abs}}$ and $U=-U_{\mathrm{abs}}$, respectively.

We prescribe an interpolation between these configurations
of the form
\begin{align}
	\Xi(t,R)=1,
	\qquad
	U(t,R)=\beta(t)U_{\mathrm{abs}}(R),
	\label{eq:SM-Hayward-prescribed-metric}
\end{align}
where $\beta(t)$ decreases from $+1$ to $-1$. For the numerical calculation, we use the $C^2$ interpolation
\begin{align}
	\beta(t)=
	\begin{cases}
		1, & t\leq t_{\mathrm{on}},\\
		1-2S(s), & t_{\mathrm{on}}<t<t_{\mathrm{off}},\\
		-1, & t\geq t_{\mathrm{off}},
	\end{cases}
	\label{eq:SM-Hayward-beta}
\end{align}
where
\begin{align}
	S(s)=10s^3-15s^4+6s^5, \quad s=\frac{t-t_{\mathrm{on}}}
	{t_{\mathrm{off}}-t_{\mathrm{on}}}.
	\label{eq:SM-Hayward-switch}
\end{align}
The first and second derivatives of $S$ vanish at $s=0$ and $s=1$, ensuring a $C^2$ matching to the initial and final vacuum configurations.

The marginality conditions $B=0$ and $W=0$ become
\begin{align}
	\beta U_{\mathrm{abs}}=1,
	\qquad
	\beta U_{\mathrm{abs}}=-1,
	\label{eq:SM-Hayward-marginal-conditions}
\end{align}
respectively. Since
\begin{align}
	\partial_R U_{\mathrm{abs}}^2
	=\frac{2m_0R(4m_0\ell^2-R^3)}
	{(R^3+2m_0\ell^2)^2},
\end{align}
the profile $U_{\mathrm{abs}}$ attains its unique maximum at
\begin{align}
	R_{\mathrm{fold}}=(4m_0\ell^2)^{1/3},
	\label{eq:SM-Hayward-fold-radius}
\end{align}
with
\begin{align}
	U_{\mathrm{abs}}^{\max}
	=\frac{R_{\mathrm{fold}}}{\sqrt{3}\ell}.
\end{align}
Marginal spheres therefore exist if and only if $|\beta|\geq\beta_{\mathrm{crit}}$, where
\begin{align}
	\beta_{\mathrm{crit}}
	=\frac{1}{U_{\mathrm{abs}}^{\max}}
	=\sqrt{3}\left(\frac{\ell}{4m_0}\right)^{1/3}.
	\label{eq:SM-Hayward-critical-beta}
\end{align}
For a supercritical vacuum mass, $m_0>3\sqrt{3}\ell/4$, the initial geometry contains a bounded trapped region. As $\beta$ decreases, its two bounding marginal spheres coalesce at $\beta=\beta_{\mathrm{crit}}$. The geometry is untrapped throughout the interval $|\beta|<\beta_{\mathrm{crit}}$, while a bounded antitrapped region emerges for $\beta<-\beta_{\mathrm{crit}}$.

Figure~\ref{fig:SM-Hayward-trapping} illustrates this sequence for
\begin{align}
	G=\ell=1,\quad m_0=1.35,\quad
	t_{\mathrm{on}}=0.4,\quad t_{\mathrm{off}}=1.4.
	\label{eq:SM-Hayward-numerical-parameters}
\end{align}
To examine the causal relation between the two marginal pair events, we integrate the radial null equations
\begin{align}
	\frac{dR_\pm}{dt}
	=-\beta(t)U_{\mathrm{abs}}(R_\pm)\pm1,
	\label{eq:SM-Hayward-null-trajectories}
\end{align}
with both trajectories launched from $R=R_{\mathrm{fold}}$ at the coalescence of the trapped marginal spheres. Neither trajectory enters the subsequently formed antitrapped region within the time interval displayed in
Fig.~\ref{fig:SM-Hayward-trapping}. The disappearance of the trapped region and the subsequent formation of an antitrapped region therefore do not, by themselves, establish a transition along an individual null geodesic.

Although the prescribed interpolation exhibits the desired change in trapping structure, its construction is purely kinematical. We must therefore determine
whether the matter currents required to sustain it are compatible with the coupled gravitational and canonical matter equations.

\subsection{Reconstructed currents and radial constraint}

For the prescribed geometry \eqref{eq:SM-Hayward-prescribed-metric}, the
geometrical reconstruction identity \eqref{eq:SM-geometric-reconstruction} reduces to
\begin{align}
	\frac{\beta^2U_{\mathrm{abs}}^2}{R^2}
	=\frac{H_0}{1+\ell^2H_0}.
\end{align}
Inverting this relation and using Eq.~\eqref{eq:SM-Hayward-static-velocity}, we obtain
\begin{align}
	H_0(t,R)
	=\frac{2m_0\beta^2}
	{R^3+2m_0\ell^2(1-\beta^2)},
	\label{eq:SM-Hayward-H0}
\end{align}
and hence
\begin{align}
	M(t,R)
	=\frac{2m_0\beta^2R^3}
	{R^3+2m_0\ell^2(1-\beta^2)}.
	\label{eq:SM-Hayward-mass}
\end{align}
The mass variable recovers its vacuum value $M=2m_0$ at $\beta=\pm1$ but generally depends on both time and radius during the interpolation.

Since $\Xi=1$ throughout the interpolation and $\tilde f'(H_0)>0$,
Eq.~\eqref{eq:SM-Xi-evolution} requires
\begin{align}
	j_{\mathrm{in}}+j_{\mathrm{out}}=0.
	\label{eq:SM-Hayward-balanced-currents}
\end{align}
Together with Eq.~\eqref{eq:SM-U-evolution}, this determines the matter currents uniquely as
\begin{align}
	j_{\mathrm{in}}
	=-j_{\mathrm{out}}
	=\frac{D_tU-V}{2G\tilde f'(H_0)},
	\label{eq:SM-Hayward-inverse-currents}
\end{align}
where the normal derivative of the prescribed velocity is
\begin{align}
	D_tU
	=\dot\beta U_{\mathrm{abs}}
	-\beta^2U_{\mathrm{abs}}\partial_RU_{\mathrm{abs}}.
	\label{eq:SM-Hayward-normal-acceleration}
\end{align}
The currents are thus reconstructed from the prescribed geometry rather than obtained by evolving independent canonical matter data.

Consider the midpoint $t=t_{\mathrm{mid}}$ of the interpolation, at which $\beta=0$ and $\dot\beta<0$. At this instant,
\begin{align}
	U=0,\qquad \Xi=1,\qquad H_0=M=0,
	\label{eq:SM-Hayward-midpoint-geometry}
\end{align}
while $D_tU=\dot\beta U_{\mathrm{abs}}<0$ for $R>0$. Since $V=0$ and $\tilde f'(0)=1$, Eq.~\eqref{eq:SM-Hayward-inverse-currents} reduces to
\begin{align}
	j_{\mathrm{in}}
	=-j_{\mathrm{out}}
	=\frac{\dot\beta U_{\mathrm{abs}}}{2G}.
	\label{eq:SM-Hayward-midpoint-currents}
\end{align}
Using Eq.~\eqref{eq:SM-energy-current}, the corresponding energy densities are
\begin{align}
	\rho_{\mathrm{in}}
	=\rho_{\mathrm{out}}
	=\frac{\dot\beta U_{\mathrm{abs}}}{8\pi GR}<0.
	\label{eq:SM-Hayward-negative-energy}
\end{align}
Thus, preservation of the spatially flat slicing requires equal energy densities for the two streams, while the prescribed reversal of the normal motion forces both densities to be negative at the midpoint.

Allowing negative energy radiation, however, does not resolve the incompatibility with the radial mass constraint. Since $M(t_{\mathrm{mid}},R)=0$ at every radius, one has $\partial_RM(t_{\mathrm{mid}},R)=0$. Evaluating the constraint residual
\eqref{eq:SM-focus-residual} using Eqs.~\eqref{eq:SM-Hayward-midpoint-geometry} and \eqref{eq:SM-Hayward-midpoint-currents}, we find
\begin{align}
	\mathcal E(t_{\mathrm{mid}},R)
	=-2R\dot\beta(t_{\mathrm{mid}})
	U_{\mathrm{abs}}(R)>0
	\label{eq:SM-Hayward-midpoint-residual}
\end{align}
for every finite $R>0$. The currents required by the prescribed interpolation therefore violate the radial mass constraint, irrespective of their energy signs. Consequently, the prescribed geometry cannot be realized within the sector of vanishing reference fluid energy density, even if negative energy null dust streams are admitted.

\subsection{Canonical transport obstruction}

Independently of the radial mass constraint, the reconstructed currents must satisfy the canonical transport equations. For the prescribed spatially
flat geometry, Eq.~\eqref{eq:SM-Hayward-balanced-currents} requires $\mathcal P=0$ throughout the interpolation. Writing
\begin{align}
	j_{\mathrm{in}}=-J,
	\qquad
	j_{\mathrm{out}}=J,
	\label{eq:SM-Hayward-J-definition}
\end{align}
we have $\mathcal S=-2RJ$. The evolution equations \eqref{eq:SM-focus-PS-transport}, evaluated at $\Xi=1$ and $\mathcal P=0$, then reduce to
\begin{align}
	\partial_R\mathcal S=0,
	\qquad
	D_t\mathcal S=2(\partial_RU)\mathcal S.
	\label{eq:SM-Hayward-reduced-transport}
\end{align}
The first equation imposes the radial compatibility condition
\begin{align}
	\partial_R(RJ)=0,
	\label{eq:SM-Hayward-radial-compatibility}
\end{align}
which requires
\begin{align}
	J(t,R)=\frac{C_J(t)}{R}
	\label{eq:SM-Hayward-required-current}
\end{align}
on each connected radial interval.

This condition is violated by the reconstructed currents at the midpoint of the interpolation. Indeed, using Eqs.~\eqref{eq:SM-Hayward-midpoint-currents} and \eqref{eq:SM-Hayward-static-velocity}, we obtain
\begin{align}
	RJ(t_{\mathrm{mid}},R)
	=-\frac{\dot\beta(t_{\mathrm{mid}})}{2G}
	\frac{\sqrt{2m_0}R^2}
	{\sqrt{R^3+2m_0\ell^2}}.
	\label{eq:SM-Hayward-midpoint-RJ}
\end{align}
Since
\begin{align}
	\partial_R\left(
	\frac{R^2}{\sqrt{R^3+2m_0\ell^2}}
	\right)
	=\frac{R(R^3+8m_0\ell^2)}
	{2(R^3+2m_0\ell^2)^{3/2}}>0
\end{align}
for $R>0$, the product $RJ$ is strictly increasing with radius, in contradiction with Eq.~\eqref{eq:SM-Hayward-radial-compatibility}. The reconstructed currents are therefore incompatible with canonical transport, independently of the reference fluid energy density.

More generally, substituting Eq.~\eqref{eq:SM-Hayward-required-current} into the second of Eqs.~\eqref{eq:SM-Hayward-reduced-transport} gives
\begin{align}
	\dot C_J=2C_J\partial_RU.
	\label{eq:SM-Hayward-integrability}
\end{align}
Wherever $C_J\neq0$, this requires $\partial_RU$ to be independent of radius and hence
\begin{align}
	U(t,R)=A_U(t)R+B_U(t).
	\label{eq:SM-Hayward-affine-velocity}
\end{align}
Thus, simultaneous canonical transport of two nonvanishing balanced streams on spatially flat slices requires an affine radial velocity profile. This restriction follows from the canonical matter equations independently of the particular choice of gravitational reconstruction function. The prescribed Hayward velocity $U=\beta(t)U_{\mathrm{abs}}(R)$ does not have this form for $\beta\neq0$.

\begin{figure*}[!t]
	\centering
	\includegraphics[width=0.98\textwidth]
	{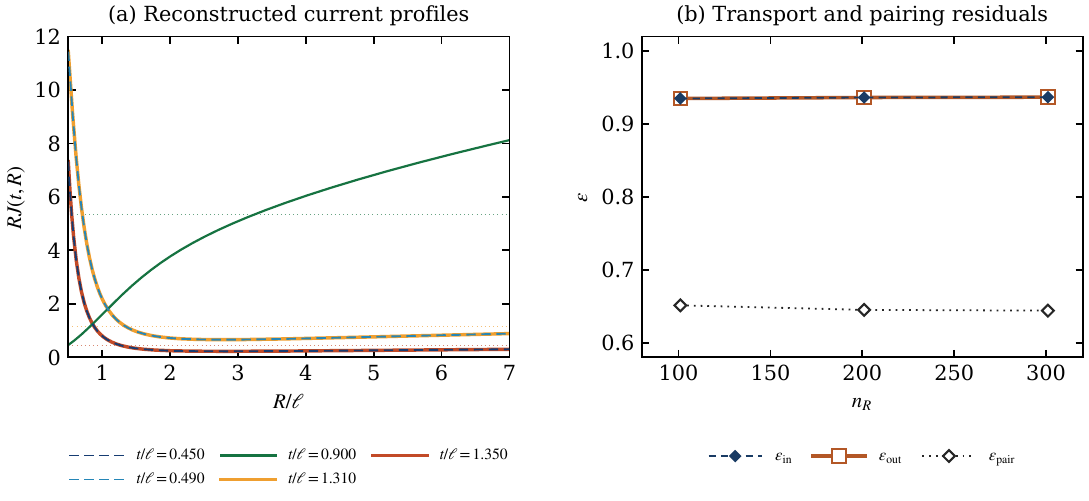}
	\caption{
		\textbf{Canonical transport obstruction.}
		(a) Reconstructed $RJ=Rj_{\mathrm{out}}=-Rj_{\mathrm{in}}$ at $t/\ell=0.450,0.490,0.900,1.310,1.350$. The first two profiles are dashed and the last three are solid. Profiles at times symmetric about $t=0.9\ell$ coincide. Dotted horizontal lines give radial means. Canonical transport requires radial constancy by Eq.~\eqref{eq:SM-Hayward-radial-compatibility}.
		(b) Residuals defined in Eqs.~\eqref{eq:SM-Hayward-transport-residual} and \eqref{eq:SM-Hayward-pair-residual}. Blue diamonds and orange squares show the two stream residuals, which coincide, and black diamonds show the pairing residual. The averaging uses 801 time levels and the endpoint exclusions stated in the text. The residuals approach approximately $0.937$ and $0.644$ under radial refinement.
	}
	\label{fig:SM-Hayward-transport}
\end{figure*}

Figure~\ref{fig:SM-Hayward-transport}(a) plots $RJ$ at five times for $0.5\ell\leq R\leq7\ell$, using Eq.~\eqref{eq:SM-Hayward-numerical-parameters}. Canonical transport requires these profiles to be constant in radius. Their radial means are shown by dotted lines. The profiles at $t=0.450$ and $t=1.350$ coincide, as do those at $t=0.490$ and $t=1.310$, owing to the symmetry of the prescribed interpolation. Indeed, the switching function satisfies
\begin{align}
	\beta(2t_{\mathrm{mid}}-t)&=-\beta(t),\quad 
	\dot\beta(2t_{\mathrm{mid}}-t)&=\dot\beta(t),
\end{align}
where $t_{\mathrm{mid}}=0.9$ for the chosen parameters. Since the reconstructed currents in Eq.~\eqref{eq:SM-Hayward-inverse-currents}
depend on $\beta$ through $\beta^2$ and $\dot\beta$, the profiles are symmetric about the midpoint. At $t=t_{\mathrm{mid}}$, the strictly increasing radial profile of $RJ$ follows directly from Eq.~\eqref{eq:SM-Hayward-midpoint-RJ}.

To quantify the violation of the individual canonical transport equations, we denote the left- and right-hand sides of Eq.~\eqref{eq:SM-current-evolution} by
\begin{align}
	L_s&=(\partial_t-v_s\partial_R)j_s,\quad 
	S_s&=\left(2\partial_Rv_s+\frac{v_s}{R}\right)j_s,
	\label{eq:SM-Hayward-transport-terms}
\end{align}
respectively. We define the dimensionless normalized transport residuals
\begin{align}
	\epsilon_s
	=\sqrt{
		\frac{\langle(L_s-S_s)^2\rangle}
		{\langle L_s^2+S_s^2\rangle}},
	\quad s\in\{\mathrm{in},\mathrm{out}\}.
	\label{eq:SM-Hayward-transport-residual}
\end{align}
The numerator measures the squared transport error, normalized by the squared magnitudes of the two sides.

Similarly, expressing the radial compatibility condition \eqref{eq:SM-Hayward-radial-compatibility} as $\partial_RJ+J/R=0$, we define
\begin{align}
	\epsilon_{\mathrm{pair}}
	=\sqrt{
		\frac{\left\langle
			(\partial_RJ+J/R)^2
			\right\rangle}
		{\left\langle
			(\partial_RJ)^2+(J/R)^2
			\right\rangle}}.
	\label{eq:SM-Hayward-pair-residual}
\end{align}
This residual measures the violation of the necessary radial compatibility condition for simultaneous transport of the balanced currents.

Here $\langle\cdot\rangle$ is the arithmetic mean over uniformly spaced radial grids on $0.5\ell\leq R\leq7\ell$, with $n_R=101,201,301$ points and both radial endpoints excluded. The time grid contains 801 uniformly spaced levels on $0.4\ell\leq t\leq1.4\ell$, with the first and last four time levels omitted from the average. Derivatives are evaluated using second order finite differences.

Figure~\ref{fig:SM-Hayward-transport}(b) shows the residuals under radial refinement. At $n_R=301$, the reproduced values are
\begin{align}
	\epsilon_{\mathrm{in}}
	\simeq\epsilon_{\mathrm{out}}\simeq0.936646,\quad
	\epsilon_{\mathrm{pair}}\simeq0.643927.
	\label{eq:SM-Hayward-residual-values}
\end{align}

All three residuals remain of order unity under radial refinement, consistently with the analytical obstruction. The explicit temporal sampling above fixes the averaging convention for these values. This interpolation violates the radial mass constraint in the sector $P_T=0$ and the canonical transport equations independently of the reference fluid energy. The obstruction applies to the prescribed history. Section~\ref{sec:SM-numerical-validation} gives a separate Hayward evolution with negative energy radiation.

\section{Positive-energy radiation shell: Initial data and evolution}
\label{sec:SM-shell}

We construct constrained initial data for a contracting radiation shell with positive energy in the AdS core model. The radiation density fixes the initial mass, and the coupled equations determine the subsequent trapping structure.

\subsection{Positive-energy initial data}

For the AdS core reconstruction \eqref{eq:SM-AdS-reconstruction}, we prescribe equal, nonnegative energy densities for the ingoing and outgoing null dust streams on the initial slice,
\begin{align}
	\rho_{\mathrm{in},0}(R)
	=\rho_{\mathrm{out},0}(R)
	=\frac12\rho_0(R),
	\label{eq:SM-shell-balanced-density}
\end{align}
where $\rho_0\geq0$ is the total radiation density. The two radial momentum densities cancel initially, and their pressures add to $\rho_0$. Each stream subsequently follows its own canonical evolution.

Using Eq.~\eqref{eq:SM-energy-current}, the initial currents are given by
\begin{align}
	j_{\mathrm{in},0}
	=-j_{\mathrm{out},0}
	=\frac{2\pi R\rho_0(R)}{\Xi_0^2}.
	\label{eq:SM-shell-initial-currents}
\end{align}
Substitution into the radial mass constraint \eqref{eq:SM-radial-mass-constraint} yields
\begin{align}
	\partial_RM_0=8\pi GR^2\rho_0(R).
	\label{eq:SM-shell-initial-mass-constraint}
\end{align}
For initial data with a regular center and no central mass contribution, integration gives
\begin{align}
	M_0(R)=8\pi G\int_0^R
	d\bar R\,\bar R^2\rho_0(\bar R).
	\label{eq:SM-shell-initial-mass-profile}
\end{align}
Thus the prescribed density determines $M_0$
independently of $U_0$. Once $M_0$ and $U_0$
are specified, the geometrical reconstruction
identity \eqref{eq:SM-geometric-reconstruction}
determines $\Xi_0$ through
\begin{align}
	\Xi_0^2=1+U_0^2-\mathcal C_0,
	\label{eq:SM-shell-initial-reconstruction}
\end{align}
where $\mathcal C_0(R)=\mathcal C(R,M_0(R))$.
For contracting initial data ($U_0>0$), trapped
spheres satisfy $\mathcal C_0>1$, subject to
$\Xi_0^2>0$.

To determine how the radial distribution of radiation controls the compactness, we introduce the mean enclosed density with respect to the areal-volume measure,
\begin{align}
	\bar\rho_0(R)=\frac{3}{R^3}
	\int_0^R d\bar R\,\bar R^2\rho_0(\bar R)=\frac{3M_0(R)}{8\pi GR^3}.
	\label{eq:SM-shell-mean-density}
\end{align}
Using Eq.~\eqref{eq:SM-shell-initial-mass-constraint}, the radial derivative of $H_0$ on the initial slice is
\begin{align}
	\partial_R\left(\frac{M_0}{R^3}\right)
	=\frac{8\pi G}{R}(\rho_0-\bar\rho_0).
\end{align}
Differentiating $\mathcal C_0$ consequently gives
\begin{align}
	\partial_R\mathcal C_0
	=2R\left[
	\tilde f(H_0)
	+4\pi G\tilde f'(H_0)
	(\rho_0-\bar\rho_0)
	\right],
	\label{eq:SM-shell-density-contrast}
\end{align}
where $H_0=M_0/R^3$ in this expression. At an interior maximum of the compactness on the branch with $\tilde f>0$ and $\tilde f'<0$, the condition $\partial_R\mathcal C_0=0$ requires
\begin{align}
	\rho_0-\bar\rho_0
	=-\frac{\tilde f(H_0)}
	{4\pi G\tilde f'(H_0)}>0.
	\label{eq:SM-shell-density-maximum}
\end{align}
This condition motivates a radiation shell surrounding a lower density interior, for which the local density can exceed the mean enclosed density.

For the AdS core reconstruction, the dimensionless variable $d$ introduced in Eq.~\eqref{eq:SM-AdS-reconstruction} satisfies
\begin{align}
	d=\frac{8\pi G\ell^2}{3}\bar\rho_0
\end{align}
on the initial slice. The interval $1/3<d<1$, in which the reconstruction function is positive and decreasing, therefore corresponds to
\begin{align}
	\frac{1}{8\pi G\ell^2}
	<\bar\rho_0
	<\frac{3}{8\pi G\ell^2}.
	\label{eq:SM-shell-mean-density-range}
\end{align}
We exploit these conditions below to construct a radiation shell whose compactness attains a maximum above unity on the decreasing reconstruction branch.

\subsection{Uniform shell and near marginal geometry}

We construct a radiation shell surrounding a vacuum interior. Motivated by the density conditions derived above, we choose the total initial density on the uniform part of the shell to be
\begin{align}
	\rho_\star=\frac{3}{8\pi G\ell^2}.
	\label{eq:SM-shell-uniform-density}
\end{align}
The initial mass constraint \eqref{eq:SM-shell-initial-mass-constraint} then becomes
\begin{align}
	\partial_RM_0=\frac{3R^2}{\ell^2},
\end{align}
which integrates to
\begin{align}
	\ell^2M_0=R^3-a^3.
	\label{eq:SM-shell-uniform-mass}
\end{align}
The constant $a>0$ is fixed by the integrated density through the inner transition. Its value need not coincide with a boundary of the matter distribution.

The dimensionless variable $d$ on the initial slice is therefore
\begin{align}
	d_0(R)=1-\left(\frac{a}{R}\right)^3.
	\label{eq:SM-shell-initial-d}
\end{align}
Using the AdS core reconstruction \eqref{eq:SM-AdS-reconstruction}, we express the compactness on the uniform layer as
\begin{align}
	\mathcal C_0
	=\frac{a^2}{\ell^2}
	\frac{d_0(1-d_0)^{1/3}}{(1+d_0)^2}.
	\label{eq:SM-shell-compactness}
\end{align}
For $0<d_0<1$, its logarithmic derivative is
\begin{align}
	\frac{1}{\mathcal C_0}
	\frac{d\mathcal C_0}{dd_0}
	=\frac{(1-2d_0)(3-d_0)}
	{3d_0(1-d_0)(1+d_0)}.
\end{align}
Since $d_0$ increases monotonically with $R$, the compactness attains its unique maximum at
\begin{align}
	d_0(R_p)=\frac12,
	\qquad
	R_p=2^{1/3}a,
	\label{eq:SM-shell-peak-location}
\end{align}
provided that $R_p$ lies within the uniform layer. At this radius,
\begin{align}
	\mathcal C_p\equiv\mathcal C_0(R_p)=\frac{R_p^2}{9\ell^2},\quad 
	\tilde f'\big(H_0(0,R_p)\big)=-\frac4{27}.
	\label{eq:SM-shell-peak-properties}
\end{align}
The compactness maximum thus lies strictly within the decreasing part of the reconstruction function.

We choose an initial contraction velocity proportional to the areal radius throughout the uniform layer,
\begin{align}
	U_0(R)=u_p\frac{R}{R_p},
	\qquad u_p>0.
	\label{eq:SM-shell-homologous-velocity}
\end{align}
The requirement that the sphere at $R_p$ be initially trapped while the spatial metric remains nondegenerate is
\begin{align}
	U_0^2(R_p)>\Xi_0^2(R_p)>0.
\end{align}
Using Eq.~\eqref{eq:SM-shell-initial-reconstruction}, this is equivalent to
\begin{align}
	0<\mathcal C_p-1<u_p^2.
\end{align}

To construct a family of configurations close to marginal trapping, we introduce a dimensionless parameter $\delta>0$ and choose
\begin{align}
	u_p=\frac32\delta,
	\qquad
	R_p=3\ell\sqrt{1+\frac54\delta^2}.
	\label{eq:SM-shell-delta-parameters}
\end{align}
These choices yield
\begin{align}
	\mathcal C_p-1=\frac54\delta^2,\quad U_0(R_p)=\frac32\delta, \quad \Xi_0(R_p)&=\delta,
	\label{eq:SM-shell-peak-initial-data}
\end{align}
and hence
\begin{align}
	B_0(R_p)=\frac{\delta}{2},
	\qquad
	W_0(R_p)=\frac{5\delta}{2}.
	\label{eq:SM-shell-initial-expansions}
\end{align}
Both quantities are positive for $\delta>0$, confirming that the sphere at the compactness maximum is trapped.

The nondegeneracy of the initial spatial metric can also be established throughout the uniform layer. From Eqs.~\eqref{eq:SM-shell-peak-properties},
\eqref{eq:SM-shell-homologous-velocity}, and \eqref{eq:SM-shell-delta-parameters}, the initial reconstruction identity can be written as
\begin{align}
	\Xi_0^2
	=1-\frac{\mathcal C_0}{\mathcal C_p}+\frac{\delta^2R^2}{4R_p^2}
	\left[
	9-45\frac{d_0(1-d_0)}{(1+d_0)^2}
	\right].
	\label{eq:SM-shell-uniform-Xi}
\end{align}
Since $\mathcal C_0\leq\mathcal C_p$ and
\begin{align}
	\frac{d_0(1-d_0)}{(1+d_0)^2}
	\leq\frac18,
\end{align}
we obtain the lower bound
\begin{align}
	\Xi_0^2
	\geq\frac{27}{32}\delta^2\frac{R^2}{R_p^2}>0
	\label{eq:SM-shell-uniform-Xi-bound}
\end{align}
for $\delta>0$ and $R>0$. The initial geometry is therefore nondegenerate throughout the uniform layer.

The parameter $\delta$ reduces the initial excess compactness while the angular sectional curvature at $R_p$ remains
\begin{align}
	\frac{\mathcal C_p}{R_p^2}
	=\frac{1}{9\ell^2},
	\label{eq:SM-shell-fixed-curvature}
\end{align}
independently of $\delta$.

The limit of the initial compactness profile can be characterized explicitly. At its maximum,
\begin{align}
	\partial_R\mathcal C_0(R_p)&=0,
	&\partial_R^2\mathcal C_0(R_p)&=-\frac{10}{9\ell^2}.
	\label{eq:SM-near-marginal-second-derivative}
\end{align}
Consequently, near $R_p$,
\begin{align}
	\mathcal C_0(R)-1
	=\frac54\delta^2-\frac{5(R-R_p)^2}{9\ell^2}
	+O\!\left(\frac{(R-R_p)^3}{\ell^3}\right).
	\label{eq:SM-near-marginal-profile}
\end{align}
The two initial marginal radii in the uniform layer therefore satisfy
\begin{align}
	R_{\mathrm{marg},1,2}
	=R_p\mp\frac32\delta\ell+O(\delta^2\ell).
	\label{eq:SM-near-marginal-roots}
\end{align}
As $\delta\to0^+$ they approach the double zero of $\mathcal C_0-1$ at $R=3\ell$, while the sectional curvature in Eq.~\eqref{eq:SM-shell-fixed-curvature} stays finite. The pair belongs to a matter configuration with a radially varying $M_0$. In a static vacuum geometry the derivative is taken at fixed $M$, and here
\begin{align}
	\left.F_R\right|_{R_p,M_0(R_p)}
	=2V_0(R_p)=-\frac{4R_p}{9\ell^2}\neq0.
	\label{eq:SM-near-marginal-vacuum-derivative}
\end{align}
Thus the spatial double root has a different defining condition from stationary vacuum extremality. All evolved members have $\delta>0$. At the formal endpoint $\delta=0$, $\Xi_0(R_p)=0$ and the areal chart degenerates. The finite positive parameter sequence is reported in Sec.~\ref{sec:SM-near-limit-validation}.

We employ the canonical amplitude representation
\eqref{eq:SM-amplitude-parametrization} with
$\epsilon_{\mathrm{in}}=\epsilon_{\mathrm{out}}=+1$.
For the initially balanced densities
\eqref{eq:SM-shell-balanced-density}, we choose

\begin{align}
	a_{\mathrm{in},0}(R)
	=a_{\mathrm{out},0}(R)
	=\frac{R}{\Xi_0(R)}\sqrt{2\pi\rho_0(R)}.
	\label{eq:SM-shell-initial-amplitudes}
\end{align}
Although initially equal, the two amplitudes subsequently evolve independently according to Eq.~\eqref{eq:SM-amplitude-evolution}, with
opposite values of $\sigma_s$.

Finally, the initial gravitational acceleration at the compactness maximum can be evaluated analytically. The initial balance of the currents implies $D_t\Xi=0$, while Eq.~\eqref{eq:SM-U-evolution}, evaluated using Eqs.~\eqref{eq:SM-shell-uniform-density}, \eqref{eq:SM-shell-initial-currents}, and
\eqref{eq:SM-shell-peak-properties}, gives
\begin{align}
	D_tU\big|_{t=0,R_p}
	=-\frac{2R_p}{9\ell^2}
	-\frac{2R_p}{9\ell^2}
	=-\frac{4R_p}{9\ell^2}.
	\label{eq:SM-shell-initial-acceleration}
\end{align}
The first and second contributions arise from $V$ and the null radiation, respectively. Since $D_tR=-U$, the corresponding normal trajectory satisfies
\begin{align}
	D_t^2R\big|_{t=0,R_p}
	=\frac{4R_p}{9\ell^2}>0.
	\label{eq:SM-shell-normal-deceleration}
\end{align}

The small initial inward velocities also explain the short transition times. Initially $D_tB=D_tW=-4R_p/(9\ell^2)$ at $R_p$, since the balanced streams give $D_t\Xi=0$. Using $B_0=\delta/2$ and $W_0=5\delta/2$, their initial linear estimates give
\begin{align}
	\frac{t_B^{\mathrm{lin}}}{\delta\ell}
	&=\frac{9\ell}{8R_p}\longrightarrow\frac38,
	\nonumber\\
	\frac{t_W^{\mathrm{lin}}}{\delta\ell}
	&=\frac{45\ell}{8R_p}\longrightarrow\frac{15}{8}.
	\label{eq:SM-near-marginal-time-estimates}
\end{align}
The limits follow as $R_p\to3\ell$. These estimates describe the leading local time scale. More explicitly, introducing rescaled variables $z=(R-R_p)/(\delta\ell)$ and $\tau=t/(\delta\ell)$ on bounded $(z,\tau)$, the initial data give $\Xi_0/\delta=\sqrt{1+5z^2/9}+O(\delta)$ and $U_0/\delta=3/2+O(\delta)$, while the rescaled amplitudes $\delta a_s$ change by $O(\delta)$ over $\tau=O(1)$. Keeping $\Xi/\delta$ constant to leading order and integrating the leading peak acceleration $-4/(3\ell)$ yields the local small-$\delta$ profiles
\begin{align}
	\frac{U}{\delta}=\frac32-\frac43\tau+O(\delta),
	\qquad
	\frac{\Xi}{\delta}=\sqrt{1+\frac{5z^2}{9}}+O(\delta).
	\label{eq:SM-small-delta-profiles}
\end{align}
The leading profiles
\eqref{eq:SM-small-delta-profiles}
give the disappearance of the trapped region
at $\tau_B=3/8$ and the formation of the
antitrapped region at $\tau_W=15/8$.
Both events occur at $z=0$ to leading order.

During this interval, the ingoing null ray
moves by only $O(\delta^2\ell)$.
Its reversal time therefore satisfies
$t_{\mathcal J}/(\delta\ell)\to15/8$,
while the leading accumulated flux is
$\mathcal J/W_0=8\tau/15$.

The limit $\delta\to0^+$ requires special care.
At $\delta=0$, the initial data satisfy
$U_0=0$ and
\begin{align}
	\Xi_0^2\simeq
	\frac{5(R-3\ell)^2}{9\ell^2}
\end{align}
near the double marginal sphere.
The proper radial distance $\int dR/\Xi_0$
to $R=3\ell$ then diverges logarithmically.
Thus, the limiting initial slice does not provide
a regular continuation across the double
marginal sphere in the areal chart.

The results for finite $\delta$ instead describe
regular configurations whose initial contraction
velocity is of order $\delta$, while the initial
outward acceleration remains of order $1/\ell$.

The initial contraction therefore decelerates, with positive energy radiation enhancing the outward acceleration on the decreasing reconstruction branch. Whether this evolution subsequently reverses the ingoing null expansion is determined by the integrated flux criterion \eqref{eq:SM-focus-threshold}.

\subsection{Smooth matching and compact extension}

The initial data constructed above describe the uniform density part of a radiation shell. We now show that this layer admits a smooth extension to a compact matter distribution surrounding a regular vacuum interior and matched to an asymptotically flat vacuum exterior.

Introducing $y=R^3$ and the density fraction $s(y)=\rho_0(R)/\rho_\star$, the initial mass constraint \eqref{eq:SM-shell-initial-mass-constraint} takes the form
\begin{align}
	\frac{dM_0}{dy}=\frac{s(y)}{\ell^2}.
	\label{eq:SM-shell-mass-y}
\end{align}
To preserve the mass profile on the uniform layer, we introduce a smooth transition from the vacuum interior to the constant density region, satisfying
\begin{align}
	s(a^3+z)+s(a^3-z)=1
	\label{eq:SM-shell-inner-symmetry}
\end{align}
for $|z|\leq\Delta y$, with $s=0$ below
$y=a^3-\Delta y$ and $s=1$ immediately above
$y=a^3+\Delta y$.
This symmetry implies
\begin{align}
	\int_{a^3-\Delta y}^{a^3+\Delta y}
	s(y)\,dy=\Delta y.
	\label{eq:SM-shell-inner-ramp-integral}
\end{align}
Imposing $M_0=0$ in the empty interior and integrating Eq.~\eqref{eq:SM-shell-mass-y} therefore recovers
\begin{align}
	\ell^2M_0=y-a^3
\end{align}
exactly throughout the uniform layer.

The smooth transitions between the uniform density layer and the vacuum regions can be constructed explicitly using the function
\begin{align}
	p(z)=
	\begin{cases}
		0, & z\leq0,\\[2pt]
		\displaystyle
		\frac{1}{
			1+\exp\left(\frac1z-\frac1{1-z}\right)},
		&0<z<1,\\[8pt]
		1, & z\geq1.
	\end{cases}
	\label{eq:SM-shell-outer-taper}
\end{align}
The function satisfies $p(z)+p(1-z)=1$, and all its derivatives of positive order vanish at the endpoints of the transition interval.

For the compact extension, we terminate the uniform density layer at
$R_1$ and smoothly reduce the density to zero at $R_2$, where
\begin{align}
	R_1=3.5\ell,
	\qquad
	R_2=3.6\ell.
	\label{eq:SM-shell-outer-radii}
\end{align}
A complete density profile satisfying the required matching conditions is
\begin{align}
	\rho_0(R)
	=\rho_\star
	p\left(\frac{R^3-a^3+\Delta y}{2\Delta y}\right)
	[1-p(z)],
	\label{eq:SM-shell-density-profile}
\end{align}
where
\begin{align}
	z=\frac{R^3-R_1^3}{R_2^3-R_1^3}.
\end{align}
Choose $\Delta y>0$ so that the inner density transition lies below the radial interval evolved numerically. The reproduced compact profiles use $\Delta y=0.10\ell^3$. This is a free matching parameter, and the symmetry in Eq.~\eqref{eq:SM-shell-inner-symmetry} preserves the uniform mass profile for every admissible choice.

The density and its square root vanish smoothly at both matter boundaries. Consequently, the canonical amplitudes \eqref{eq:SM-shell-initial-amplitudes} also vanish smoothly at these boundaries whenever $\Xi_0>0$. Using the symmetry of $p(z)$, the mass contribution from the outer density transition is
\begin{align}
	M_0(R_2)-M_0(R_1)
	=\frac{R_2^3-R_1^3}{2\ell^2}.
\end{align}
Together with Eq.~\eqref{eq:SM-shell-uniform-mass}, this gives the constant exterior mass
\begin{align}
	\ell^2M_\infty
	=\frac{R_1^3+R_2^3}{2}-a^3.
	\label{eq:SM-shell-exterior-mass}
\end{align}
Thus, $M_0(R)=M_\infty$ for $R\geq R_2$, where both radiation streams vanish.

It remains to establish that the compact extension can be constructed without
degeneration of the initial radial geometry. The required condition is
\begin{align}
	\Xi_0^2=1+U_0^2-\mathcal C_0>0,
	\label{eq:SM-shell-Lorentzian-condition}
\end{align}
which has already been established throughout the uniform layer in
Eq.~\eqref{eq:SM-shell-uniform-Xi-bound}.

In the empty interior, $M_0=0$ and hence $\mathcal C_0=0$. Retaining the velocity profile proportional to radius \eqref{eq:SM-shell-homologous-velocity} gives $U_0=O(R)$ and
\begin{align}
	\Xi_0^2=1+O(R^2)
\end{align}
near the center, ensuring its regularity.

Across the inner density transition,
\begin{align}
	0\leq\ell^2M_0\leq\Delta y,
	\qquad
	R^3\geq a^3-\Delta y.
\end{align}
Since $\tilde f(H_0)\leq H_0$ for $H_0\geq0$, the compactness satisfies
\begin{align}
	\mathcal C_0
	\leq\frac{M_0}{R}
	\leq
	\frac{\Delta y}{
		\ell^2(a^3-\Delta y)^{1/3}}.
	\label{eq:SM-shell-inner-compactness-bound}
\end{align}
The right-hand side tends to zero as $\Delta y\to0$. Thus, a sufficiently narrow inner transition guarantees $\Xi_0^2>0$ without modifying the velocity profile proportional to radius.

Across the outer density transition, we extend the velocity profile smoothly as
\begin{align}
	U_0(R)
	=\frac{3\delta}{2}\frac{R}{R_p}
	+0.35p(z).
	\label{eq:SM-shell-signal-velocity}
\end{align}
At $\delta=0.04$, this coincides with the initial velocity profile used in the
outgoing-signal construction discussed in Sec.~\ref{sec:SM-causal-structure}.

To verify the nondegeneracy of this extension, we define $D=R_2^3-R_1^3$. The mass profile across the outer density transition is given by
\begin{align}
	\ell^2M_0
	=R_1^3-a^3
	+D\int_0^z[1-p(\zeta)]\,d\zeta.
	\label{eq:SM-shell-outer-mass-profile}
\end{align}
Because $1-p(z)$ is monotonically decreasing and has mean value $1/2$ over $0\leq z\leq1$,
\begin{align}
	\int_0^z[1-p(\zeta)]\,d\zeta
	\geq\frac{z}{2}.
\end{align}
Consequently,
\begin{align}
	d_0
	\geq
	\frac{R_1^3-a^3+Dz/2}{R_1^3+Dz}.
	\label{eq:SM-shell-outer-d-bound}
\end{align}

For $0<\delta\leq0.04$, let $a_{\max}=R_p(0.04)/2^{1/3}$. On an interval $z_-\leq z\leq z_+$, Eq.~\eqref{eq:SM-shell-outer-d-bound} implies
\begin{align}
	d_0\geq d_{\min}
	\equiv
	\frac{R_1^3-a_{\max}^3+Dz_+/2}
	{R_1^3+Dz_+}.
\end{align}
Since $d_{\min}>1/3$ throughout the outer density transition, the reconstruction function is monotonically decreasing over the relevant range of $d_0$. Using $U_0\geq0.35p(z_-)$, we obtain
\begin{align}
	\Xi_0^2
	\geq{}1+[0.35p(z_-)]^2-(R_1^3+Dz_+)^{2/3}
	\tilde f\left(\frac{d_{\min}}{\ell^2}\right).
	\label{eq:SM-shell-outer-Xi-bound}
\end{align}
Evaluating this bound on the subintervals $[0,1/2]$, $[1/2,3/4]$, and $[3/4,1]$ gives lower bounds exceeding $0.0180$, $0.0247$, and $0.0775$, respectively. Hence $\Xi_0^2>0$ throughout the outer density transition.

Finally, the strict positivity of $\Xi_0^2$ at
$R_2$ allows the velocity profile to be extended
smoothly into an adjacent vacuum region.
There, $U_0^2$ can be interpolated smoothly to
the vacuum compactness
$\mathcal C_\infty(R)=\mathcal C(R,M_\infty)$
while preserving
Eq.~\eqref{eq:SM-shell-Lorentzian-condition}.
Beyond the matching region, the choice
\begin{align}
	U_0=\sqrt{\mathcal C_\infty},
	\qquad
	\Xi_0=1
	\label{eq:SM-shell-vacuum-extension}
\end{align}
provides an asymptotically flat vacuum extension with mass parameter
$m_\infty=M_\infty/2$.

The compact data therefore admit a regular center and one asymptotically flat end. The local evolutions below sample the uniform layer before signals from either computational boundary reach the observational interval.

\subsection{Coupled evolution and formation of antitrapped spheres}

We evolve the gravitational variables $U$, $\Xi$, and $M$ together with the two independent canonical amplitudes $a_{\mathrm{in}}$ and $a_{\mathrm{out}}$. Substituting Eq.~\eqref{eq:SM-amplitude-density} into the gravitational evolution equations derived in Sec.~\ref{sec:SM-LTB}, and using Eq.~\eqref{eq:SM-amplitude-evolution} for the matter sector, we obtain
\begin{align}
	&\partial_t U
	= U\partial_R U + V
	+ \frac{G\Xi^2}{R}\tilde f'(H_0)
	\left(a_{\mathrm{in}}^2+a_{\mathrm{out}}^2\right),
	\nonumber\\
	&\partial_t\Xi
	= U\partial_R\Xi
	- \frac{G\Xi^2}{R}\tilde f'(H_0)
	\left(a_{\mathrm{in}}^2-a_{\mathrm{out}}^2\right),
	\nonumber\\
	&\partial_t M
	= U\partial_R M
	+ 2G\Xi^2\big[
	(U+\Xi)a_{\mathrm{in}}^2
	+ (U-\Xi)a_{\mathrm{out}}^2
	\big],
	\nonumber\\
	&\partial_t a_{\mathrm{in}}
	= \partial_R\left[(U+\Xi)a_{\mathrm{in}}\right],
	\nonumber\\
	&\partial_t a_{\mathrm{out}}
	= \partial_R\left[(U-\Xi)a_{\mathrm{out}}\right].
	\label{eq:SM-shell-evolution-system}
\end{align}
The quantity $V$ is given by
Eq.~\eqref{eq:SM-V-definition}, while $\tilde f$
and $\tilde f'$ are evaluated directly from the
evolved mass. All five fields are evolved from
constrained initial data, and the two constraints
are monitored as described in
Sec.~\ref{sec:SM-numerical-validation}.

In addition to the field evolution, we independently integrate the ingoing null ray launched from the initial compactness maximum $R_p$. Denoting its areal radius by $R_\gamma(t)$, the characteristic equation, affine integrating factor, and accumulated focusing flux satisfy
\begin{align}
	&\frac{dR_\gamma}{dt}
	=-(U+\Xi)\big|_\gamma,
	\nonumber\\
	&\frac{d\ln I_-}{dt}
	=\left[
	\partial_RU
	-\frac{G\Xi}{R}\tilde f'(H_0)
	(a_{\mathrm{in}}^2-a_{\mathrm{out}}^2)
	\right]_\gamma,
	\nonumber\\
	&\frac{d\mathcal J}{dt}
	=-4GI_-
	\left[
	\frac{\Xi^2}{R}
	\tilde f'(H_0)a_{\mathrm{out}}^2
	\right]_\gamma,
	\label{eq:SM-shell-ray-evolution}
\end{align}
where the subscript $\gamma$ denotes evaluation along the ingoing null trajectory. These equations follow from Eqs.~\eqref{eq:SM-focus-affine-equation}
and \eqref{eq:SM-focus-integrated-flux}, together with the amplitude representation of the energy densities.

The initial conditions for the ray are
\begin{align}
	R_\gamma(0)=R_p,\qquad
	I_-(0)=1,\qquad
	\mathcal J(0)=0,
	\label{eq:SM-shell-ray-initial-data}
\end{align}
with initial inward velocity given by
Eq.~\eqref{eq:SM-shell-initial-expansions}. The flux $\mathcal J$ is accumulated by integrating the last of Eqs.~\eqref{eq:SM-shell-ray-evolution}, rather than by evaluating the difference
$W_0-I_-W$ from the evolved geometry. The agreement between these independently calculated quantities tests the integrated focusing identity \eqref{eq:SM-focus-flux-budget}.

We discretize the radial derivatives using second order centered finite differences in the interior and second order one sided differences at the computational boundaries, without imposing an independently prescribed incoming boundary profile; boundary independence over the observational interval is enforced by the causal propagation buffer \eqref{eq:SM-shell-boundary-buffer} and verified via the enlarged-domain runs below. The fields and the quantities in Eq.~\eqref{eq:SM-shell-ray-evolution} are advanced simultaneously using fourth order Runge--Kutta time integration, with

\begin{align}
	\Delta t\leq\frac{\Delta R}{4}.
	\label{eq:SM-shell-time-step}
\end{align}
The evolved fields are evaluated along the null trajectory by linear interpolation on
the radial grid.

For the two representative configurations, we use computational intervals
$|R-R_p|\leq L_{\mathrm{comp}}$ and observational intervals
$|R-R_p|\leq L_{\mathrm{obs}}$, with
\begin{align}
	\begin{array}{c|cc}
		\delta
		&L_{\mathrm{comp}}/\ell
		&L_{\mathrm{obs}}/\ell\\ \hline
		0.01&0.20&0.15\\
		0.04&0.40&0.28
	\end{array}
	\label{eq:SM-shell-domain-widths}
\end{align}
Both intervals lie within the uniform density part of the initial shell, and the evolution is followed until
\begin{align}
	t_{\mathrm{end}}=3\delta\ell.
	\label{eq:SM-shell-evolution-time}
\end{align}

The radial coordinate velocities of the ingoing, outgoing, and normal characteristic families are $-U-\Xi$, $-U+\Xi$, and $-U$, respectively. Since $\Xi>0$, their absolute values are bounded above by $|U|+\Xi$. We therefore monitor the characteristic propagation bound
\begin{align}
	t_{\mathrm{end}}
	\max_{\mathrm{evolved\ grid}}(|U|+\Xi)
	<L_{\mathrm{comp}}-L_{\mathrm{obs}}.
	\label{eq:SM-shell-boundary-buffer}
\end{align}
Both evolutions satisfy this bound. Section~\ref{sec:SM-numerical-validation} also tests domain dependence by enlarging the computational interval.

The trapping structure is determined by the zeros and signs of $B$ and $W$, defined in Eq.~\eqref{eq:SM-focus-BW}. Initially, the observational interval contains two roots of $B=0$ bounding a trapped region, while $W>0$ throughout the interval. During the evolution, the two roots approach each other and disappear through the merger of the corresponding marginal spheres.

For a smooth interior merger, the disappearance event satisfies
\begin{align}
	B(t_B,R_B)=0,
	\qquad
	\partial_RB(t_B,R_B)=0,
	\label{eq:SM-shell-trapped-fold}
\end{align}
where $B$ attains a spatial maximum. The observational interval subsequently becomes entirely untrapped, with $B<0<W$. A second marginal pair then forms at a spatial minimum of $W$, satisfying
\begin{align}
	W(t_W,R_W)=0,
	\qquad
	\partial_RW(t_W,R_W)=0.
	\label{eq:SM-shell-antitrapped-fold}
\end{align}
Between the newly formed roots, $W<0$. Since $B=W-2\Xi$ and $\Xi>0$, one also has $B<0$, so both future directed null expansions are positive. The new pair therefore bounds an antitrapped region.

Numerically, we count the sign changes of $B$ and $W$ on successive spatial grids. Writing $N_B$ and $N_W$ for the corresponding numbers of resolved marginal roots, we obtain the sequence
\begin{align}
	(N_B,N_W):
	\quad
	(2,0)\longrightarrow(0,0)
	\longrightarrow(0,2)
	\label{eq:SM-shell-root-sequence}
\end{align}
in both configurations. Throughout the evolution, the endpoints of the observational interval remain untrapped, with $B<0<W$. Thus, the changes in the root counts correspond to the disappearance and formation of marginal pairs within the observational interval, rather than to marginal spheres crossing its boundaries.

The event times $t_B$ and $t_W$ are estimated by linearly interpolating the zero crossings of the grid extrema
\begin{align}
	B_{\max}(t)
	&=\max_{|R-R_p|\leq L_{\mathrm{obs}}}B(t,R),
	\nonumber\\
	W_{\min}(t)
	&=\min_{|R-R_p|\leq L_{\mathrm{obs}}}W(t,R),
	\label{eq:SM-shell-marginal-extrema}
\end{align}
respectively. Table~\ref{tab:SM-shell-results} gives the event times and final flux ratios. The $\delta=0.04$ evolution is shown in Fig.~1 of the Letter. The $\delta=0.01$ example follows the same sequence on a shorter time scale.

\begin{table*}[t]
	\begin{ruledtabular}
		\begin{tabular}{cccc}
			$\delta$
			& $t_B/\ell$
			& $t_W/\ell$
			& $\mathcal J/W_0$\\
			\hline
			$0.01$ & $0.00375$ & $0.01874$ & $1.5985$\\
			$0.04$ & $0.01502$ & $0.07418$ & $1.5761$
		\end{tabular}
	\end{ruledtabular}
	\caption{
		\textbf{Positive energy radiation shell evolutions.}
		The parameter $\delta$ controls the initial
		excess compactness through
		Eq.~\eqref{eq:SM-shell-peak-initial-data}.
		The times $t_B$ and $t_W$ denote the
		disappearance of the bounded trapped region
		and the formation of the bounded antitrapped
		region, respectively, estimated from the
		zero crossings of the extrema in
		Eq.~\eqref{eq:SM-shell-marginal-extrema}.
		The final column gives the independently
		integrated focusing flux $\mathcal J$,
		normalized by the initial inward velocity
		$W_0(R_p)=5\delta/2$, along the ingoing
		null ray launched at $R_p$ and evaluated
		at $t_{\mathrm{end}}=3\delta\ell$.
		A value $\mathcal J/W_0>1$ establishes
		reversal of the ingoing affine radial
		velocity according to
		Eq.~\eqref{eq:SM-focus-threshold}.
	}
	\label{tab:SM-shell-results}
\end{table*}

The independent focusing calculation establishes that the change in trapping structure is accompanied by a reversal of the ingoing affine radial velocity. Using the integrated focusing identity
\eqref{eq:SM-focus-flux-budget}, we have
\begin{align}
	\frac{1}{W_0}\frac{dR_\gamma}{d\lambda_-}
	=\frac{\mathcal J}{W_0}-1.
	\label{eq:SM-shell-normalized-affine-velocity}
\end{align}
For $\delta=0.04$, the independently accumulated flux reaches
\begin{align}
	\frac{\mathcal J}{W_0}\simeq1.5761
	\qquad\text{at}\qquad t=0.12\ell,
	\label{eq:SM-shell-flux-result}
\end{align}
so that
\begin{align}
	\frac{1}{W_0}\frac{dR_\gamma}{d\lambda_-}
	\simeq0.5761>0.
\end{align}
The corresponding value for $\delta=0.01$ is approximately $0.5985$ at $t=0.03\ell$. Along both rays, $\tilde f'<0$ and $\rho_{\mathrm{out}}\geq0$, so the accumulated flux grows until it exceeds the initial inward velocity. The monitored ingoing ray starts in the trapped region and later has $W<0$. Since $B=W-2\Xi<0$, it then lies in the antitrapped region. This verifies the change along a single future null geodesic.

The marginal pair formation time $t_W$ and the time at which $\mathcal J=W_0$ along a particular ingoing ray are distinct diagnostics. The former characterizes the first appearance of antitrapped spheres within the observational interval, whereas the latter determines when the selected ingoing ray becomes marginal and subsequently enters the antitrapped region. The numerical convergence, preservation of the constraints, and regularity of the
characteristic maps are examined in Sec.~\ref{sec:SM-numerical-validation}. The relation between this local transition and the outer horizons of the compact configuration is addressed separately in Sec.~\ref{sec:SM-causal-structure}.

\section{Numerical validation and robustness}
\label{sec:SM-numerical-validation}

We test convergence, constraint preservation, the independently integrated focusing law, and the separation of all three characteristic families. Independent initial profiles then test the dependence on the reconstruction function, stream balance, and geometric extrema.

\subsection{Numerical convergence and domain independence}

We refine the two shell evolutions on the domains in Eq.~\eqref{eq:SM-shell-domain-widths}. For each configuration, we compare evolutions with $801$ and $1601$ uniformly spaced radial grid points, corresponding to a factor of two reduction in $\Delta R$. The time step is reduced accordingly, subject to Eq.~\eqref{eq:SM-shell-time-step}. Both resolutions reproduce the marginal-root sequence \eqref{eq:SM-shell-root-sequence}, with the disappearance of the trapped marginal pair preceding the formation of the antitrapped pair.

Denoting the event times obtained with $n_R$ radial grid points by $t_B^{(n_R)}$ and $t_W^{(n_R)}$, we find
\begin{align}
	\max_{i\in\{B,W\}}
	\left|t_i^{(1601)}-t_i^{(801)}\right|
	<1.2\times10^{-6}\ell
	\label{eq:SM-validation-time-convergence}
\end{align}
for both values of $\delta$.

To test sensitivity to the computational boundaries, we additionally increase the computational half width by $20\%$ while keeping the observational interval
and radial grid spacing fixed. The enlarged domains are discretized using $1921$ radial grid points. This modification leaves the reported event times unchanged to the precision quoted in Table~\ref{tab:SM-shell-results}. Together with Eq.~\eqref{eq:SM-shell-boundary-buffer}, these tests support boundary independence over the reported interval.

\subsection{Constraint preservation and focusing identity}

The independently evolved variables allow separate tests of the radial constraint and reconstruction identity. We monitor the radial constraint residual $\mathcal E$ and the geometrical reconstruction residual $\mathcal E_{\mathrm{rec}}$, defined in Eqs.~\eqref{eq:SM-focus-residual} and \eqref{eq:SM-reconstruction-residual}, respectively. In terms of the evolved canonical amplitudes, the radial constraint residual takes the form
\begin{align}
	\mathcal E
	=\partial_RM
	-2G\Xi\big[
	U(a_{\mathrm{in}}^2-a_{\mathrm{out}}^2)
	+\Xi(a_{\mathrm{in}}^2+a_{\mathrm{out}}^2)
	\big].
	\label{eq:SM-validation-E}
\end{align}
The continuum propagation equations derived in Sec.~\ref{sec:SM-focusing} ensure that both residuals vanish throughout smooth evolution when they vanish on the initial slice. Nonzero numerical residuals therefore measure departures from the constraint surface introduced by the discretization.

To quantify the numerical violation of the constraints, we evaluate their maximum absolute residuals over the observational interval and the entire evolution time,
\begin{align}
	&\|\mathcal E\|_\infty
	=\max_{\substack{0\leq t\leq 3\delta\ell\\
			|R-R_p|\leq L_{\mathrm{obs}}}}
	|\mathcal E(t,R)|,
	\nonumber\\
	&\|\mathcal E_{\mathrm{rec}}\|_\infty
	=\max_{\substack{0\leq t\leq 3\delta\ell\\
			|R-R_p|\leq L_{\mathrm{obs}}}}
	|\mathcal E_{\mathrm{rec}}(t,R)|.
	\label{eq:SM-constraint-max-norm}
\end{align}
The maxima are evaluated over all recorded time levels and radial grid points within the observational interval.

A third diagnostic follows from the integrated null focusing identity
\eqref{eq:SM-focus-flux-budget}. Along the ingoing null ray launched at
$R_p$, we independently integrate Eq.~\eqref{eq:SM-shell-ray-evolution}
with the initial conditions \eqref{eq:SM-shell-ray-initial-data}.
The accumulated flux is thus obtained directly from the outgoing radiation
density and the gravitational response, rather than reconstructed from the evolved value of $W$.

The corresponding normalized discrepancy is defined as
\begin{align}
	\varepsilon_{\mathrm{flux}}(t)
	=\left|
	\frac{I_-(t)W(t,R_\gamma(t))
		+\mathcal J(t)}{W_0(R_p)}
	-1
	\right|.
	\label{eq:SM-validation-flux-error}
\end{align}
This quantity measures the deviation from the exact relation between the
accumulated focusing flux and the affine radial velocity of the monitored ray.
Unlike the two constraint residuals, it is evaluated along a single null trajectory rather than over the entire observational interval. Table~\ref{tab:SM-validation-diagnostics} shows an approximately fourfold reduction of all three errors when the radial spacing is halved, consistently with second order spatial accuracy.

\begin{table*}[t]
	\begin{ruledtabular}
		\begin{tabular}{ccccc}
			$\delta$
			& $n_R$
			& $\|\mathcal E\|_\infty$
			& $\|\mathcal E_{\mathrm{rec}}\|_\infty$
			& $\max\varepsilon_{\mathrm{flux}}$
			\\ \hline
			$0.01$
			& $801$
			& $2.06\times10^{-4}$
			& $5.37\times10^{-10}$
			& $6.92\times10^{-5}$
			\\
			& $1601$
			& $5.14\times10^{-5}$
			& $1.34\times10^{-10}$
			& $1.74\times10^{-5}$
			\\[2pt]
			$0.04$
			& $801$
			& $2.84\times10^{-4}$
			& $1.00\times10^{-8}$
			& $1.86\times10^{-5}$
			\\
			& $1601$
			& $7.11\times10^{-5}$
			& $2.51\times10^{-9}$
			& $4.61\times10^{-6}$
		\end{tabular}
	\end{ruledtabular}
	\caption{
		\textbf{Numerical convergence of the constraint
			and focusing residuals for the positive energy
			radiation shell.}
		For each value of $\delta$, the calculations are
		performed with $801$ and $1601$ radial grid points
		on the computational domains specified in
		Eq.~\eqref{eq:SM-shell-domain-widths}.
		The quantities $\|\mathcal E\|_\infty$ and
		$\|\mathcal E_{\mathrm{rec}}\|_\infty$ denote the
		maximum absolute values of the radial constraint
		and geometrical reconstruction residuals,
		respectively, evaluated over all radial grid
		points within the observational interval.
		The normalized focusing discrepancy
		$\varepsilon_{\mathrm{flux}}$, defined in
		Eq.~\eqref{eq:SM-validation-flux-error},
		is evaluated along the ingoing null ray launched
		from the initial compactness maximum $R_p$.
		All maxima are taken over the evolution interval
		$0\leq t\leq3\delta\ell$.
		The calculations use units $G=\ell=1$.
	}
	\label{tab:SM-validation-diagnostics}
\end{table*}

On the finer grids, the geometrical reconstruction residual satisfies
\begin{align}
	\|\mathcal E_{\mathrm{rec}}\|_\infty
	<2.6\times10^{-9},
	\label{eq:SM-validation-reconstruction-bound}
\end{align}
while the maximum normalized discrepancy along the monitored ingoing rays satisfies
\begin{align}
	\max_{0\leq t\leq3\delta\ell}
	\varepsilon_{\mathrm{flux}}(t)
	<1.8\times10^{-5}
	\label{eq:SM-validation-flux-bound}
\end{align}
for both values of $\delta$. The flux excesses above the reversal threshold in Table~\ref{tab:SM-shell-results} exceed the measured focusing errors by several orders of magnitude.

Furthermore, throughout the monitored ingoing trajectories, we find
\begin{align}
	-0.149
	<\tilde f'(H_0)
	<-0.144.
	\label{eq:SM-validation-slope-range}
\end{align}
The gravitational response therefore remains strictly negative along both
rays, so the reversal occurs entirely within the decreasing branch of the reconstruction function. In conjunction with the nonnegative outgoing radiation
density, this confirms that the reversal is generated by the defocusing mechanism derived in Sec.~\ref{sec:SM-focusing}.

\subsection{Regularity of the characteristic maps}

We launch $1001$ trajectories per family at equally spaced initial radii across the observational interval. The ingoing, outgoing, and normal velocities are
\begin{align}
	\frac{dR_{\mathrm{in}}}{dt}=-U-\Xi,\quad 
	\frac{dR_{\mathrm{out}}}{dt}=-U+\Xi,\quad 
	\frac{dR_n}{dt}=-U.
	\label{eq:SM-validation-trajectories}
\end{align}
We integrate the characteristic equations using a predictor--corrector method that is second order in time. At each integration step, the radial velocities of the trajectories are evaluated by linearly interpolating the evolved fields $U$ and $\Xi$ between neighboring radial grid points.

For each family, we estimate the characteristic Jacobian by the normalized separation of neighboring trajectories,
\begin{align}
	\mathcal A_{s,i}^{\mathrm{num}}(t)
	=\frac{
		R_s(t,\alpha_{i+1})-R_s(t,\alpha_i)
	}{
		\alpha_{i+1}-\alpha_i
	},
	\label{eq:SM-validation-Jacobian}
\end{align}
where $s\in\{\mathrm{in},\mathrm{out},n\}$. In the limit of vanishing initial separation, this quantity approaches the corresponding continuum Jacobian $\mathcal A_s$ defined in Eqs.~\eqref{eq:SM-focus-Jacobian} and \eqref{eq:SM-focus-normal-Jacobian}. All three numerical Jacobians are initially equal to unity.

For each family, we record the minimum normalized separation over all neighboring trajectories and all sampled time levels,
\begin{align}
	\mathcal A_s^{\min}
	=\min_{\substack{
			0\leq t\leq3\delta\ell\\
			1\leq i\leq1000
	}}
	\mathcal A_{s,i}^{\mathrm{num}}(t).
	\label{eq:SM-validation-minimum-separation}
\end{align}
A value approaching zero would indicate compression of the corresponding characteristic map toward degeneracy. For either null family, this would signal a potential breakdown of the canonical matter transport in the areal chart, as follows from the current invariant \eqref{eq:SM-focus-current-invariant}.
For the normal family, it would indicate a degeneration of the normal shell map.

\begin{table}[t]
	\begin{ruledtabular}
		\begin{tabular}{cccc}
			$\delta$
			& $\mathcal A_{\mathrm{in}}^{\min}$
			& $\mathcal A_{\mathrm{out}}^{\min}$
			& $\mathcal A_n^{\min}$
			\\ \hline
			$0.01$ & $0.9812$ & $0.9727$ & $0.99999$\\
			$0.04$ & $0.9471$ & $0.8919$ & $0.99988$\\
		\end{tabular}
	\end{ruledtabular}
	\caption{
		\textbf{Characteristic separation during
			the positive energy transition.}
		Minimum normalized separations
		$\mathcal A_s^{\min}$, defined in
		Eq.~\eqref{eq:SM-validation-minimum-separation},
		for the ingoing, outgoing, and normal
		characteristic families.
		The calculations use $1601$ radial grid
		points and $1001$ trajectories per family,
		launched from equally spaced radii across
		the observational interval specified in
		Eq.~\eqref{eq:SM-shell-domain-widths}.
		The minima are evaluated throughout
		$0\leq t\leq3\delta\ell$.
	}
	\label{tab:SM-validation-characteristics}
\end{table}

All trajectories remain within the computational domain. Table~\ref{tab:SM-validation-characteristics} gives strictly positive minimum separations, with the strongest compression in the outgoing family. The normal separation stays close to unity. It is important to distinguish a degeneration of these characteristic maps from the formation or disappearance of a marginal sphere pair. At the formation event $(t_W,R_W)$, the conditions \eqref{eq:SM-shell-antitrapped-fold} give $W=\partial_RW=0$. For a nondegenerate fold, satisfying
\begin{align}
	\partial_tW\big|_{(t_W,R_W)}<0,\quad 
	\partial_R^2W\big|_{(t_W,R_W)}>0,
	\label{eq:SM-validation-fold-conditions}
\end{align}
the local Taylor expansion of $W$ is
\begin{align}
	&W(t,R)=
	\left.\partial_tW\right|_{(t_W,R_W)}
	(t-t_W)
	\nonumber\\
	&+\frac12
	\left.\partial_R^2W\right|_{(t_W,R_W)}
	(R-R_W)^2
	\nonumber\\
	&+O\left(
	(t-t_W)^2,
	(t-t_W)(R-R_W),
	(R-R_W)^3
	\right).
	\label{eq:SM-validation-fold-expansion}
\end{align}
Setting $W=0$ and solving locally for the two marginal branches gives
\begin{align}
	R-R_W
	=\pm\sqrt{
		-\left.
		\frac{2\partial_tW}{\partial_R^2W}
		\right|_{(t_W,R_W)}
		(t-t_W)
	}
	+O(t-t_W).
	\label{eq:SM-validation-fold-scaling}
\end{align}
The corresponding marginal sphere curves therefore satisfy
\begin{align}
	\frac{dR}{dt}\propto
	\pm(t-t_W)^{-1/2}
\end{align}
as $t\to t_W^+$.
Their coordinate slopes can consequently diverge at the formation event even when $U$, $\Xi$, $M$, and the canonical matter variables remain smooth.

This behavior reflects the local geometry of the zero set of $W$, rather than a
divergence of the physical characteristic velocities. Indeed, the latter are given by
Eq.~\eqref{eq:SM-validation-trajectories} and remain finite whenever $U$ and $\Xi$ remain finite. An analogous argument applies to the disappearance of the trapped marginal pair at $(t_B,R_B)$. Neither marginal pair event should therefore be identified with a shell-crossing singularity or a degeneration of a null characteristic map. The sampled characteristic maps remain regular over the reported domains and times. Related polymerized collapse models can develop shell crossings \cite{FHW:24,FGR:26}, so these local measurements leave the later evolution open.

\subsection{Independent near marginal initial data}

We next prescribe the initial geometry on finite radial intervals and obtain the canonical currents from the radial constraint. These data provide an independent test of the shell construction. On the interval $|R-R_c|\leq L$, we introduce
\begin{align}
	&p(R)=\exp\left[-\frac{9(R-R_c)^2}{L^2}\right],
	\nonumber\\
	&U_0(R)
	=\delta\left[\frac12+p(R)\right],
	\nonumber\\
	&\Xi_0(R)
	=\delta\left[1+C(1-p(R))\right],
	\label{eq:SM-validation-annular-data}
\end{align}
with $\delta=0.01$. For the Hayward and AdS core reconstructions, we choose, respectively,
\begin{align}
	&(R_c,L,C)_{\mathrm{H}}
	=(1.4\ell,0.15\ell,8),
	\nonumber\\
	&(R_c,L,C)_{\mathrm{AdS}}
	=(3.2\ell,0.20\ell,15).
	\label{eq:SM-validation-AdS-parameters}
\end{align}
Both configurations are initially contracting and have identical central values
\begin{align}
	U_0(R_c)=\frac32\delta,
	\qquad
	\Xi_0(R_c)=\delta.
\end{align}
Consequently,
\begin{align}
	B_0(R_c)=\frac{\delta}{2},
	\qquad
	W_0(R_c)=\frac{5\delta}{2},
	\label{eq:SM-validation-central-expansions}
\end{align}
which coincide with the corresponding values at the compactness maximum of the uniform shell in Eq.~\eqref{eq:SM-shell-initial-expansions}.

The initial trapping structure follows directly from Eq.~\eqref{eq:SM-validation-annular-data}, which gives
\begin{align}
	B_0(R)
	&=\delta\left[
	(1+C)p(R)-C-\frac12
	\right],
	\nonumber\\
	W_0(R)
	&=\delta\left[
	C+\frac32+(1-C)p(R)
	\right].
	\label{eq:SM-validation-annular-BW}
\end{align}
For both choices of $C$, one has $W_0>0$ throughout the radial interval, while $B_0$ vanishes at
\begin{align}
	R_{\mathrm{in},0}
	&=R_c-\frac{L}{3}
	\sqrt{\ln\left(\frac{C+1}{C+1/2}\right)},
	\nonumber\\
	R_{\mathrm{out},0}
	&=R_c+\frac{L}{3}
	\sqrt{\ln\left(\frac{C+1}{C+1/2}\right)}.
	\label{eq:SM-validation-annular-roots}
\end{align}
The region between the two marginal spheres is initially trapped,
while the rest of the radial interval is untrapped.

The mass profile is determined by inverting the geometrical reconstruction identity \eqref{eq:SM-geometric-reconstruction}. Writing
\begin{align}
	Y_0(R)
	=\frac{1+U_0^2-\Xi_0^2}{R^2},
\end{align}
we require
\begin{align}
	\tilde f(H_{0,0})=Y_0,
	\qquad
	H_{0,0}(R)\equiv H_0(0,R).
	\label{eq:SM-validation-initial-inversion}
\end{align}
For the Hayward reconstruction \eqref{eq:SM-Hayward-reconstruction}, this gives
\begin{align}
	H_{0,0}
	=\frac{Y_0}{1-\ell^2Y_0}.
	\label{eq:SM-validation-Hayward-inversion}
\end{align}
For the AdS core reconstruction \eqref{eq:SM-AdS-reconstruction}, introducing
$y_0=\ell^2Y_0$, the corresponding equation is
\begin{align}
	(1+y_0)d_0^2
	+(2y_0-1)d_0+y_0=0.
\end{align}
We select the larger root,
\begin{align}
	d_0
	=\frac{1-2y_0+\sqrt{1-8y_0}}
	{2(1+y_0)},
	\qquad
	H_{0,0}=\frac{d_0}{\ell^2},
	\label{eq:SM-validation-AdS-inversion}
\end{align}
which lies on the decreasing reconstruction branch for $0<y_0<1/8$. The initial mass is then obtained from $M_0=R^3H_{0,0}$.

We prescribe the initial ratio of the two canonical currents through
\begin{align}
	j_{\mathrm{out},0}
	=-qj_{\mathrm{in},0},
	\qquad q>0.
	\label{eq:SM-validation-q}
\end{align}
Substituting this relation into the radial mass constraint \eqref{eq:SM-radial-mass-constraint} yields
\begin{align}
	j_{\mathrm{in},0}
	=\frac{\partial_RM_0}
	{2GR\Xi_0
		\left[(1-q)U_0+(1+q)\Xi_0\right]}.
	\label{eq:SM-validation-current-mass}
\end{align}
Equivalently, using the differentiated reconstruction identity
\eqref{eq:SM-focus-radial-identity}, we obtain
\begin{align}
	j_{\mathrm{in},0}
	=\frac{
		V_0+U_0\partial_RU_0
		-\Xi_0\partial_R\Xi_0
	}{
		G\tilde f'(H_{0,0})\Xi_0
		\left[(1-q)U_0+(1+q)\Xi_0\right]
	},
	\label{eq:SM-validation-fitted-current}
\end{align}
where $V_0(R)=V(0,R)$. This construction is restricted to regular portions of the selected reconstruction branch on which the denominators are nonzero.

For the comparison between the Hayward and AdS core reconstructions, we first take $q=1$, so that the radial momentum densities of the two streams cancel on the initial slice. The initial currents then reduce to
\begin{align}
	j_{\mathrm{in},0}
	=-j_{\mathrm{out},0}
	=\frac{
		V_0+U_0\partial_RU_0
		-\Xi_0\partial_R\Xi_0
	}{
		2G\tilde f'(H_{0,0})\Xi_0^2
	}.
	\label{eq:SM-validation-balanced-current}
\end{align}
In particular, at $R=R_c$, the radial derivatives of $U_0$ and $\Xi_0$ vanish,
giving
\begin{align}
	j_{\mathrm{in},0}(R_c)
	=\frac{V_0(R_c)}
	{2G\delta^2\tilde f'(H_{0,0}(R_c))}.
	\label{eq:SM-validation-central-current}
\end{align}

For the selected Hayward data, the reconstructed currents satisfy $j_{\mathrm{in},0}<0$ and $j_{\mathrm{out},0}>0$, corresponding to negative energy densities for both streams. For the AdS core data, their signs are reversed, and both streams carry positive energy. Thus, despite the identical central initial values of $B$ and $W$, the two configurations realize the defocusing mechanism through different combinations of matter energy signs and reconstruction slopes.

Using the canonical amplitude representation
\eqref{eq:SM-amplitude-parametrization},
the initial amplitudes are specified by
\begin{align}
	a_{s,0}(R)=\sqrt{R|j_{s,0}(R)|}.
	\label{eq:SM-validation-annular-amplitudes}
\end{align}
We take $\epsilon_{\mathrm{in}}
=\epsilon_{\mathrm{out}}=-1$ for the Hayward
configuration and $\epsilon_{\mathrm{in}}
=\epsilon_{\mathrm{out}}=+1$ for the AdS core
configuration.

For these numerical evolutions, we introduce the rescaled geometric variables
\begin{align}
	\widehat U=\frac{U}{\delta},
	\qquad
	\widehat\Xi=\frac{\Xi}{\delta},
\end{align}
and evolve them together with the rescaled canonical amplitudes $\delta a_s$. Unlike the compact shell evolution, the mass variable is eliminated algebraically
through the reconstruction identity on the selected simple branch. The reconstruction formulas \eqref{eq:SM-validation-Hayward-inversion}
and \eqref{eq:SM-validation-AdS-inversion} are accordingly evaluated using the
instantaneous geometric fields. The radial mass constraint is imposed on the initial slice and subsequently monitored as a numerical diagnostic. We employ the spatial discretization and fourth-order Runge--Kutta integration described in Sec.~\ref{sec:SM-shell}, using the rescaled-time step rule $\Delta\tau\le\min(0.01,\,0.18\Delta R/(10\delta^2))$ ($\tau=t/\delta$) up to $\tau_{\mathrm{end}}/\ell\simeq 10.5538$ ($t_{\mathrm{end}}\simeq 0.10554\ell$, Hayward) and $\tau_{\mathrm{end}}/\ell\simeq 2.3981$ ($t_{\mathrm{end}}\simeq 0.02398\ell$, AdS).

\begin{figure*}[!t]
	\centering
	\includegraphics[width=0.94\textwidth]
	{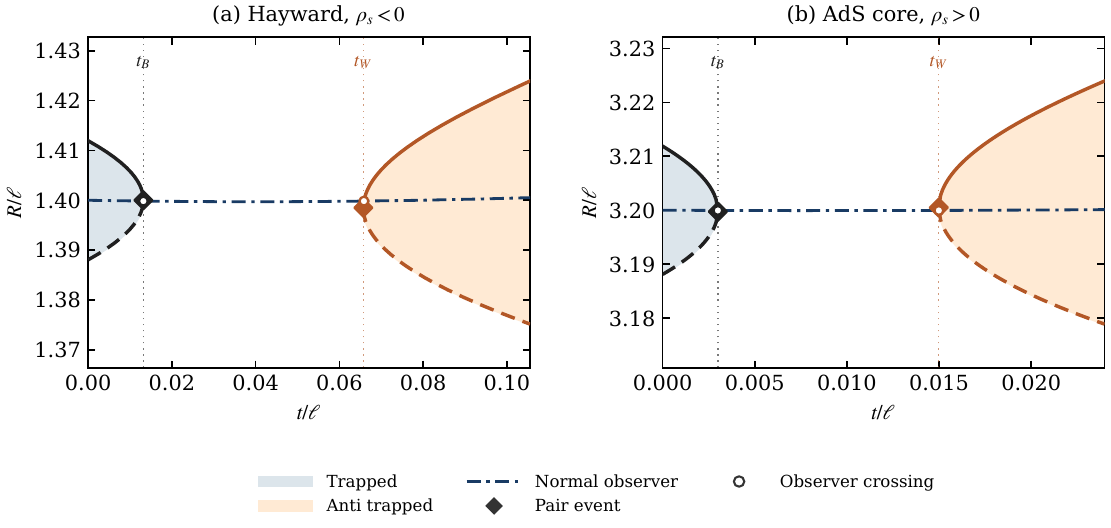}
	\caption{
		\textbf{Independent local transitions with equal initial central expansions.}
		(a) Hayward reconstruction with negative energy in both streams. (b) AdS core reconstruction with positive energy in both streams. Initial data follow Eqs.~\eqref{eq:SM-validation-annular-data} and \eqref{eq:SM-validation-AdS-parameters}, with $q=1$. Black and orange curves delimit trapped and antitrapped regions. The larger radius in each pair is solid and the smaller radius is dashed. Filled diamonds identify pair disappearance and formation. The blue normal trajectory starts at $R_c$, and open circles mark its crossings of the marginal curves. The panels use different radius and time scales.
	}
	\label{fig:SM-robust-folds}
\end{figure*}

Each canonical stream evolves independently from the initially balanced data. Figure~\ref{fig:SM-robust-folds} shows the evolution of the marginal spheres and the normal trajectory launched from $R_c$. In both configurations, the trapped marginal pair disappears before the antitrapped pair forms. The same normal trajectory subsequently passes through the trapped, untrapped, and antitrapped regions.

The reversal of ingoing light is examined independently by integrating the focusing flux along the ingoing null ray launched from $R_c$, following the procedure described in Sec.~\ref{sec:SM-shell}. Both examples satisfy
\begin{align}
	\tilde f'(H_0)\rho_{\mathrm{out}}<0
\end{align}
along the defocusing portion of the monitored ray, through negative outgoing
energy in the Hayward case and a negative reconstruction derivative in the AdS core case.

\begin{table}[t]
	\begin{ruledtabular}
		\begin{tabular}{lccc}
			Reconstruction
			& $t_B/\ell$
			& $t_W/\ell$
			& $\mathcal J/W_0$\\ \hline
			Hayward
			& $0.01319$
			& $0.06572$
			& $1.610$\\
			AdS core
			& $0.00300$
			& $0.01498$
			& $1.599$
		\end{tabular}
	\end{ruledtabular}
	\caption{
		\textbf{Independent evolutions close to marginal trapping.}
		The times $t_B$ and $t_W$ denote
		the disappearance of the trapped
		marginal pair and the formation
		of the antitrapped pair, respectively.
		The last column gives the accumulated
		focusing flux, normalized by the
		initial inward velocity
		$W_0(R_c)=5\delta/2$, along the
		ingoing ray launched at $R_c$,
		evaluated at the end of the
		corresponding evolution.
	}
	\label{tab:SM-validation-annular-results}
\end{table}

In both examples in Table~\ref{tab:SM-validation-annular-results}, the accumulated flux exceeds the reversal threshold for the monitored ingoing ray. The marginal pair event times change by less than $2\times10^{-7}\ell$ when the radial resolution is increased from $801$ to $1601$ grid points. A further calculation using $1921$ points increases the computational half width by $20\%$ at fixed finer grid spacing, while retaining the original observational
interval. The final normalized focusing fluxes change by less than $6\times10^{-6}$ across these three calculations.

We additionally monitor the radial mass constraint on the central half of the
original computational radial interval and the characteristic separations over trajectories
launched within $|R-R_c|\leq0.9L$.
\begin{table*}[t]
	\begin{ruledtabular}
		\begin{tabular}{lccccc}
			Reconstruction
			& $\|\mathcal E\|_{\infty,801}$
			& $\|\mathcal E\|_{\infty,1601}$
			& $\mathcal A_{\mathrm{in}}^{\min}$
			& $\mathcal A_{\mathrm{out}}^{\min}$
			& $\mathcal A_n^{\min}$\\ \hline
			Hayward
			& $6.61\times10^{-5}$
			& $1.65\times10^{-5}$
			& $0.883$
			& $0.849$
			& $0.970$\\
			AdS core
			& $3.65\times10^{-4}$
			& $9.12\times10^{-5}$
			& $0.959$
			& $0.953$
			& $0.998$
		\end{tabular}
	\end{ruledtabular}
	\caption{
		\textbf{Numerical diagnostics for the independent
			evolutions close to marginal trapping.}
		The radial constraint residuals are maximized
		over the central half of the original
		computational interval.
		The minimum characteristic separations are
		defined as in
		Eq.~\eqref{eq:SM-validation-minimum-separation}
		and evaluated using $1001$ trajectories per
		family on radial grids with $1601$ points.
		The trajectories are launched from equally
		spaced radii within $|R-R_c|\leq0.9L$.
		The calculations use $G=\ell=1$.
	}
	\label{tab:SM-validation-annular-diagnostics}
\end{table*}

As shown in Table~\ref{tab:SM-validation-annular-diagnostics}, halving the radial grid spacing reduces the radial constraint residual by approximately a factor of four in both examples, consistently with the spatial discretization.
The largest measured radial gradients of $U$, $\Xi$, $j_{\mathrm{in}}$, and
$j_{\mathrm{out}}$ change by less than $0.1\%$ under the same refinement. The minimum characteristic separations remain strictly positive for all three
families in both configurations. Together with the convergent constraint residuals and the stability of the marginal pair event times, these results provide no numerical indication of characteristic degeneration during the monitored transitions. The independent AdS core data also produce a transition with positive energy. For the Hayward reconstruction, a local transition is also obtained with negative energy radiation by evolving the coupled gravitational and canonical matter equations, rather than prescribing the geometry.

\subsection{Unequal streams and displaced geometric extrema}

We allow unequal initial radiation densities and displace the extrema of $U_0$ and $\Xi_0$. The reconstruction function remains the AdS core form in Eq.~\eqref{eq:SM-AdS-reconstruction}. On the radial interval $|R-R_c|\leq L$, with $R_c=3.2\ell$ and $L=0.2\ell$, we introduce the dimensionless coordinate $z=(R-R_c)/L$ and the smooth compactly supported function
\begin{align}
	b_c(z)=
	\begin{cases}
		\displaystyle
		\exp\left(1-\frac{1}{1-z^2}\right),
		& |z|<1,\\[5pt]
		0, & |z|\geq1.
	\end{cases}
	\label{eq:SM-validation-bump}
\end{align}
The initial geometric profiles are prescribed as
\begin{align}
	\frac{U_0}{\delta}
	&=0.42+
	1.14\,b_c\left(
	\frac{z-0.13}{0.59}
	\right),
	\nonumber\\
	\frac{\Xi_0}{\delta}
	&=1+3.3\left[
	1-b_c\left(
	\frac{z+0.06}{0.72}
	\right)
	\right],
	\label{eq:SM-validation-displaced-data}
\end{align}
with $\delta=0.01$. The maximum of $U_0$ and the minimum of $\Xi_0$ are located at
\begin{align}
	R_{U,\max}=3.226\ell,\quad
	R_{\Xi,\min}=3.188\ell,
	\label{eq:SM-validation-displaced-extrema}
\end{align}
respectively. Thus, the two geometric extrema are separated by $0.038\ell$ on the initial slice.

The initial geometry is everywhere contracting and satisfies $\Xi_0>0$. At the maximum of $U_0$, one has
\begin{align}
	U_0=1.56\delta,
	\qquad
	\Xi_0\simeq1.238\delta,
\end{align}
so that $B_0>0$ and $W_0>0$. At both boundaries of the observational interval $|R-R_c|\leq0.9L$, the bump functions vanish, giving
\begin{align}
	B_0=-3.88\delta,
	\qquad
	W_0=4.72\delta.
\end{align}
The initial trapped region is therefore bounded by untrapped spheres within the observational interval.

The mass profile is reconstructed using the decreasing branch
\eqref{eq:SM-validation-AdS-inversion}, and the initial currents are determined by
Eq.~\eqref{eq:SM-validation-fitted-current}. We consider two choices of the current ratio,
\begin{align}
	q=0.70,\qquad q=1.30.
	\label{eq:SM-validation-unequal-q}
\end{align}
For both choices, the reconstructed currents satisfy $j_{\mathrm{in},0}>0$ and $j_{\mathrm{out},0}<0$ throughout the observational interval. Using Eq.~\eqref{eq:SM-energy-current}, the initial current ratio therefore yields
\begin{align}
	\rho_{\mathrm{out},0}
	=q\rho_{\mathrm{in},0}.
	\label{eq:SM-validation-unequal-densities}
\end{align}
Both streams thus carry positive energy, but their initial energy densities differ.

The radial momentum density measured in the normal frame is
\begin{align}
	-T_{\mu\nu}^{(\mathrm{nd})}n^\mu e^\nu
	\big|_{t=0}=\rho_{\mathrm{out},0}
	-\rho_{\mathrm{in},0}=(q-1)\rho_{\mathrm{in},0}.
	\label{eq:SM-validation-radial-momentum}
\end{align}
The two choices of $q$ therefore correspond to opposite signs of the initial radial
energy flux. Moreover, Eq.~\eqref{eq:SM-Xi-evolution} gives
\begin{align}
	D_t\Xi\big|_{t=0}
	={}&-G\Xi_0^2\tilde f'(H_{0,0})
	(1-q)j_{\mathrm{in},0}.
	\label{eq:SM-validation-unequal-Xi}
\end{align}
Unlike the initially balanced configurations, these data have a nonvanishing initial
normal derivative of $\Xi$.

The canonical initial amplitudes are obtained from Eq.~\eqref{eq:SM-validation-annular-amplitudes}, with $\epsilon_s=+1$ for both streams. Their initial ratio is
\begin{align}
	a_{\mathrm{out},0}
	=\sqrt{q}\,a_{\mathrm{in},0}.
	\label{eq:SM-validation-displaced-amplitudes}
\end{align}
The amplitudes subsequently evolve independently according to Eq.~\eqref{eq:SM-amplitude-evolution}. Neither their initial ratio nor the initial
relative displacement of the geometric extrema is imposed during the evolution.

\begin{table}[t]
	\begin{ruledtabular}
		\begin{tabular}{cccc}
			$q$
			& $t_B/\ell$
			& $t_W/\ell$
			& $\mathcal J/W_0$\\ \hline
			$0.70$
			& $0.00293$
			& $0.01471$
			& $1.698$\\
			$1.30$
			& $0.00283$
			& $0.01311$
			& $1.482$
		\end{tabular}
	\end{ruledtabular}
	\caption{
		\textbf{AdS core transitions with unequal
			radiation streams and displaced initial
			geometric extrema.}
		The parameter $q$ specifies the initial
		energy density ratio through
		Eq.~\eqref{eq:SM-validation-unequal-densities}.
		The times $t_B$ and $t_W$ denote,
		respectively, the disappearance of the
		initial trapped marginal pair and the
		first interior formation of an antitrapped
		marginal pair.
		The final column gives the accumulated
		focusing flux along the ingoing ray
		launched from $R_c$, normalized by its
		initial inward velocity and evaluated
		at the end of the corresponding evolution.
		The results are obtained with $1601$
		radial grid points.
	}
	\label{tab:SM-validation-unequal-streams}
\end{table}

The results are summarized in Table~\ref{tab:SM-validation-unequal-streams}. For $q=0.70$, the trapped marginal pair disappears at
\begin{align}
	(t_B,R_B)
	\simeq(0.00293\ell,3.200\ell),
	\label{eq:SM-validation-displaced-B-event}
\end{align}
whereas the antitrapped marginal pair forms at
\begin{align}
	(t_W,R_W)
	\simeq(0.01471\ell,3.134\ell).
	\label{eq:SM-validation-displaced-W-event}
\end{align}
The two events therefore occur at distinct areal radii, separated by
\begin{align}
	|R_B-R_W|\simeq0.066\ell.
\end{align}
This separation is well resolved on the finer radial grid, for which $\Delta R=2.5\times10^{-4}\ell$.

For $q=1.30$, the disappearance of the trapped marginal pair and the first interior
formation of the antitrapped pair again occur in succession. At the later time $t\simeq0.02389\ell$, an additional root of $W=0$ enters the observational interval through its outer boundary at $R=3.38\ell$. This boundary entry is distinct from the earlier formation of the interior marginal pair and is not counted as a second interior formation event.

For both current ratios, the independently integrated focusing flux exceeds the reversal threshold \eqref{eq:SM-focus-threshold}. Thus, the formation of antitrapped spheres is accompanied by reversal of the affine radial velocity of the monitored ingoing null geodesic. Furthermore, the minimum normalized
characteristic separations defined in Eq.~\eqref{eq:SM-validation-minimum-separation}, with the time range taken over the corresponding numerical evolution, satisfy
\begin{align}
	\min_{s\in\{\mathrm{in},\mathrm{out},n\}}
	\mathcal A_s^{\min}>0.988
	\label{eq:SM-validation-unequal-spacing}
\end{align}
in both configurations. No characteristic crossing is therefore resolved during these local transitions. The transition persists for both signs of the initial radial energy flux and with separated geometric extrema. This demonstrates robustness for the specified variations of the initial data. Section~\ref{sec:SM-causal-structure} examines the placement of these local transitions relative to the original exterior.

\subsection{Finite positive parameters and Hamiltonian domain}
\label{sec:SM-near-limit-validation}
We repeat the shell evolution for $\delta=0.005,0.0025,0.001$ using the same equations, discretization, and event detection, with the shrinking domains stated in Table~\ref{tab:SM-near-limit-results}. Each calculation is performed with $801$ and $1601$ points, followed by a $1921$ point calculation on a domain enlarged by $20\%$ at fixed finer spacing. All three cases reproduce the root sequence \eqref{eq:SM-shell-root-sequence}, retain positive radiation densities, and satisfy the characteristic propagation bound \eqref{eq:SM-shell-boundary-buffer}. The $1601$ point values are listed in the table.

At $\delta=0.001$, the excess compactness is $1.25\times10^{-6}$, and the measured ratios are $t_B/(\delta\ell)=0.37499881$ and $t_W/(\delta\ell)=1.87499409$. They approach the initial estimates in Eq.~\eqref{eq:SM-near-marginal-time-estimates}. The finite parameter data establish the transition progressively closer to a double marginal sphere at fixed curvature. The degenerate endpoint lies outside the chart used for these evolutions.

We also evaluate both inequalities defining the real Hamiltonian domain throughout the AdS local evolutions. 

Equation~\eqref{eq:SM-AdS-branch-condition}
implies that the Hamiltonian margin remains strictly
positive at $d=1/3$, the maximum of $\tilde f$,
whenever $U\neq0$. The two roots coalesce only
at $(d,U)=(1/3,0)$, where the smooth Hamiltonian
construction does not establish a continuation. Table~\ref{tab:SM-branch-margins} gives the minimum sampled margins over the full reported time intervals and observational regions. Both remain strictly positive in every reported run; the smallest value of $1+8r_1$ is approximately $2.7998\times10^{-4}$ for the $\delta=0.04$ shell. This provides a direct numerical check of canonical admissibility in the stated spherical evolutions. Perturbative stability of a general four dimensional completion requires a separate calculation.

\begin{table*}[t]
	\begin{ruledtabular}
		\begin{tabular}{ccccccc}
			$\delta$ & $\mathcal C_p-1$ & $t_B/\ell$ & $t_W/\ell$ & $\mathcal J/W_0$ & $|\Delta t_B|/\ell$ & $|\Delta t_W|/\ell$\\ \hline
			$0.005$ & $3.125\times10^{-5}$ & $0.00187503269$ & $0.00937337473$ & $1.59961848$ & $1.44\times10^{-7}$ & $1.83\times10^{-10}$\\
			$0.0025$ & $7.8125\times10^{-6}$ & $0.00093748608$ & $0.00468729677$ & $1.59990459$ & $4.67\times10^{-9}$ & $5.18\times10^{-8}$\\
			$0.001$ & $1.25\times10^{-6}$ & $0.00037499881$ & $0.00187499409$ & $1.59998473$ & $8.77\times10^{-14}$ & $4.35\times10^{-13}$\\
		\end{tabular}
	\end{ruledtabular}
	\caption{
		\textbf{Radiation shell evolutions approaching
			marginal trapping.}
		The calculations use $1601$ radial grid points,
		computational half width $10\delta\ell$,
		observational half width $7\delta\ell$,
		and final time $t_{\mathrm{end}}=3\delta\ell$.
		The event times are determined using the same
		procedure as in Table~\ref{tab:SM-shell-results}.
		The flux ratio is evaluated at $t_{\mathrm{end}}$
		along the ingoing null ray launched at $R_p$.
		The last two columns quantify the resolution
		dependence, with
		$\Delta t_i=t_i^{(1601)}-t_i^{(801)}$
		for $i\in\{B,W\}$.
		Additional digits are retained for reproducibility.
	}
	\label{tab:SM-near-limit-results}
\end{table*}

\begin{table*}[t]
	\begin{ruledtabular}
\begin{tabular}{lccc}
	Configuration & $t_{\mathrm{end}}/\ell$
	& $\min(1+8r_1)$ & $\min(1-r_1)$\\ \hline
	Shell, $\delta=0.10$   & $0.192$  & $0.00636772$ & $1.08643576$\\
	Shell, $\delta=0.04$   & $0.120$  & $0.00027998$ & $1.08989235$\\
	Shell, $\delta=0.01$   & $0.030$  & $0.03142965$ & $1.09976211$\\
	Shell, $\delta=0.005$  & $0.015$  & $0.09070880$ & $1.10848720$\\
	Shell, $\delta=0.0025$ & $0.0075$ & $0.10081937$ & $1.10980636$\\
	Shell, $\delta=0.001$  & $0.003$  & $0.10697500$ & $1.11059118$\\
	Independent, $q=1.00$ & $0.02398101$ & $0.14527191$ & $1.08529351$\\
	Independent, $q=0.70$ & $0.02398101$ & $0.12446735$ & $1.08733542$\\
	Independent, $q=1.30$ & $0.02398101$ & $0.12431476$ & $1.08737010$\\
\end{tabular}
	\end{ruledtabular}
\caption{
	\textbf{Numerical verification of the AdS core
		Hamiltonian domain.}
	The minimum values of the two quantities in
	Eq.~\eqref{eq:SM-AdS-domain-conditions} are evaluated
	over all recorded times and radial grid points
	within each observational interval, using $1601$
	radial grid points.
	The intervals for $\delta=0.10$ are specified in
	Sec.~\ref{sec:SM-larger-quadratic}, those for $\delta=0.04$ and $0.01$ in
	Eq.~\eqref{eq:SM-shell-domain-widths}, and those
	for smaller $\delta$ in
	Table~\ref{tab:SM-near-limit-results}.
	For the three independent AdS core configurations,
	we use $|R-R_c|\leq0.9L$ over the full evolution.
	The positive values in the last two columns confirm
	that all sampled solutions remain within the smooth
	Hamiltonian domain.
}
	\label{tab:SM-branch-margins}
\end{table*}

\subsection{Larger-amplitude nonlinear check and quadratic reconstruction}\label{sec:SM-larger-quadratic}

We perform two additional numerical evolutions to
determine whether the transition persists beyond
the small $\delta$ regime and for a different
reconstruction function.
Both configurations use $\delta=0.10$, corresponding
to initial excess compactness
$\mathcal C_p-1=0.0125$.

For the AdS core reconstruction
\eqref{eq:SM-AdS-reconstruction}, we evolve the
balanced uniform layer using
$L_{\mathrm{comp}}=0.47\ell$,
$L_{\mathrm{obs}}=0.30\ell$, and
$t_{\mathrm{end}}=0.192\ell$.
At the finest resolution, the transition times are
\begin{align}
	t_B&=0.03775400\ell,\nonumber\\
	t_W&=0.17630441\ell,\nonumber\\
	t_{\mathcal J}&=0.18861221\ell.
\end{align}
The formation of the antitrapped region occurs
$5.39\%$ earlier than predicted by the finite
$\delta$ linear estimate
\eqref{eq:SM-near-marginal-time-estimates}.
This discrepancy is resolved under numerical
refinement, demonstrating that the transition
persists when nonlinear corrections become
significant.

Second, we test the quadratic reconstruction
\begin{align}
	\ell^2\tilde f(H_0)=d(1-d),
	\qquad
	\tilde f'(H_0)=1-2d.
	\label{eq:SM-quadratic-reconstruction}
\end{align}
The corresponding effective coupling is
$G_{\mathrm{eff}}=G(1-2d)$, which is negative
for $d>1/2$.
The branch satisfying both conditions in
Eq.~\eqref{eq:SM-branch-criterion} is therefore
$1/2<d<1$.
Unlike the AdS core reconstruction, the corresponding
static vacuum geometry,
\begin{align}
	F(R,M)=1-\frac{M}{R}
	+\frac{\ell^2M^2}{R^4},
\end{align}
does not possess a regular center for $M>0$.

For a balanced uniform density layer, the mass
profile gives $d=1-(a/R)^3$.
The compactness satisfies
\begin{align}
	\partial_R\mathcal C
	=\frac{R}{\ell^2}(1-d)(3-4d),
\end{align}
and therefore attains its maximum at $d_p=3/4$.
Choosing
\begin{align}
	a&=\frac{R_p}{4^{1/3}},\nonumber\\
	R_p&=\frac{4\ell}{\sqrt{3}}
	\sqrt{1+\frac54\delta^2},\nonumber\\
	U_0(R)&=\frac{3\delta R}{2R_p},
\end{align}
gives the same initial excess compactness
$\mathcal C_p-1=5\delta^2/4$ and the same central
velocities $(U_0,\Xi_0)=(3\delta/2,\delta)$
as in the AdS core construction.

The Hamiltonian reconstruction equation becomes
\begin{align}
	\left(\frac{\partial d}{\partial\bar b}\right)^2
	=4[r_1+d(1-d)].
\end{align}
For $1+4r_1>0$, the smooth local solution given in Eq.~(23) of Ref.~\cite{GL:25} can be written, up to a phase, as
\begin{align}
	d=\frac12-\sqrt{r_1+\frac14}
	\cos(2\bar b).
\end{align}

For the numerical evolution at $\delta=0.10$, we
use $L_{\mathrm{comp}}=0.48\ell$,
$L_{\mathrm{obs}}=0.35\ell$, and
$t_{\mathrm{end}}=0.073\ell$.
The minimum sampled value of $1+4r_1$ on the
finest grid is $0.0482$, confirming that the
evolution remains within the reconstructed
Hamiltonian domain at the sampled points.

The initially trapped region disappears and a
bounded antitrapped region subsequently forms,
with both streams retaining positive energy
and no resolved characteristic crossings.

Table~\ref{tab:SM-larger-quadratic} summarizes three-grid refinement ($N=401,801,1601$) for both $\delta=0.10$ models. Both models satisfy the solver's causal-buffer and characteristic-separation checks, with both observation endpoints untrapped throughout. The relative constraint residual $\epsilon_{\mathrm{rel}}\equiv\max_{t,R}|\mathcal E/\partial_R M|$ over the sampled matter domain decreases by a factor of $4.0$ at each doubling of resolution (second-order convergence), and the finest normalized affine-flux budget errors are $1.03\times10^{-6}$ (AdS core) and $6.92\times10^{-7}$ (quadratic).

\begin{table*}[t]
	\begin{ruledtabular}
		\begin{tabular}{lccccc}
			Model ($\delta=0.10$) & $N$ & $t_B/\ell$ & $t_W/\ell$ & $t_{\mathcal J}/\ell$ & $\epsilon_{\mathrm{rel}}$ \\ \hline
			AdS core & $401$ & $0.03775406$ & $0.17630410$ & $0.18861268$ & $1.27\times 10^{-5}$ \\
			& $801$ & $0.03775401$ & $0.17630435$ & $0.18861231$ & $3.18\times 10^{-6}$ \\
			& $1601$ & $0.03775400$ & $0.17630441$ & $0.18861221$ & $7.96\times 10^{-7}$ \\ \hline
			Quadratic $\ell^2\tilde f=d(1-d)$ & $401$ & $0.01470897$ & $0.06839480$ & $0.07102630$ & $3.37\times 10^{-6}$ \\
			& $801$ & $0.01470901$ & $0.06839485$ & $0.07102627$ & $8.43\times 10^{-7}$ \\
			& $1601$ & $0.01470901$ & $0.06839484$ & $0.07102625$ & $2.11\times 10^{-7}$ \\
		\end{tabular}
	\end{ruledtabular}
	\caption{
		\textbf{Numerical convergence for the AdS core
			and quadratic reconstructions at $\delta=0.10$.}
		Both configurations have initial excess compactness
		$\mathcal C_p-1=0.0125$.
		The times $t_B$ and $t_W$ denote the disappearance
		of the trapped marginal pair and the formation
		of the antitrapped marginal pair, respectively.
		The time $t_{\mathcal J}$ denotes the Gaussian
		reference time of the reversal event along the
		ingoing null ray launched at $R_p$.
		The relative constraint residual
		$\epsilon_{\mathrm{rel}}\equiv
		\max_{t,R}|\mathcal E/\partial_R M|$
		 is evaluated over the monitored matter region
		where $\partial_R M\ne 0$.
	}
	\label{tab:SM-larger-quadratic}
\end{table*}

\section{Outer horizon and causal structure}
\label{sec:SM-causal-structure}

We derive the area law for a future outer trapping horizon, identify the exterior of the compact data, and follow an outgoing signal from the antitrapped region to the limit of the characteristic calculation.

\subsection{Marginal spheres and horizon area evolution}

On a marginal sphere, either $B=0$ or $W=0$,
and the reconstruction identity
\eqref{eq:SM-geometric-reconstruction} implies
\begin{align}
	F=0,\qquad R^2\tilde f(H_0)=1.
	\label{eq:SM-causal-horizon-reconstruction}
\end{align}
Using Eqs.~\eqref{eq:SM-causal-null-coordinate-vectors}
and \eqref{eq:SM-causal-null-radial-derivatives},
the null expansions can be expressed as
\begin{align}
	\theta_+=\frac{2R_v}{Rc_+},
	\qquad
	\theta_-=\frac{2R_u}{Rc_-}.
\end{align}
At a zero of either expansion, derivatives of the
normalization factors do not contribute to its
transverse derivative. Consequently,
\begin{align}
	\left.k_-^\mu\nabla_\mu\theta_+
	\right|_{\theta_+=0}
	&=
	\left.\frac{2R_{uv}}{Rc_-c_+}\right|_{R_v=0},
	\nonumber\\
	\left.k_+^\mu\nabla_\mu\theta_-
	\right|_{\theta_-=0}
	&=
	\left.\frac{2R_{uv}}{Rc_-c_+}\right|_{R_u=0}.
\end{align}
Substituting the mixed evolution equation
\eqref{eq:SM-causal-double-null-R}
and the normalization
\eqref{eq:SM-causal-conformal-normalization},
we obtain
\begin{align}
	\left.k_-^\mu\nabla_\mu\theta_+
	\right|_{\theta_+=0}
	&=-\frac{2F_R}{R}
	\nonumber\\
	&=\frac{4}{R^2}-6H_0\tilde f'(H_0),
	\label{eq:SM-causal-outer-derivative}\\
	\left.k_+^\mu\nabla_\mu\theta_-
	\right|_{\theta_-=0}
	&=-\frac{2F_R}{R}
	\nonumber\\
	&=\frac{4}{R^2}-6H_0\tilde f'(H_0).
	\label{eq:SM-causal-past-derivative}
\end{align}
Here we have used the derivative identities
\eqref{eq:SM-F-derivatives}
and the marginality condition
\eqref{eq:SM-causal-horizon-reconstruction}.
For $H_0>0$ and $\tilde f'(H_0)\leq0$,
both transverse derivatives are strictly positive.
Nondegenerate marginal spheres on this branch
are therefore necessarily inner.

We now consider the area evolution of a smooth
future outer trapping horizon, characterized by
\cite{Hayward:94,Booth:06}
\begin{align}
	\theta_+=0,\qquad
	\theta_-<0,\qquad
	k_-^\mu\nabla_\mu\theta_+<0.
	\label{eq:SM-causal-outer-conditions}
\end{align}
The first two conditions imply $U=\Xi>0$.
For positive enclosed mass, the outer condition
and Eq.~\eqref{eq:SM-causal-outer-derivative} require
\begin{align}
	\tilde f'(H_0)>
	\frac{2}{3R^2H_0}>0.
	\label{eq:SM-causal-outer-slope}
\end{align}
Thus a future outer trapping horizon lies on an
increasing reconstruction branch.

On the radial constraint surface, the focusing
equation \eqref{eq:SM-focus-B-offconstraint}
evaluated at $B=0$ gives
\begin{align}
	\left.k_+^\mu\nabla_\mu\theta_+
	\right|_{\theta_+=0}
	=-32\pi G\tilde f'(H_0)\rho_{\mathrm{in}}.
	\label{eq:SM-causal-outgoing-focusing}
\end{align}
For nonnegative ingoing energy density, this
derivative is nonpositive.

A vector tangent to the marginal tube and
orthogonal to its spherical sections is
\begin{align}
	X^\mu=k_+^\mu-\alpha k_-^\mu.
	\label{eq:SM-causal-horizon-tangent}
\end{align}
The tangency condition
$X^\mu\nabla_\mu\theta_+=0$ gives
\begin{align}
	\alpha
	&=\frac{k_+^\mu\nabla_\mu\theta_+}
	{k_-^\mu\nabla_\mu\theta_+}
	\nonumber\\
	&=\frac{32\pi G\tilde f'(H_0)\rho_{\mathrm{in}}}
	{6H_0\tilde f'(H_0)-4/R^2}
	\geq0.
	\label{eq:SM-causal-alpha}
\end{align}
The squared norm of the tangent is
\begin{align}
	X^\mu X_\mu=4\alpha.
	\label{eq:SM-causal-horizon-signature}
\end{align}
The horizon is therefore spacelike wherever
$\rho_{\mathrm{in}}>0$ and null wherever
$\rho_{\mathrm{in}}=0$.

Using $U=\Xi$ on the marginal spheres, we obtain
\begin{align}
	X^\mu\nabla_\mu R=2\Xi\alpha\geq0.
	\label{eq:SM-causal-area-radius}
\end{align}
The horizon area $A_{\mathrm H}=4\pi R^2$
consequently satisfies
\begin{align}
	X^\mu\nabla_\mu A_{\mathrm H}
	=16\pi R\Xi\alpha\geq0.
	\label{eq:SM-causal-area-law}
\end{align}
The area is strictly increasing along the specified
orientation wherever positive energy ingoing radiation
crosses the horizon.

Where $\rho_{\mathrm{in}}=0$, one has $\alpha=0$
and hence $X^\mu=k_+^\mu$. The corresponding
horizon segment is null, is generated by outgoing
radial null geodesics, and has constant area.
The area law applies while the horizon is smooth
and the outer condition remains strict.
Identification of an event horizon requires
the global causal development.

\subsection{Positive-energy slice mass threshold and outer trapped boundary}
\label{sec:SM-slice-threshold}

For the AdS core reconstruction
\eqref{eq:SM-AdS-reconstruction}, the geometrical
compactness can be expressed as
\begin{align}
	\mathcal C=\mu^{2/3}h(d),
	\qquad
	h(d)=\frac{d^{1/3}(1-d)}{(1+d)^2},
	\label{eq:SM-slice-h}
\end{align}
where $\mu=M/\ell$. For $M\geq 0$, only $0<d<1$ permits $\mathcal C>1$. The function $h(d)$ attains its unique positive maximum at
\begin{align}
	d_e=\frac{9-\sqrt{73}}{4}\simeq 0.1139991,
	\qquad
	h(d_e)\simeq 0.3461771,
	\label{eq:SM-slice-de}
\end{align}
giving the critical mass and extremal radius
\begin{align}
	M_c=\ell\,h(d_e)^{-3/2}\simeq 4.909673\ell,
	\qquad
	R_e\simeq 3.505235\ell,
	\label{eq:SM-slice-Mc}
\end{align}
with $M_\infty=2m_\infty$, where $m_\infty$ is the Schwarzschild mass parameter of the exterior vacuum geometry in length units. The standard ADM falloff of the spatial metric can be recovered by smoothly reducing $U_0$ to $O(R^{-1})$ at large radii. Thus, every sphere with $\mathcal C>1$ requires $M>M_c$.

Consider a smooth asymptotically flat areal slice
with $M\geq0$, $\Xi>0$, nonnegative stream densities
$\rho_{\mathrm{in}},\rho_{\mathrm{out}}\geq0$,
and vanishing reference energy density.
Suppose that the set $\{\mathcal C>1\}$ is nonempty,
and let $R_b=\sup\{R:\mathcal C>1\}$ denote its outer boundary.
Then $\mathcal C(R_b)=1$ and
$\mathcal C(R)\leq1$ for all $R\geq R_b$.
Writing $\rho=\rho_{\mathrm{in}}+\rho_{\mathrm{out}}$,
the radial constraint
\eqref{eq:SM-radial-mass-constraint} reads
\begin{align}
	M_R=8\pi GR^2\!\left[\left(1+\frac{U}{\Xi}\right)\rho_{\mathrm{in}}+\left(1-\frac{U}{\Xi}\right)\rho_{\mathrm{out}}\right].
	\label{eq:SM-slice-MR}
\end{align}
In the untrapped exterior $R\geq R_b$, $|U|\leq\Xi$ gives $M_R\geq 0$. Inside $\{\mathcal C>1\}$, one coefficient can be negative; however, using $\mathcal C-1=U^2-\Xi^2=(|U|-\Xi)(|U|+\Xi)$ and $\mathcal C\leq (M/M_c)^{2/3}$ together with concavity $(1+x)^{2/3}-1\leq \frac23 x$ for $x=(M-M_c)_+/M_c$, we obtain
\begin{align}
	M_R&\geq -8\pi GR^2\rho\,\frac{(\mathcal C-1)_+}{\Xi(|U|+\Xi)}
	\geq -K(R)(M-M_c)_+,
	\nonumber\\
	K(R)&=\frac{16\pi GR^2\rho}{3M_c\,\Xi(|U|+\Xi)}\geq 0,
	\label{eq:SM-slice-gronwall}
\end{align}
where $y_+\equiv\max(y,0)$.
Let $R_0$ be a sphere with $\mathcal C(R_0)>1$,
so that $M(R_0)>M_c$.
Suppose that $M-M_c$ first vanishes at a radius
$R_*>R_0$.
On $[R_0,R_*)$, Eq.~\eqref{eq:SM-slice-gronwall}
reduces to
\begin{align}
	\partial_R(M-M_c)\geq-K(R)(M-M_c).
\end{align}
Since $K(R)$ is integrable on every regular
compact radial interval, integration yields
\begin{align}
	M(R)-M_c
	\geq [M(R_0)-M_c]
	\exp\left[-\int_{R_0}^{R}K(\bar R)\,d\bar R\right].
\end{align}
Taking the limit $R\to R_*$ contradicts
$M(R_*)=M_c$.
Consequently, $M>M_c$ throughout the interval
from $R_0$ to the outermost marginal boundary
$R_b$, and
\begin{align}
	M(R_b)-M_c
	&\geq [M(R_0)-M_c]
	\nonumber\\
	&\quad\times
	\exp\left[-\int_{R_0}^{R_b}K(R)\,dR\right]>0.
	\label{eq:SM-slice-bound}
\end{align}
Since $M_R\geq 0$ for $R\geq R_b$, it follows that $M_\infty\geq M(R_b)>M_c$.

We next show that $R_b$ lies on the branch $d_b<d_e$, where $d_b=d(R_b)$. If $d_b=d_e$, the marginality condition
$\mathcal C(R_b)=1$ implies $M(R_b)=M_c$,
contradicting Eq.~\eqref{eq:SM-slice-bound}. If instead $d_b>d_e$, continuity and the asymptotic
condition $d\to0$ imply the existence of a radius
$R'>R_b$ satisfying $d(R')=d_e$.
Since the mass is nondecreasing outside $R_b$,
we have $M(R')\geq M(R_b)>M_c$.
Equation~\eqref{eq:SM-slice-h} then gives
$\mathcal C(R')>1$, contradicting the definition
of $R_b=\sup\{R:\mathcal C>1\} $. Consequently, $d_b<d_e$ and $R_b>R_e$.
At this sphere, $F_R>0$, so that
Eq.~\eqref{eq:SM-causal-outer-derivative}
implies that the marginal sphere is future outer
for contracting data.

The area law \eqref{eq:SM-causal-area-law}
prevents a smooth future outer marginal tube from
decreasing in radius along its outward orientation
under nonnegative ingoing energy flux.
Along this orientation, the tube therefore cannot
reach the degeneracy at $R_e$ from an initial
radius $R_b>R_e$. The persistence of the original outer horizon
throughout the relevant spacetime development is
established separately for the compact configuration
below.
\subsection{Compact radiation shell and vacuum exterior}

We now examine the trapping structure of the compact radiation shell constructed in Sec.~\ref{sec:SM-shell}. The initial configuration consists of a regular vacuum interior, a compact radiation shell, and one asymptotically flat vacuum exterior. The uniform radiation layer extends to $R_1=3.5\ell$, beyond which the density decreases smoothly to zero at $R_2=3.6\ell$, as specified in
Eq.~\eqref{eq:SM-shell-outer-radii}.

The exterior mass parameter $M_\infty$ is given by Eq.~\eqref{eq:SM-shell-exterior-mass}. Using the relation between $a$ and $R_p$ in Eq.~\eqref{eq:SM-shell-peak-location}, together with Eq.~\eqref{eq:SM-shell-delta-parameters}, we obtain
\begin{align}
	\frac{M_\infty}{\ell}
	=\frac12\left[
	\left(\frac{R_1}{\ell}\right)^3
	+\left(\frac{R_2}{\ell}\right)^3
	-27\left(1+\frac54\delta^2\right)^{3/2}
	\right].
	\label{eq:SM-causal-exterior-mass}
\end{align}
In particular, for $\delta=0.04$, this gives
\begin{align}
	M_\infty\simeq31.22498\ell.
	\label{eq:SM-causal-exterior-mass-value}
\end{align}
Since both canonical currents vanish in the exterior
vacuum region, the vacuum mass conservation established
in Sec.~II~B implies that $M=M_\infty$ throughout
the connected vacuum region containing the original
asymptotic end.

The corresponding static vacuum metric function is
\begin{align}
	F_\infty(R)=F(R,M_\infty).
	\label{eq:SM-causal-vacuum-function}
\end{align}
For the AdS core reconstruction \eqref{eq:SM-AdS-reconstruction}, this becomes
\begin{align}
	F_\infty(R)
	=1-\frac{R^2}{\ell^2}
	\frac{d_\infty(1-d_\infty)}
	{(1+d_\infty)^2},
	\qquad
	d_\infty=\frac{\ell^2M_\infty}{R^3}.
	\label{eq:SM-causal-AdS-vacuum}
\end{align}
Expanding at large areal radius gives
\begin{align}
	F_\infty(R)
	=1-\frac{M_\infty}{R}
	+\frac{3\ell^2M_\infty^2}{R^4}
	+O(R^{-7}),
	\label{eq:SM-causal-asymptotics}
\end{align}
so that the Schwarzschild mass parameter of the asymptotic exterior is $m_\infty=M_\infty/2$.

To identify the marginal spheres of the vacuum geometry, we differentiate
Eq.~\eqref{eq:SM-causal-AdS-vacuum} at fixed $M_\infty$, obtaining
\begin{align}
	\partial_RF_\infty
	=\frac{R}{\ell^2}
	\frac{d_\infty(1-9d_\infty+2d_\infty^2)}
	{(1+d_\infty)^3}.
	\label{eq:SM-causal-vacuum-derivative}
\end{align}
In the interval $0<d_\infty<1$, this derivative
vanishes only at $d_\infty=d_e$, where $d_e$ is
given by Eq.~\eqref{eq:SM-slice-de}.
Since $d_\infty$ decreases monotonically with $R$,
this stationary point is a minimum of $F_\infty$.

For $\delta=0.04$, evaluation at the outer matter boundary gives
\begin{align}
	F_\infty(R_2)\simeq-0.02953<0.
	\label{eq:SM-causal-edge-trapped}
\end{align}
Together with $F_\infty=1$ at $d_\infty=1$ and $F_\infty\to1$ as $R\to\infty$, this
establishes the existence of two distinct positive roots of the static vacuum function. Numerically, they are
\begin{align}
	R_-^{(\mathrm{vac})}
	\simeq3.58623\ell,\quad 
	R_+
	\simeq31.12817\ell.
	\label{eq:SM-causal-vacuum-roots}
\end{align}
The larger root belongs to the actual vacuum exterior of the initial configuration.
The smaller root, however, lies below $R_2$ and therefore belongs only to the static continuation of the exterior vacuum geometry on the initial slice.

The complete initial trapping structure is determined instead by the radially varying compactness function $\mathcal C_0(R)$. For $\delta=0.04$, the initial marginal spheres satisfy
\begin{align}
	1-\mathcal C_0(R)=0.
	\label{eq:SM-causal-initial-marginality}
\end{align}
The four roots are located at
\begin{align}
	\frac{R_{\mathrm{marg},i}}{\ell}
	\simeq
	\begin{cases}
		2.94590, & i=1,\\
		3.06619, & i=2,\\
		3.58622, & i=3,\\
		31.12817, & i=4.
	\end{cases}
	\label{eq:SM-causal-initial-roots}
\end{align}
Because the initial geometry is contracting at these radii, the four marginal spheres bound two distinct trapped components,
\begin{align}
	R_{\mathrm{marg},1}
	&<R<R_{\mathrm{marg},2},
	\nonumber\\
	R_{\mathrm{marg},3}
	&<R<R_{\mathrm{marg},4}.
	\label{eq:SM-causal-trapped-components}
\end{align}
The first component lies entirely within the uniform radiation layer and is the trapped region whose disappearance is established by the local evolutions of Sec.~\ref{sec:SM-shell}. The second extends from the outer density transition into the vacuum exterior and is bounded externally by $R_{\mathrm{marg},4}=R_+$.

The presence of this second trapped component can also be understood directly from the nonmonotonic reconstruction function. In the vacuum exterior, $d_\infty$ decreases toward zero and passes through $d_\infty=1/3$ at
\begin{align}
	R_{1/3}=(3\ell^2M_\infty)^{1/3}.
\end{align}
At this radius, the vacuum compactness is
\begin{align}
	\mathcal C_\infty(R_{1/3})
	=\frac{R_{1/3}^2}{8\ell^2}.
	\label{eq:SM-causal-outer-compactness}
\end{align}
For the present mass, this quantity exceeds unity, confirming the existence of trapped spheres well outside the inner radiation layer.

At the larger vacuum root, one has $\partial_RF_\infty(R_+)>0$.
Using Eqs.~\eqref{eq:SM-V-definition} and \eqref{eq:SM-causal-outer-derivative},
the ingoing derivative of the outgoing expansion becomes
\begin{align}
	\left.k_-^\mu\nabla_\mu\theta_+
	\right|_{R_+}
	=-\frac{2}{R_+}\partial_RF_\infty(R_+)
	<0.
	\label{eq:SM-causal-vacuum-outer-condition}
\end{align}
The marginal sphere at $R_+$ therefore belongs to a future outer trapping horizon on the contracting vacuum geometry. As long as this horizon remains in the connected vacuum region, its area is constant, consistently with
Eq.~\eqref{eq:SM-causal-area-law}.

For comparison, the same construction with $\delta=0.01$ gives
\begin{align}
	F_\infty(R_2)\simeq-0.0272,\quad
	R_+\simeq31.17\ell.
\end{align}
Both compact configurations therefore contain a
second trapped region extending into the vacuum
exterior, distinct from the inner trapped region
undergoing the local transition.
We now examine the causal reach of this transition.

\subsection{Causal development of the original exterior}

The vacuum exterior provides additional information about the causal accessibility
of the antitrapped region beyond that obtained from the local area law. Since $M=M_\infty$ in the connected vacuum region, its geometry is determined by the
static function \eqref{eq:SM-causal-vacuum-function} of the common-vacuum reconstruction \cite{GL:25}. As a brief consistency check from our coupled radiation equations, setting $L_u=L_v=0$ in Sec.~\ref{sec:SM-focusing} implies that the two null projections of the Hessian of the areal radius vanish. Consequently, on the radial two-dimensional spacetime,
\begin{align}
	\nabla_a\nabla_bR=\Phi g_{ab},
\end{align}
where $\Phi$ is a scalar function. Differentiating the invariant relation
\begin{align}
	\nabla_aR\nabla^aR=F_\infty(R)
\end{align}
gives
\begin{align}
	2(\nabla_a\nabla_bR)\nabla^bR
	=F_\infty'(R)\nabla_aR.
\end{align}
It follows that, wherever $\nabla_aR\neq0$,
\begin{align}
	\nabla_a\nabla_bR
	=\frac12F_\infty'(R)g_{ab}.
	\label{eq:SM-causal-vacuum-Hessian}
\end{align}
The vector field
\begin{align}
	K^a=\varepsilon^{ab}\nabla_bR,
\end{align}
where $\varepsilon^{ab}$ is the volume form of the radial two-dimensional metric, therefore satisfies
\begin{align}
	\nabla_{(a}K_{b)}=0,
	\qquad
	K^aK_a=-F_\infty(R).
	\label{eq:SM-causal-vacuum-Killing}
\end{align}
Thus, the connected vacuum geometry admits
a Killing symmetry, which is timelike
where $F_\infty>0$.

Introducing an advanced null coordinate
$v_{\mathrm{ext}}$ associated with this
vacuum geometry, the line element takes
the form
\begin{align}
	ds^2
	=-F_\infty(R)\,dv_{\mathrm{ext}}^2
	+2\,dv_{\mathrm{ext}}\,dR+R^2d\Omega^2.
	\label{eq:SM-causal-vacuum-EF}
\end{align}
This coordinate system remains regular at the simple zeros of $F_\infty$.
The outgoing radial null characteristics satisfy
\begin{align}
	\frac{dR}{dv_{\mathrm{ext}}}
	=\frac12F_\infty(R).
	\label{eq:SM-causal-vacuum-null}
\end{align}

At the outer vacuum root $R_+$, this equation admits the constant-radius solution
\begin{align}
	R(v_{\mathrm{ext}})=R_+.
	\label{eq:SM-causal-outer-generator}
\end{align}
Since $F_\infty$ is smooth, uniqueness of the radial null evolution prevents
other outgoing characteristics from crossing this generator within the vacuum region.

More generally, for any future directed causal trajectory with $dv_{\mathrm{ext}}>0$, the condition $ds^2\leq0$ implies
\begin{align}
	\frac{dR}{dv_{\mathrm{ext}}}
	\leq\frac12F_\infty(R).
	\label{eq:SM-causal-velocity-bound}
\end{align}
Thus, in the vacuum trapped region, where $F_\infty<0$, every future directed
causal trajectory moves toward smaller areal radii. Future-directed ingoing
radial null rays, for which $v_{\mathrm{ext}}=\mathrm{const}$, also move toward smaller $R$.

Both canonical radiation streams have compact initial support strictly inside $R_+$ and propagate along the corresponding null characteristic families. In particular, the outermost outgoing characteristic bounds the matter distribution on its exterior side. The region at and outside $R_+$ consequently remains vacuum in the development determined by the original exterior data. Its mass remains $M_\infty$, and the outer horizon retains its constant areal radius and area.

The evolution of the outgoing matter boundary can be determined directly from Eq.~\eqref{eq:SM-causal-vacuum-null}. For $\delta=0.04$, the two roots of the constant-mass vacuum function are given in Eq.~\eqref{eq:SM-causal-vacuum-roots}. We henceforth denote its smaller root by $R_-\equiv R_-^{(\mathrm{vac})}$. The outer matter boundary initially satisfies
\begin{align}
	R_-<R_{\mathrm{edge}}(v_0)
	=R_2<R_+,
\end{align}
where $v_0$ is its initial advanced time.

As $F_\infty<0$ between these two roots, the outgoing boundary initially moves
toward smaller areal radii. Integration of its characteristic equation gives
\begin{align}
	v_{\mathrm{ext}}-v_0
	=2\int_{R_2}^{R_{\mathrm{edge}}}
	\frac{d\bar R}{F_\infty(\bar R)}.
	\label{eq:SM-causal-edge-integral}
\end{align}
The smaller root is simple and satisfies
$F_\infty'(R_-)<0$. Near this root,
\begin{align}
	F_\infty(R)
	=F_\infty'(R_-)(R-R_-)
	+O\big((R-R_-)^2\big).
\end{align}
Defining the positive quantity
\begin{align}
	\kappa_-
	=-\frac12F_\infty'(R_-)>0,
	\label{eq:SM-causal-inner-surface-gravity}
\end{align}
the asymptotic evolution of the shell edge is governed by
\begin{align}
	\frac{d}{dv_{\mathrm{ext}}}
	(R_{\mathrm{edge}}-R_-)
	={}&-\kappa_-(R_{\mathrm{edge}}-R_-)
	\nonumber\\
	&+O\big((R_{\mathrm{edge}}-R_-)^2\big).
	\label{eq:SM-causal-edge-asymptotic-equation}
\end{align}
Consequently,
\begin{align}
	R_{\mathrm{edge}}-R_-
	\sim C_{\mathrm{edge}}
	e^{-\kappa_-(v_{\mathrm{ext}}-v_0)},
	\label{eq:SM-causal-edge-exponential}
\end{align}
where $C_{\mathrm{edge}}>0$ is fixed by the initial position of the edge.

Equivalently, the integral in Eq.~\eqref{eq:SM-causal-edge-integral}
diverges logarithmically as $R_{\mathrm{edge}}\to R_-$. We therefore
obtain
\begin{align}
	v_{\mathrm{ext}}\longrightarrow+\infty,
	\qquad
	R_{\mathrm{edge}}\longrightarrow R_-.
	\label{eq:SM-causal-edge-limit}
\end{align}
The divergence of the exterior advanced coordinate thus occurs at a finite areal radius.

Although the advanced coordinate diverges, the outgoing
matter boundary reaches the limiting radius $R_-$
at finite affine distance. Indeed, on the vacuum
side of the outgoing boundary, the affine radial focusing equation gives
\begin{align}
	\frac{d^2R_{\mathrm{edge}}}
	{d\lambda_{\mathrm{edge}}^2}=0.
\end{align}
The affine radial velocity is therefore constant along this characteristic.
Since it is initially negative, the finite change in radius from $R_2$ to $R_-$ corresponds to a finite affine interval,
\begin{align}
	\Delta\lambda_{\mathrm{edge}}
	=\frac{R_2-R_-}{
		\left|
		(dR_{\mathrm{edge}}/
		d\lambda_{\mathrm{edge}})_0
		\right|}
	<\infty.
	\label{eq:SM-causal-edge-affine-limit}
\end{align}
The limit $v_{\mathrm{ext}}\to+\infty$
therefore represents a finite radius
null boundary of the vacuum development
rather than an asymptotic region at
infinite areal radius.

For the compact configuration with $\delta=0.04$, the outgoing matter boundary approaches the inner vacuum root $R_-\simeq3.58623\ell$ according to
Eq.~\eqref{eq:SM-causal-edge-exponential}. The limiting ingoing null surface extends into the matter region, where its areal radius need not remain constant. We determine this surface and its intersection with an outgoing signal below. The corresponding causal structure is illustrated schematically in Fig.~2 of the Letter.

\subsection{Outgoing signal and characteristic evolution}

To determine the causal reach of the dynamically formed antitrapped region, we follow an outgoing radial null geodesic through the intersecting radiation streams of the compact configuration. For the shell with $\delta=0.04$, we choose the emission event
\begin{align}
	t_{\mathrm{em}}=0.10\ell,
	\qquad
	R_{\mathrm{em}}=3.10\ell.
	\label{eq:SM-causal-emission}
\end{align}
At this event, the evolved geometry gives
\begin{align}
	\ell\theta_+\simeq0.11133,\quad
	\ell\theta_-\simeq0.00976.
	\label{eq:SM-causal-emission-expansions}
\end{align}
Both future null expansions are positive, confirming that the emission event lies within the antitrapped region.

To follow the signal beyond the domain of the local
dust time evolution, we employ the double null
formulation derived in Sec.~\ref{sec:SM-double-null}.
Let $\alpha$ and $\beta$ denote the initial areal radii
of the outgoing and ingoing radial null characteristics
passing through an event, respectively. We choose
\begin{align}
	u=-\alpha,\qquad v=\beta,
	\label{eq:SM-causal-null-labels}
\end{align}
so that the outgoing characteristics have constant $u$
and the ingoing characteristics have constant $v$.
The coordinate $v$ should be distinguished from the
advanced vacuum coordinate $v_{\mathrm{ext}}$
introduced in Eq.~\eqref{eq:SM-causal-vacuum-EF}.

In contrast to exact regular Vaidya solutions driven by a single radiation stream \cite{BCR:26}, the present characteristic evolution includes two
independently conserved luminosity profiles. The limit of a single outgoing stream is considered in the continuation below. The characteristic initial data are obtained from the compact shell profiles of
Sec.~\ref{sec:SM-shell}. On the initial slice, the null labels satisfy
\begin{align}
	u=-R,\qquad v=R,
\end{align}
and hence the slice corresponds to the diagonal $u+v=0$ in the double-null chart. Since $\partial_R=-\partial_u+\partial_v$ on this slice, Eq.~\eqref{eq:SM-causal-null-coordinate-vectors} gives
\begin{align}
	c_-(0,R)=c_+(0,R)=\frac{1}{2\Xi_0}.
\end{align}
The initial characteristic geometry is therefore specified by
\begin{align}
	R\big|_{\Sigma_0}
	&=v=-u,
	\nonumber\\
	M\big|_{\Sigma_0}
	&=M_0(R),
	\nonumber\\
	A\big|_{\Sigma_0}
	&=\Xi_0^{-2},
	\nonumber\\
	R_u\big|_{\Sigma_0}
	&=-\frac{U_0+\Xi_0}{2\Xi_0},
	\nonumber\\
	R_v\big|_{\Sigma_0}
	&=\frac{\Xi_0-U_0}{2\Xi_0}.
	\label{eq:SM-causal-double-null-initial-geometry}
\end{align}
The initial derivatives of $S$ are determined by the initial geometric profiles and the null focusing equations, giving
\begin{align}
	S_u\big|_{\Sigma_0}
	&=\frac{-\partial_RU_0+\partial_R\Xi_0}
	{\Xi_0},
	\nonumber\\
	S_v\big|_{\Sigma_0}
	&=\frac{-\partial_RU_0-\partial_R\Xi_0}
	{\Xi_0}.
	\label{eq:SM-causal-initial-conformal-derivatives}
\end{align}
For example, differentiating the initial value of $R_v$ along the initial diagonal
gives $R_{vv}-R_{uv}$. Substitution of Eqs.~\eqref{eq:SM-causal-double-null-R}
and \eqref{eq:SM-causal-Rvv} then determines the initial value of $S_v$.
The initial value of $S_u$ follows analogously from the ingoing focusing equation.

Using the luminosities
\eqref{eq:SM-causal-luminosities},
the stress tensor components
\eqref{eq:SM-causal-null-stress},
and the initial mass constraint
\eqref{eq:SM-shell-initial-mass-constraint},
we obtain
\begin{align}
	L_u(-R)=L_v(R)
	=\frac{2\pi GR^2\rho_0(R)}{\Xi_0^2(R)}
	=\frac{\partial_RM_0}{4\Xi_0^2(R)}.
	\label{eq:SM-causal-initial-luminosities}
\end{align}

We evolve the mixed equations and the mass balance equations on successive
characteristic diagonals using a predictor--corrector discretization. The numerical calculations are performed in units $G=\ell=1$. The outgoing and ingoing null characteristics passing through the emission event
\eqref{eq:SM-causal-emission} are identified by integrating their dust-time characteristic equations backwards to the initial slice. The resulting initial labels are
\begin{align}
	\alpha_{\mathrm{em}}\simeq3.09076\ell,\quad 
	\beta_{\mathrm{em}}\simeq3.10645\ell.
	\label{eq:SM-causal-emission-labels}
\end{align}
The emitted signal is consequently represented by the outgoing characteristic $u=u_{\mathrm{em}}=-\alpha_{\mathrm{em}}$.

We choose the affine parameter $\lambda_+$ such that
\begin{align}
	\lambda_+\big|_{\mathrm{em}}=0,
	\qquad
	\left.\frac{dt}{d\lambda_+}\right|_{\mathrm{em}}=1.
	\label{eq:SM-causal-affine-normalization}
\end{align}
Along the outgoing characteristic, the geodesic equation gives
\begin{align}
	\frac{dv}{d\lambda_+}
	=\frac{C_{\mathrm{em}}}{A},
	\label{eq:SM-causal-affine-v}
\end{align}
where $C_{\mathrm{em}}>0$ is constant. The normalization at emission requires
\begin{align}
	\left.\frac{dR}{d\lambda_+}\right|_{\mathrm{em}}
	=\left.k_+^\mu\nabla_\mu R\right|_{\mathrm{em}}
	=-B_{\mathrm{em}},
\end{align}
which fixes
\begin{align}
	C_{\mathrm{em}}
	=-\frac{A_{\mathrm{em}}B_{\mathrm{em}}}
	{R_{v,\mathrm{em}}}.
	\label{eq:SM-causal-affine-constant}
\end{align}
Since the emission event is antitrapped, $B_{\mathrm{em}}<0$ and $R_{v,\mathrm{em}}>0$, so this normalization is positive.

The affine distance and radial velocity along the signal are then given by
\begin{align}
	\lambda_+(v)
	=\frac{1}{C_{\mathrm{em}}}
	\int_{\beta_{\mathrm{em}}}^{v}
	A(u_{\mathrm{em}},\bar v)\,d\bar v,\quad 
	\frac{dR}{d\lambda_+}
	=C_{\mathrm{em}}\frac{R_v}{A}.
	\label{eq:SM-causal-affine-observables}
\end{align}
In particular, Eq.~\eqref{eq:SM-causal-double-null-focusing} directly determines the change of the affine radial velocity due to the ingoing radiation.

The outgoing signal crosses the last ingoing radiation characteristic,
corresponding to $v=R_2$ in the initial null-label coordinates, at
\begin{align}
	R_{\mathrm{cross}}\simeq4.4700\ell,
	\label{eq:SM-causal-last-stream}
\end{align}
with positive affine radial velocity
\begin{align}
	\left.
	\frac{dR}{d\lambda_+}
	\right|_{\mathrm{cross}}
	\simeq0.07372.
	\label{eq:SM-causal-crossing-velocity}
\end{align}
Beyond this crossing, $L_v=0$ within the development determined by the
original initial data. The outgoing focusing equation
\eqref{eq:SM-causal-double-null-focusing}
then reduces to
\begin{align}
	\partial_v\left(\frac{R_v}{A}\right)=0.
\end{align}
Consequently, the affine radial velocity of the signal remains constant and
positive throughout this outgoing radiation region.

To locate the future limit of the original exterior development, we use the outgoing edge of the matter distribution, corresponding to $u=u_{\mathrm e}=-R_2$. As established in Eq.~\eqref{eq:SM-causal-edge-limit}, this characteristic approaches $R_-$ as $v_{\mathrm{ext}}\to+\infty$.

After the last ingoing stream has passed, we reparametrize the ingoing null coordinate by a new coordinate $\eta$, chosen to vanish at $v=R_2$ and to be affine along the outgoing shell edge. We fix its normalization by requiring
$dv/d\eta=1$ at the corner $(u,v)=(-R_2,R_2)$. The conformal factor in the resulting $(u,\eta)$ chart is constant along the vacuum edge. The outgoing focusing equation therefore gives
\begin{align}
	R(u_{\mathrm e},\eta)
	=R_2+R_{v,\mathrm e}\eta,
	\label{eq:SM-causal-affine-edge-radius}
\end{align}
where
\begin{align}
	R_{v,\mathrm e}
	=\left.
	\frac{\Xi_0-U_0}{2\Xi_0}
	\right|_{R=R_2}<0.
\end{align}
The limiting value of the new null coordinate is consequently
\begin{align}
	\eta_*=\frac{R_--R_2}{R_{v,\mathrm e}}>0.
	\label{eq:SM-causal-null-boundary-coordinate}
\end{align}
This finite coordinate value labels the ingoing null surface corresponding
to the limit $v_{\mathrm{ext}}\to+\infty$ of the original vacuum exterior.

We integrate the characteristic equations in the region $0\leq\eta\leq\eta_*$,
from the last ingoing stream to the limiting null surface, and determine
its intersection with the emitted outgoing signal.

\begin{figure*}[t]
	\centering
	\includegraphics[width=0.91\textwidth]
	{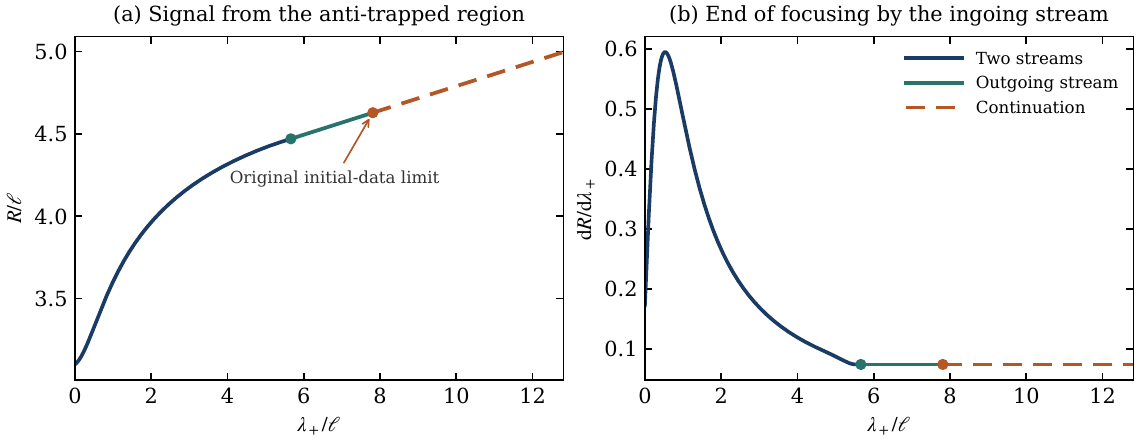}
	\caption{
		\textbf{Outgoing signal from the antitrapped region.}
		Emission occurs at $(t,R)=(0.10\ell,3.10\ell)$ in the $\delta=0.04$ shell. The affine normalization is given in Eq.~\eqref{eq:SM-causal-affine-normalization}.
		(a) Radius versus affine distance from emission. Blue shows the region with both streams. The green segment follows the region with only outgoing radiation, beginning at $R_{\mathrm{cross}}=4.4700\ell$. The orange marker and arrow identify the original initial data limit at $R_{\mathrm{lim}}=4.6284\ell$ and $\Delta\lambda_+=7.8115\ell$.
		(b) Affine radial velocity, which remains positive and becomes constant after the last ingoing stream. Dashed orange curves show the conditional continuation with zero additional ingoing luminosity. This prescription supplies data beyond the calculated domain.
	}
	\label{fig:SM-causal-signal}
\end{figure*}

At this intersection, the numerical solution gives
\begin{align}
	R_{\mathrm{lim}}
	&\simeq4.6284\ell,
	\label{eq:SM-causal-signal-limit}\\
	\Delta\lambda_+
	&\simeq7.8115\ell.
	\label{eq:SM-causal-affine-distance}
\end{align}
Both the areal radius and the affine distance from emission are finite. The limiting radius on the signal is different from $R_-$ because the same ingoing null surface intersects different outgoing characteristics at different areal radii. Figure~\ref{fig:SM-causal-signal} shows the signal radius and affine radial velocity. The velocity stays positive, becoming constant after the last ingoing stream.

\begin{table*}[t]
	\begin{ruledtabular}
		\begin{tabular}{cccccc}
			$N$
			& $R_{\mathrm{em}}/\ell$
			& $R_{\mathrm{cross}}/\ell$
			& $(dR/d\lambda_+)_{\mathrm{cross}}$
			& $R_{\mathrm{lim}}/\ell$
			& $\Delta\lambda_+/\ell$
			\\ \hline
			$1000$
			& $3.100002$
			& $4.469949$
			& $0.0737177$
			& $4.628357$
			& $7.811376$
			\\
			$2000$
			& $3.100000$
			& $4.469952$
			& $0.0737181$
			& $4.628362$
			& $7.811479$
			\\
			$4000$
			& $3.100000$
			& $4.469953$
			& $0.0737187$
			& $4.628363$
			& $7.811462$
		\end{tabular}
	\end{ruledtabular}
	\caption{
		\textbf{Numerical convergence of the
			outgoing-signal calculation.}
		The emission event is specified by
		Eq.~\eqref{eq:SM-causal-emission}.
		The number $N$ denotes the radial
		resolution of the initial characteristic
		triangle.
		The subsequent outgoing radiation region
		is discretized using
		$\max(100,\lfloor N/3\rfloor)$
		intervals in the edge coordinate.
		The radius $R_{\mathrm{cross}}$ and
		affine radial velocity
		$(dR/d\lambda_+)_{\mathrm{cross}}$
		are evaluated at the crossing of
		the last ingoing radiation stream.
		The final two columns give the radius
		and affine distance at the intersection
		of the signal with the limiting
		null surface $\eta=\eta_*$.
	}
	\label{tab:SM-causal-signal-convergence}
\end{table*}
Table~\ref{tab:SM-causal-signal-convergence}
shows the dependence of the characteristic evolution
on numerical resolution.
Between $N=2000$ and $N=4000$, the limiting radius
changes by approximately $10^{-6}\ell$, while the
affine distance changes by $1.7\times10^{-5}\ell$. Although the successive differences in the affine
distance are not monotonic, the reported limiting
radius and affine distance remain stable to the
quoted precision.
Second order convergence is established independently
through the reconstruction residual defined below.

We additionally monitor the residual of the double-null reconstruction
identity,
\begin{align}
	\mathcal R_{\mathrm{null}}
	=F+\frac{4R_uR_v}{A}.
	\label{eq:SM-causal-null-residual}
\end{align}
The maximum absolute value of this residual over the two stream characteristic
grid decreases from $1.10\times10^{-5}$ to $2.74\times10^{-6}$ under the same
refinement, consistently with second order discretization accuracy.

Independent integral checks are obtained from the mass evolution equation
\eqref{eq:SM-causal-double-null-mass} and the outgoing focusing equation.
Between emission and the last ingoing stream, these require
\begin{align}
	M_{\mathrm{cross}}-M_{\mathrm{em}}
	&=-4\int_{\beta_{\mathrm{em}}}^{R_2}
	\frac{L_vR_u}{A}\,dv,
	\nonumber\\
	\left.\frac{dR}{d\lambda_+}\right|_{\mathrm{cross}}
	-
	\left.\frac{dR}{d\lambda_+}\right|_{\mathrm{em}}
	&=-C_{\mathrm{em}}
	\int_{\beta_{\mathrm{em}}}^{R_2}
	\frac{\tilde f'(H_0)L_v}{AR}\,dv.
	\label{eq:SM-causal-integrated-checks}
\end{align}
At the finest resolution, the discrepancies
between these integrals and the corresponding
endpoint differences are no larger than
$3.77\times10^{-6}\ell$ for the mass
and $2.39\times10^{-7}$ for the affine
radial velocity.

In the outgoing radiation region, the exact relation
\begin{align}
	R_{\mathrm{lim}}-R_{\mathrm{cross}}=
	\left.\frac{dR}{d\lambda_+}\right|_{\mathrm{cross}}\times
	(\lambda_{\mathrm{lim}}-\lambda_{\mathrm{cross}})
	\label{eq:SM-causal-linear-radius-check}
\end{align}
provides an additional numerical check. The maximum radius discrepancy on the
tested outgoing bundle is $2.60\times10^{-7}\ell$. The convergence and integral checks support the quoted intersection with the limiting null surface.

Both initial null labels of the emission event
$(t_{\mathrm{em}},R_{\mathrm{em}})=(0.10\ell,3.10\ell)$
in Eq.~\eqref{eq:SM-causal-emission-labels}
exceed $R_{\mathrm{marg},2}\simeq 3.06619\ell$.
Although the emission event lies within the
antitrapped region, it is spacelike separated
from both the initial inner trapped region
$[2.94590,3.06619]\ell$ and the reversal event
$(t_{\mathcal J},R_{\mathcal J})=(0.07507\ell,2.99925\ell)$,
whose initial null labels are
$\alpha_{\mathcal J}\simeq 2.99700\ell$ and
$\beta_{\mathcal J}\simeq 3.00300\ell$.
To investigate how the causal evolution of outgoing
radiation depends on its emission point, we extend
the initial double null grid inward to
$[2.98\ell,3.60\ell]$ and examine the four outgoing
null rays summarized in Table~\ref{tab:SM-interior-probes}.
For $N=1000,2000,4000$, the maximum residual
$\max|\mathcal R_{\mathrm{null}}|$ decreases from
$6.00\times10^{-5}$ to $1.50\times10^{-5}$ and
$3.75\times10^{-6}$, respectively, consistently
with second order convergence.
The results are insensitive to a further inward
extension of the initial grid to $r_{\min}=2.9428\ell$,
which includes the entire initial inner trapped region.

To assess Hamiltonian admissibility within the region
occupied by both radiation streams on the
$[2.98\ell,3.60\ell]$ grid, we evaluate
$r_1=\ell^2(X_{\mathrm{conf}}^2-1)/R^2$, where
$X_{\mathrm{conf}}=e^{-S/2}(R_v-R_u)$ is the spatial
derivative of the areal radius in the conformal
orthonormal frame.
The sampled minima,
$\min(1+8r_1)\simeq 0.10072$ and
$\min(1-r_1)\simeq 1.03010$, show that the
Hamiltonian admissibility conditions remain satisfied
throughout the sampled domain.
However, $X_{\mathrm{conf}}$ is distinct from the
initial Gaussian frame quantity $\Xi$ and becomes
negative in parts of the evolved region, reaching
$\min X_{\mathrm{conf}}\simeq -0.7210$.
The positivity of the two admissibility conditions
therefore establishes that the sampled conformal
frame variables remain within the smooth Hamiltonian
domain, but does not establish the existence of a
global Gaussian areal chart with $\Xi>0$.

\begin{table*}[t]
	\begin{ruledtabular}
		\begin{tabular}{lccccc}
			Outgoing probe (initial labels $\alpha,\beta$)&
			 $R_{R_u=0}/\ell$ & $R_{R_v=0}/\ell$ & $R_{v=R_2}/\ell$ & $R_{\mathrm{lim}}/\ell$ & State at $\eta=\eta_*$ \\ \hline
			Direct from $t_{\mathcal J}$ ($2.99700,3.00300$) & $4.3750$ & $4.3803$ & $3.3443$ & $3.1330$ & Re-trapped, contracting \\
			Future of $t_{\mathcal J}$: $(0.10,3.00)$ ($2.99535,3.00333$) & $4.3707$ & $4.3758$ & $3.2956$ & $3.1030$ & Re-trapped, contracting \\
			Future of pocket: $(0.10,3.05879)$ ($3.05200,3.06338$) & $4.5671$ & --- & $4.5800$ & $4.6136$ & Untrapped, expanding \\
			Outer wing: $(0.10,3.10)$ ($3.09076,3.10645$) & --- & --- & $4.4700$ & $4.6284$ & Antitrapped, expanding \\
		\end{tabular}
	\end{ruledtabular}
	\caption{
    \textbf{Causal evolution of outgoing null
    characteristics in the compact radiation shell
    with $\delta=0.04$.}
    The calculations use $N=6000$ for the third
    characteristic and $N=4000$ for the remaining
    three.
    All four characteristics cross $G_{\mathrm{eff}}=0$
    while still within the antitrapped region,
    at radii approximately equal to
    $3.175\ell$, $3.172\ell$, $3.270\ell$, and
    $3.344\ell$, respectively.
    For the first two characteristics, these crossings
    precede the subsequent zeros of $R_u$ and $R_v$
    at larger areal radius on the low-density branch ($d<d_e$).
}
	\label{tab:SM-interior-probes}
\end{table*}

Crucially, along the outgoing characteristic emitted directly at the reversal event ($\alpha_{\mathcal J}\simeq 2.99700\ell$, $\beta_{\mathcal J}\simeq 3.00300\ell$), the crossings $R_u=0$ ($R\simeq 4.3750\ell$, $d\simeq 0.0630$) and $R_v=0$ ($R\simeq 4.3803\ell$, $d\simeq 0.0628$) occur at ingoing null labels
\begin{align}
	v_{R_u=0}&\simeq 3.27457\ell,
	\nonumber\\
	v_{\mathrm{retrap}}\equiv v_{R_v=0}&\simeq 3.29107\ell < R_1=3.5\ell.
	\label{eq:SM-causal-retrap-v}
\end{align}
Because the uniform radiation layer on $\Sigma_0$ spans $[(a^3+\Delta y)^{1/3},R_1]\simeq [2.389,3.50]\ell$ (Sec.~\ref{sec:SM-shell}), the entire initial domain of dependence of the re-trapping event,
$[\alpha_{\mathcal J},v_{\mathrm{retrap}}]\simeq [2.99700,3.29107]\ell$,
lies strictly inside the uniform radiation layer.
Re-trapping of light emitted at reversal is therefore causally independent of the outer density taper $[R_1,R_2]$, the outer matching velocity prescription, the exterior vacuum matching, and the coordinate caustic that forms later in the outer outgoing-only region ($\alpha\simeq 3.488\ell$, $\eta\simeq 0.0317\ell$).

\begin{figure*}[t]
	\centering
	\includegraphics[width=0.98\textwidth]
	{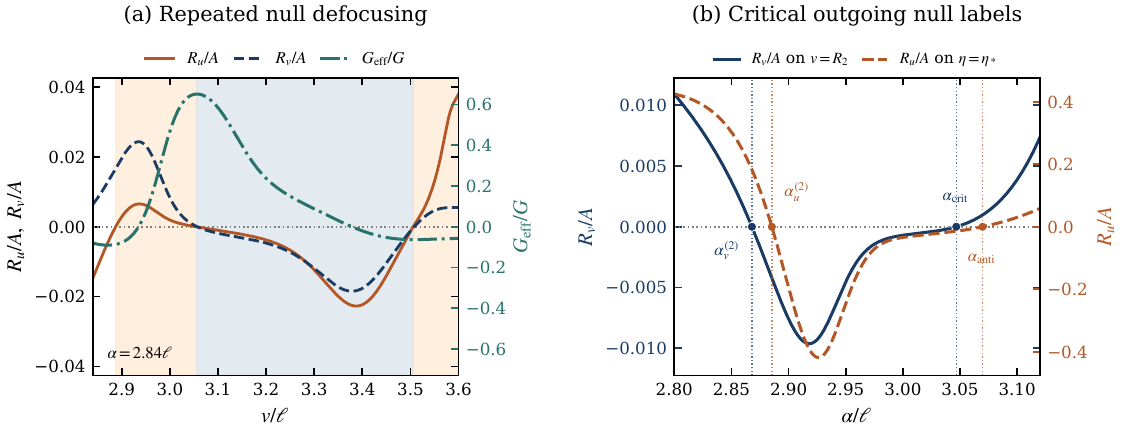}
	\caption{
		\textbf{Recurrence of radial null defocusing
		and late trapping structure.}
		(a) Evolution of $R_u/A$, $R_v/A$, and
		$G_{\mathrm{eff}}/G$ along the outgoing
		null characteristic $\alpha=2.84\ell$
		in the $\delta=0.04$ radiation shell.
		The orange and blue shaded regions denote
		antitrapped and trapped spheres, respectively.
		The effective coupling changes sign twice,
		and the ray successively enters an antitrapped
		region, a trapped region, and a second
		antitrapped region while both radiation
		streams carry positive energy.
		(b) Values of $R_v/A$ on $v=R_2$ and
		$R_u/A$ on $\eta=\eta_*$ as functions
		of the initial outgoing null label $\alpha$. The four zeros distinguish the trapped, antitrapped,
and untrapped regions on the limiting null surface
within the displayed interval.
The numerical resolutions are $N=2400$ in (a)
and $N=1200$ in (b).
		}
	\label{fig:SM-causal-diagnostics}
\end{figure*}

Within the transition region covered by the characteristic
grid $[2.9428,3.60]\ell$, we identify two critical outgoing
null labels: $\alpha_{\mathrm{crit}}\simeq 3.04674\ell$,
at which $R_v/A$ changes sign after $v=R_2$, and
$\alpha_{\mathrm{anti}}\simeq 3.06974\ell$,
at which $R_u=0$ on $\eta=\eta_*$.
These satisfy the strict ordering
\begin{align}
	\alpha_{\mathcal J}
	<\alpha_{\mathrm{crit}}
	<R_{\mathrm{marg},2}
	<\alpha_{\mathrm{anti}},
\end{align}
where $\alpha_{\mathcal J}\simeq 2.99700\ell$ and
$R_{\mathrm{marg},2}\simeq 3.06619\ell$.
These zeros are distinct from the additional roots
near the inner vacuum horizon
$R_-^{\mathrm{vac}}\simeq 3.5862\ell$.
Extending the characteristic grid further inward to
$[2.80,3.60]\ell$ reveals a recurrence of the
defocusing mechanism.
Within the region that becomes trapped again,
contraction ($R_v<0$) and the increase in the
canonical mass ($M_v>0$) drive
$d=\ell^2M/R^3$ back above $1/3$, restoring
$G_{\mathrm{eff}}<0$ and leading to the formation
of a second antitrapped region.
Figure~\ref{fig:SM-causal-diagnostics}(b) shows the
four critical outgoing null labels, including
$\alpha_v^{(2)}\simeq 2.8679\ell$, at which
$R_v=0$ on $v=R_2$, and
$\alpha_u^{(2)}\simeq 2.8854\ell$, at which
$R_u=0$ on $\eta=\eta_*$.
At the limiting null surface, the interval between
these two labels is untrapped with reversed radial
orientation ($R_u>0$, $R_v<0$).
Increasing the resolution from $N=600$ to $1200$
reduces the maximum reconstruction residual
$\max|F+4e^{-S}R_uR_v|$ from $2.78\times10^{-4}$
to $6.95\times10^{-5}$, consistently with second
order convergence.
The sampled Hamiltonian admissibility conditions
remain satisfied, with
$\min(1+8r_1)\simeq 0.01486$ and
$\min(1-r_1)\simeq 1.03010$.

The recurrence of defocusing along a single outgoing
null characteristic is illustrated in
Fig.~\ref{fig:SM-causal-diagnostics}(a).
The characteristic with $\alpha=2.84\ell$ enters
the first antitrapped region at $v\simeq 2.88727\ell$,
subsequently becomes trapped at $v\simeq 3.05675\ell$,
and enters a second antitrapped region at
$v\simeq 3.50777\ell$, while both radiation streams
retain positive energy.
The effective coupling becomes positive at
$v\simeq 2.93503\ell$ and negative again at
$v\simeq 3.37826\ell$.
In both cases, the change in the sign of
$G_{\mathrm{eff}}$ precedes the reversal of the
outgoing radial velocity, consistently with the
finite integrated focusing or defocusing required
to reverse the radial motion.
Increasing the resolution from $N=1200$ to $2400$
changes the locations of the zeros of
$G_{\mathrm{eff}}$, $R_u$, and $R_v$ along this
characteristic by at most $1.39\times10^{-5}\ell$.

A further untrapped region with reversed radial
orientation occurs near the outer shell boundary
on $\eta=\eta_*$.
At $u=-R_2$, one has $R_u=0$ and $R_v<0$,
whereas immediately inside the outer density
transition the focusing equation gives
\begin{align}
\partial_u\left(\frac{R_u}{A}\right)
=-\frac{\tilde f'(H_0)L_u}{AR}>0.
\end{align}
Consequently, a narrow region with $R_u>0$
and $R_v<0$ develops, with
$R_u\sim 5\times10^{-7}$ near
$\alpha\simeq 3.59\ell$.
Although its extent in $\eta$ is only
$\sim 10^{-7}\ell$ and therefore lies below
the grid resolution of Fig.~2, its presence
is independently confirmed by direct integration
along the limiting null surface.

Although no caustics are detected within the Gaussian
time evolution shown in Fig.~1, following the timelike
normal congruence orthogonal to $\Sigma_0$ through
the outer region containing only outgoing radiation
reveals a coordinate caustic near
$\eta\simeq 0.0317\ell$, $\alpha\simeq 3.488\ell$,
and $R\simeq 3.539\ell$.
The conformal metric remains nondegenerate and the
Kretschmann scalar remains finite, with
$A\simeq 3.55$ and $K\ell^4\simeq 2.19$.
The subsequent causal analysis therefore relies on
the regular double null development of the spherical
geometrical equations, while the global continuation
of the original Gaussian reference field remains
unresolved.
This limitation does not affect the local transition
established within the earlier regular Gaussian
time evolution.

The bound $\ell^2\tilde f\leq 1/8$ in the AdS core
model implies
\begin{align}
F=1-R^2\tilde f
\geq 1-\frac{R^2}{8\ell^2}.
\end{align}
Consequently, every regular sphere with
$R<\sqrt{8}\ell\simeq 2.828\ell$ is necessarily
untrapped, independently of the inner density
profile, the choice of coordinates, or the boundary
conditions at the center.
In the region determined by the initially empty
inner cavity,
$r<r_{\mathrm{cav}}=(a^3-\Delta y)^{1/3}
\simeq 2.3776\ell$, the absence of outgoing radiation
($L_u=0$) implies
\begin{align}
M_u=0,\qquad
\partial_u\left(\frac{R_u}{A}\right)=0.
\end{align}
Hence, a marginal surface with $R_u=0$ entering
this region continues along an ingoing null
characteristic for as long as the solution remains
regular. Extending the evolution through the subsequent
focusing of ingoing null dust at $R=0$ requires
a separate analysis of matter regularity and
Hamiltonian continuation.
A finite nonzero arriving luminosity gives
$T_{vv}\propto R^{-2}$.
If $d\to\infty$ as $R\to0$, the reconstruction
identity yields
\begin{align}
    r_1=1+\frac{\ell^2U^2}{R^2}
    -\frac{3}{d}+O(d^{-2}),
\end{align}
indicating a possible approach to or crossing of
the upper boundary of the smooth Hamiltonian
domain $-1/8<r_1<1$ constructed in
Sec.~\ref{sec:SM-AdS-Hamiltonian}.
By characteristic causality, however, neither the
local transition nor any of the outgoing null rays
examined here depends on boundary conditions at
the center.

\subsection{Limits of the global continuation}

At $\eta=\eta_*$, the outgoing signal retains
a positive affine radial velocity.
However, the original characteristic data do not
determine the evolution beyond this surface.
As an illustrative continuation, we prescribe
vanishing additional ingoing luminosity,
\begin{align}
	L_v=0.
	\label{eq:SM-causal-no-inflow}
\end{align}
The mass evolution and outgoing focusing equations \eqref{eq:SM-causal-double-null-mass} and \eqref{eq:SM-causal-double-null-focusing} then reduce to
\begin{align}
	M_v=0,\quad 
	\partial_v\left(\frac{R_v}{A}\right)=0.
	\label{eq:SM-causal-no-inflow-equations}
\end{align}
Consequently, in a neighborhood of the outgoing signal,
\begin{align}
	M=M(u),\quad 
	\frac{R_v}{A}=Q_+(u),
	\label{eq:SM-causal-outgoing-sector}
\end{align}
where $Q_+(u)>0$ on the outgoing branch under consideration.

The geometry of this continuation can be expressed explicitly in outgoing Eddington--Finkelstein coordinates. Using
\begin{align}
	dR=R_u\,du+R_v\,dv
\end{align}
in the double-null line element
\eqref{eq:SM-causal-double-null}, together with the reconstruction identity
\eqref{eq:SM-causal-double-null-reconstruction}, we obtain
\begin{align}
	ds^2=-\frac{F(R,M(u))}{4Q_+^2(u)}du^2-\frac{1}{Q_+(u)}dudR
	+R^2d\Omega^2.
\end{align}
Introducing the retarded null coordinate $w$ through
\begin{align}
	dw=\frac{du}{2Q_+(u)},
	\label{eq:SM-causal-retarded-coordinate}
\end{align}
the metric becomes
\begin{align}
	ds^2=-F(R,M(w))dw^2-2dwdR+R^2d\Omega^2.
	\label{eq:SM-causal-outgoing-continuation}
\end{align}
This describes an outgoing null dust region in which the mass may vary between outgoing characteristics but remains constant along each individual outgoing ray.

In particular, Eq.~\eqref{eq:SM-causal-affine-observables} gives
\begin{align}
	\frac{dR}{d\lambda_+}
	=C_{\mathrm{em}}Q_+(u_{\mathrm{em}})
	>0,
	\label{eq:SM-causal-continued-affine-velocity}
\end{align}
which is constant along the continued signal. Its areal radius therefore evolves according to
\begin{align}
	R(\lambda_+)
	=R_{\mathrm{lim}}
	+\left.
	\frac{dR}{d\lambda_+}
	\right|_{\mathrm{lim}}
	(\lambda_+-\lambda_{\mathrm{lim}}).
	\label{eq:SM-causal-continued-radius}
\end{align}
This conditional continuation corresponds to the dashed curves in Fig.~\ref{fig:SM-causal-signal}.

The enclosed mass along the monitored outgoing characteristic is
\begin{align}
	M(u_{\mathrm{em}})
	\simeq5.70120\ell.
	\label{eq:SM-causal-continued-mass}
\end{align}
For this mass, the larger positive root of the reconstruction function
\begin{align}
	F(R,M(u_{\mathrm{em}}))=0
\end{align}
is located at
\begin{align}
	R_{\mathrm{marg}}^{(\mathrm{cont})}
	\simeq4.96081\ell.
	\label{eq:SM-causal-continuation-root}
\end{align}
Since $R_v/A$ remains strictly positive, the outgoing signal crosses this marginal
sphere without undergoing a reversal of its affine radial velocity.

Indeed, the double-null reconstruction identity implies
\begin{align}
	F=-4Q_+(u)R_u.
\end{align}
On the continued outgoing branch, $R_v/A>0$,
so that $F=0$ corresponds to $R_u=0$.
As the signal crosses
$R_{\mathrm{marg}}^{(\mathrm{cont})}\simeq4.96081\ell$,
the function $F$ changes sign from negative to positive.
Consequently, the ingoing expansion changes from
positive to negative while the outgoing expansion
remains positive. Since $d=0.04670<d_e$ at this radius, the transverse
derivative in Eq.~\eqref{eq:SM-causal-past-derivative}
is negative. The signal therefore leaves the
antitrapped region across a past outer marginal
sphere.

This sphere is distinct from both the past inner
marginal spheres formed near $R\simeq3\ell$ and
the original outer vacuum horizon at
$R_+\simeq31.12817\ell$.
Crossing it does not establish escape to
$\mathscr I^+_{\mathrm{orig}}$. The continuation depends on the additional characteristic
data specified in Eq.~\eqref{eq:SM-causal-no-inflow}.
Other ingoing luminosity profiles would modify the
subsequent mass evolution and null focusing.
The existence of additional asymptotic regions
therefore remains undetermined.

Finally, we note the distinction between bounded
geometrical mass and inner horizon curvature stability
\cite{PI:90,LS:26-mass-inflation}.
For the AdS core reconstruction
\eqref{eq:SM-AdS-reconstruction} with $M\geq0$,
we have $-1\leq\ell^2\tilde f\leq1/8$.
Equation~\eqref{eq:SM-Misner-Sharp-mass}
therefore implies
\begin{align}
	-\frac{R^3}{2\ell^2}
	\leq m_{\mathrm{MS}}
	\leq\frac{R^3}{16\ell^2}.
	\label{eq:SM-bounded-mMS}
\end{align} 
While Eq.~\eqref{eq:SM-bounded-mMS} bounds $m_{\mathrm{MS}}$ at finite areal radius, it bounds neither the canonical mass $M$ nor tidal curvature. With $Q\equiv L_uL_v/A^2$, the four-dimensional Kretschmann scalar is
\begin{align}
	K=\left(F_{RR}+\frac{16\tilde f''Q}{R^4}\right)^2
	+\frac{4F_R^2}{R^2}
	+\frac{64(\tilde f')^2Q}{R^4}
	+4\tilde f^2.
	\label{eq:SM-Kretschmann}
\end{align}

A simple inner horizon with nonzero surface gravity ($\kappa_-\ell=1.07496$, $\tilde f'_-=-0.21860$ at the vacuum inner root of the exterior family) can produce exponential affine blueshift that amplifies $Q=L_uL_v/A^2$ and the curvature in Eq.~\eqref{eq:SM-Kretschmann} when counterstreaming flux persists, even while $m_{\mathrm{MS}}$ remains bounded by Eq.~\eqref{eq:SM-bounded-mMS}. Stability under late-time perturbations and semiclassical evaporation therefore require separate global analyses.

In the connected original vacuum exterior, the outgoing horizon generator remains at $R_+$. The local signal has no path through this generator to $\mathscr I_{\mathrm{orig}}^+$ within the exterior development considered here. The calculations establish the dynamical formation of a local antitrapped region from already trapped initial data with positive energy radiation. Embedding this radiative reversal in smooth collapse from an initially untrapped past, global completion, and stability of any extension lie beyond the present local construction.

\end{document}